%% file: main.tex
\pdfoutput=1
\documentclass[11pt]{article}
\usepackage[T1]{fontenc}
\usepackage[utf8]{inputenc}
\usepackage[margin=1in]{geometry}
\usepackage{lmodern}
\usepackage{microtype}
\usepackage{parskip}
\usepackage{amsmath,amssymb,amsthm}
\usepackage{graphicx}
\usepackage{xcolor}
\usepackage{float}
\usepackage{multirow}
\usepackage{caption}
\usepackage{subcaption}
\usepackage{enumitem}
\usepackage{algorithm}
\usepackage{algpseudocode}
\usepackage[round]{natbib}
\usepackage[colorlinks=true,allcolors=blue!60!black]{hyperref}
\usepackage{cleveref}
\makeatletter
\providecommand{\theHALG@line}{}
\renewcommand{\theHALG@line}{\thealgorithm.\arabic{ALG@line}}
\makeatother

\hypersetup{
  pdftitle={Robust Gradient Boosting for Functional Regression},
  pdfauthor={Xiaomeng Ju, Mat\'ias Salibi\'an-Barrera}
}

\DeclareMathOperator*{\argmin}{argmin}

\title{\bfseries Robust Gradient Boosting for Functional Regression}
\author{%
  Xiaomeng Ju\textsuperscript{1}\thanks{Corresponding author: \href{mailto:xiaomengju@uvic.ca}{xiaomengju@uvic.ca}}
  \qquad
  Mat\'ias Salibi\'an-Barrera\textsuperscript{2}\\[1ex]
  {\small \textsuperscript{1}Department of Mathematics and Statistics, University of Victoria, Victoria, British Columbia, Canada}\\
  {\small \textsuperscript{2}Department of Statistics, University of British Columbia, Vancouver, British Columbia, Canada}%
}
\date{}

\begin{document}
\maketitle

\begin{abstract}
Scalar-on-function regression methods often rely on minimizing  a squared loss function, resulting in predictors that  are potentially highly sensitive to the
presence of outliers in the training set.  While robust estimation methods for functional regression have been proposed in the literature,  they have some important limitations. On the one hand, many existing robust procedures are restricted to functional linear models, which fail to capture more realistic relationships between the response and the
explanatory variables. On the other hand, non-parametric functional regression methods rely on distance-based kernel approaches, which can become computationally prohibitive for moderate to large datasets, and also be affected by sparsity in the infinite-dimensional  functional space. To address these challenges,  we propose a robust tree-based gradient boosting  framework for scalar-on-function regression.  Using binary trees designed for functional predictors as base
learners, our method scales well to large datasets and can easily be tuned to adapt to different levels of complexity of the  regression function. Extensive simulation studies show
that our proposal can handle well a wide range of regression function forms,  and different types of outliers. This is in contrast to many existing alternatives  that can be particularly vulnerable to outliers in the functional predictor space. We further illustrate the effectiveness of our method through a case study predicting solar radiation from temperature curves,  where it outperforms the competing alternatives.
\end{abstract}


\section{Introduction}
In many applications, prediction problems involve explanatory variables that are observed over a continuum and are naturally represented as functional data, such as temperature profiles, spectroscopy measurements, or biomedical recordings. An important task in such settings is to predict a scalar outcome from functions (or, more generally, objects in a Hilbert space), motivating regression models of the form

\begin{equation} \label{eq:model0}
Y = F(X) + \sigma \, \varepsilon \, ,
\end{equation}
where $Y \in \mathbb{R}$, $\sigma > 0$ is the error scale, 
$X$ is a random element in a Hilbert
space ${\cal H}$ (e.g. $X \in L^2({\cal I})$, for a compact interval ${\cal I}$),
and $F: {\cal H} \to \mathbb{R}$ is the unknown functional of interest. In what follows 
we will assume that 
the random errors $\varepsilon$ follow a 
distribution $F_0$ that is symmetric
around zero, and independent
from the random element $X$. 

Model \eqref{eq:model0} is known as a ``scalar-on-function'' regression model. See, for example, \citet{ramsay2005functional}, 
\citet{ferraty2006nonparametric}, and 
\citet{reiss17review} for further background on functional regression models.

Estimates for $F$ are constructed using a training set 
of independent realizations of the random object $(Y, X)$ in
\eqref{eq:model0}.  We are concerned with the potential presence of atypical observations in 
the training data, or with heavy tailed errors $\varepsilon$. Such outliers are particularly likely to occur when the sample size $m$ is large, and their detection is especially challenging when predictors are high-dimensional. Even a small proportion of these atypical observations can substantially distort standard regression estimators. A compounding difficulty is that these observations generally cannot be identified reliably without having a robust regression fit as a reference  \citep{maronna2019robust}.

Most robust estimation proposals for scalar-on-function regression  deal with linear models, where $F(X) = \alpha + \langle X, \beta \rangle$, 
where $\langle \cdot,
\cdot \rangle$ is the inner product in ${\cal H}$, and 
$\alpha \in \mathbb{R}$ and $\beta \in {\cal H}$ are fixed and 
unknown. The intrinsic infinite dimension of this problem means that some type of dimension reduction (or regularization) 
is necessary to estimate its parameters.
This is often achieved by representing the unknown $\beta$ in
a sufficiently rich basis, and controlling its smoothness with a 
penalty term, or by limiting the size of the basis.
There are many proposals in the literature for robust estimation for functional linear regression models. They include:  \citet{cardot2005quantile} and \citet{kato2012estimation} for quantile linear regression models;  \citet{huang2014m} and \citet{qingguo2017m} 
for linear regression models where $\sigma$ in \eqref{eq:model0} is known;  \citet{maronna2013robust},  \citet{shin2016rkhs},  \citet{kalogridis2019robust},  and \citet{kalogridis2023} for 
M-estimators with unknown residual scale; and \citet{tang2014partial},   \citet{huang2015sieve},  \citet{qingguo2017quantile}, and  \citet{boente2020robust} for partial-linear models.

Linear regression models typically result in stable predictors, but model misspecification may lead to unreliable conclusions and biased results. Nonparametric functional regression methods
overcome such limitations. These approaches are typically based on local kernel estimators, which require the specification of a semi-metric in the functional space (see, e.g.  \citet{ferraty2006nonparametric} and \citet{lingsemiparametric}).  Robust nonparametric functional regression estimators extending the Nadaraya-Watson estimator include  \citet{crambes2008robust},  \citet{azzedine2008}, and  \citet{chen2009asymptotic}, while local linear kernel estimators were studied by 
\citet{belarbi2018local} and  \citet{al2019functional}.  For the quantile functional regression model, nonparametric estimators were proposed by  \citet{laksaci2009generalized} and  \citet{gheriballah2013nonparametric}.  Despite the flexibility of these
methods, the choice of semi-metric can have a substantial impact on the
performance of the estimator. Section 3.4 of \citet{ferraty2006nonparametric} discusses 
options depending on the smoothness of the functional explanatory variables. 
However, sparsity in the infinite dimensional functional space can also present serious methodological and practical challenges, which can lead to high-variance estimators and make bandwidth selection unreliable
(see e.g. \citet{geenens2011curse} and \citet{mas2012lower}).

Index models lie between linear and nonparametric ones.  A single-index model  postulates that $F$ in \eqref{eq:model0} satisfies $F(X) = f( \langle X, \beta \rangle)$ for a fixed $\beta \in {\cal H}$, and an unknown smooth function $f: \mathbb{R} \to \mathbb{R}$. By projecting the infinite-dimensional parameter onto a single dimension, these models avoid the metric-selection and sparsity challenges of nonparametric methods, while remaining more flexible than linear models. Non-robust estimators for single-index models  have been proposed by 
\citet{ferraty2003modele}, \citet{ait2008cross},  \citet{ferraty2011estimation}, \citet{jiang2011functional} and  \citet{goia2015partitioned}.  Estimation for a single-index functional  quantile regression model was studied by  \citet{sang2020functional}.

Single-index models can 
be naturally extended  to include multiple indices, so that 
$F(X) = g( \langle X, \beta_1 \rangle,  \langle X, \beta_2 \rangle, \ldots,  \langle X, \beta_k \rangle)$, for fixed  $\beta_j \in {\cal H}$, $1 \le j \le k$, and a smooth function  $g: \mathbb{R}^k \to \mathbb{R}$. This generalization increases modeling flexibility by allowing the response to depend on multiple projections of the functional predictor. However, estimating $g$ nonparametrically can be computationally  challenging even for moderate values of $k$ and  typically requires large training sets.   
Sliced inverse regression (SIR) methods avoid multi-dimensional smoothing by instead focusing on estimating the index directions, 
but they require stronger assumptions on the distribution of $X$ (see, e.g., \citet{ferre2003functional}, \citet{wang2014functional}, and \citet{lian2014series}). A robust functional SIR estimator was proposed by \citet{wang2017robust}.

To address these challenges, we propose a 
nonparametric estimator for 
$F$ in \eqref{eq:model0}, that is flexible, robust, and computationally efficient.  Our approach uses tree-based gradient boosting, which avoids  the intrinsic problems of non-parametric estimation in moderate to high-dimensions. Furthermore, our numerical experiments show that incorporating a moderate number of indices through a tree structure enables the model to capture complex regression relationships.

Robustifications of gradient boosting have been proposed in the literature, using either an $L_1$-loss
\citep{lutz2008robustified} or an M-type approach where the residual scale  estimator $\hat{\sigma}$ is re-computed at each iteration \citep{friedman2001greedy}.  It is easy to see that the former approach typically fails to protect against  outliers in the explanatory variables, and that the latter one  may not work well in general, particularly when the initial estimator is itself
susceptible to outliers. \cite{ju2021robust} proposed 
a different method that avoids the 
problems above, which we extend here to the functional regression setting.
This approach follows the ideas behind robust MM-estimators for linear regression 
\citep{yohai1987high}. \\ %

This paper is organized as follows. In \Cref{sec:rtfboost} we describe our algorithm and the efficient construction of the multi-index trees that are used as  base learners. \Cref{sec:sim} reports the results of extensive numerical  experiments, where we compare our approach with several existing alternatives for a wide range of functions $F$ and potential contamination scenarios. A case study is presented in \Cref{sec:application}, and concluding remarks are included in \Cref{sec:discussion}. 

\section{Robust Gradient Boosting for Functional Regression} \label{sec:rtfboost}

Consider a random element $(Y, X)$ following model \eqref{eq:model0}, where $Y \in \mathbb{R}$ and $X \in {\cal H}$, a Hilbert space with inner product $\langle \cdot, \cdot \rangle$. Although the  methodology we discuss here can be applied in more general settings, our motivation comes from the case where the $X$'s are square-integrable functions: ${\cal H} =  L^2({\cal I})$, for a compact interval ${\cal I}$. 
We are interested in estimating 
the regression functional $F : {\cal H} \to \mathbb{R}$, for  which we do not assume any 
parametric model. We adopt a gradient boosting approach, whereby the functional $F$ is 
approximated with an additive combination
of relatively simple functionals. 
Following \citet{friedman2001greedy}, the underlying conceptual framework is built 
around a loss function $L : \mathbb{R} \times \mathbb{R} \to \mathbb{R}_+$, which 
determines the target functional $F^*$
\begin{equation}
    F^* = \arg \min_{G} E_{(Y,X)} L(Y, G(X)) \, , \label{eq:popmin}
\end{equation}
with the minimum taken  
over the class of functionals $G: {\cal H} \to \mathbb{R}$ 
of the form
\begin{equation} \label{eq:fun.class}
G_T(x) = \sum_{t=1}^T \alpha_t \, h_t(x) \, ,
\end{equation}
where $T \in \mathbb{N}$, $\alpha_t \in \mathbb{R}$, and 
$h_t : {\cal H} \to \mathbb{R}$ 
are simple functionals, called ``base learners'' in the machine learning literature. 
In most implementations the base learners belong to a single 
family of functions (e.g. binary trees), and are parametrized by a vector $\theta \in \mathbb{R}^k$, 
in which case we write $h_t(x) = h(x, \theta_t)$.

Note that if $L$ is the squared loss function, 
$L(a, b) = (a - b)^2$, then under the usual 
assumption of errors $\varepsilon$ 
in \eqref{eq:model0} with 
mean zero and finite variance, 
the regression function $F$ minimizes the expected loss in \eqref{eq:popmin}. 
However, we are concerned with the situation where a proportion of 
the training data may not follow   
the regression model \eqref{eq:model0}. Since such deviations can
include large outliers or heavy tails (e.g. second moments might not exist), 
in what follows we will work with loss functions other than the 
quadratic one. \\ %

Let ${\cal D}_{m} = \{ (y_i, x_i), i=1, \ldots, m \}$ denote the training data set, 
which consists of $m$ independent realizations of $(Y, X)$. We  
randomly split ${\cal D}_m$ into a training set
and a validation set, with indices $\mathcal{I}_{\text{train}}$ and $\mathcal{I}_{\text{val}}$
respectively, so that $\mathcal{I}_{\text{train}} \cup  \mathcal{I}_{\text{val}} = 
\left\{ 1, 2, \ldots, m \right\}$. To simplify our
notation, and without loss of generality, 
assume that $\mathcal{I}_{\text{train}} = \left\{ 1, 2, \ldots, n \right\}$. 
The empirical version of \eqref{eq:popmin} is
\begin{equation} \label{eq:empirical}
\hat{F}_n = \arg \min_{G} \sum_{i\in \mathcal{I}_{\text{train}}} L(y_i, G(x_i)) \, = \, 
\sum_{i=1}^n L(y_i, G(x_i)) \, .
\end{equation} 

The idea behind the gradient boosting algorithm consists of 
looking at \eqref{eq:empirical} as a function of the $n$-dimensional 
vector $(G(x_1), G(x_2), \ldots, G(x_n))^\top$, and 
using gradient descent steps to 
minimize such function. However, since we are looking for 
an optimal function (as 
opposed to the optimal vector of function values), our iterations use
function updates in the ``base learners'' family that best 
fit the vector of gradient values \citep{friedman2001greedy}. Specifically, 
let $(\hat{F}_{t}(x_1), \hat{F}_{t}(x_2), \ldots,  \hat{F}_{t}(x_n))^\top$ 
be the current point at 
the $t$-th iteration. The negative gradient 
of the objective function has components 
\begin{equation}
  	u_{t,i} \, = \, - \frac{\partial}{\partial F(x_i)} \left[ 
\sum_{j=1}^n L(y_j, F(x_j)) \right]_{F(x_i) = \hat{F}_t(x_i)} \, = \, 
\left. -\frac{\partial L(y_i, b)}{\partial b} \right\vert_{b = \hat{F}_{t}(x_i)} \, , \label{chap3:eq:neggrad}
\end{equation}
for $i=1, \ldots, n$. The next step is to fit 
a base learner to the negative gradient vector 
$(u_{t,1}, \ldots, u_{t,n})^T$: 
\begin{equation} \label{eq:fit.grad}
\hat{h}_{t}  \, = \, \arg \min_h \, \sum_{i=1}^n \left( u_{t, i} - h(x_i) \right)^2 \, ,
\end{equation}
where the minimum is taken over a class of relatively simple functions
(e.g. binary regression trees).
Just as with gradient descent, we ``update" the current ``point" (which in our
case is the function $\hat{F}_t$) along the (functional) 
$\hat{h}_t$ direction:
\begin{equation} \label{eq:update}
\hat{F}_{t+1}(x) = \hat{F}_t(x) \, + \, \gamma \, \hat{\alpha}_t \,  
\hat{h}_t(x) \, ,
\end{equation}
where $\hat{\alpha}_t \in \mathbb{R}$ is a suitable stepsize, e.g. 
\begin{equation*} %
\hat{\alpha}_t = \arg \min_{a \in \mathbb{R}} \sum_{i=1}^n L \left( y_i, 
\hat{F}_t(x_i) + a \, \hat{h}_t(x_i) \right) \, , 
\end{equation*}
and $\gamma \in (0, 1)$ is a parameter that controls 
the impact of $\hat{h}_t$ on $\hat{F}_{t+1}$. This
coefficient is called ``learning rate'' and 
is effectively a form of regularization \citep{friedman2001greedy}, which can 
improve prediction accuracy of the estimator
\citep{telgarsky2013margins}. 

\subsection{Two-stage Robust Gradient Boosting}

Previous proposals in the literature to construct robust 
gradient boosting algorithms replace the squared loss
$L(a, b) = (a-b)^2$ with a Huber function 
$L(a, b) = \psi_\sigma(a-b)$, 
or with the $L_1$ loss $L(a, b) = \lvert a - b \rvert$. 
Unfortunately, both of these approaches have serious limitations: 
the $L_1$ loss results in estimators that can be seriously affected 
by outliers in the explanatory variables, just  as in the linear 
regression case. Using a Huber-type loss function requires 
either a known residual scale $\sigma$ in \eqref{eq:model0}, 
or computing a preliminary estimator for it. However, to compute such 
a preliminary $\hat{\sigma}$, one first needs a robust fit with 
which to compute the residuals. Our experiments also reveal that updating 
the estimate $\hat{\sigma}$ along the gradient boosting iterations 
may not work well, since a weak initial fit can inflate early estimates 
$\hat{\sigma}_t$'s, which might in turn diminish the capacity 
of the Huber loss to down-weight outliers in subsequent steps.

To avoid these problems we propose a two-stage gradient boosting 
algorithm. In the first step we compute
a regression estimator that directly minimizes a robust scale estimator
of the residuals. This approach does not require
an auxiliary residual scale estimator, and can resist the effect of outliers in the 
explanatory variables. In the linear regression setting  these are called S-estimators \citep{rousseeuw1984robust, maronna2019robust}. 
The second step improves the first stage fit
by using it (and its corresponding robust 
residual scale estimate)
as the initial point of additional gradient boosting iterations
minimizing a more efficient M-estimator of the regression function.
This is similar to how MM-estimators for linear regression models are 
computed \citep{yohai1987high}.

For the robust scale estimator in the first stage we 
focus on the widely used class of M-scale estimators \citep{maronna2019robust}.
Given residuals $r_i$, $i=1, \ldots, n$, the M-scale
estimator $\hat{\sigma} = 
\hat{\sigma}(r_1, \ldots, r_n)$ solves the non-linear equation
\begin{equation} \label{eq:mest1}
\frac{1}{n} \sum_{i=1}^n \rho_0 \left( \frac{ r_i }{\hat{\sigma}}
\right) = \kappa \, ,
\end{equation}
where $\rho_0 : \mathbb{R} \to [0, +\infty)$ is a 
user-chosen function that is symmetric around zero, satisfies
$\rho_0(0) = 0$, and is 
nondecreasing on the positive half-line. In order to obtain
consistency of $\hat{\sigma}$ as $n \to \infty$
 when the data follow model \eqref{eq:model0}, 
we set $\kappa = E[ \rho_0( \varepsilon ) ]$, 
where
$\varepsilon \sim F_0$, the central member of
the scale family of distributions
of the residual term $\sigma \varepsilon$ in
\eqref{eq:model0}
(e.g. $F_0 = \mathcal{N}(0, 1)$). 
Different choices of $\rho_0$ yield scale
estimators with varying degrees of robustness. For example, if 
one chooses $\rho_0(u) = u^2$
and the residuals in \eqref{eq:model0} are Gaussian, then 
$\kappa = 1$ and 
$\hat{\sigma}(F)$ is the usual sample standard deviation. 
If $\rho_0(u) = 1 - I_{(-c, c)}(u)$ and $\kappa = 1/2$ then 
$\hat{\sigma}$ is the MAD (median absolute 
deviation). For the estimator in \eqref{eq:mest1} to be 
robust, the function $\rho_0$ should also be bounded, 
and without loss of generality we can assume
that $\sup_u \rho_0(u) = 1$.
Although several classes of $\rho_0$ functions 
that yield smooth and robust estimators 
have been proposed in the literature, Tukey's bisquare family
remains a popular choice: 
\begin{align} \label{eq:tukey}
\rho_0^{[c]}(u) &=  
\begin{cases}  1 -
		\left(1 - (\frac{u}{c})^2 \right)^3 &  \text{if } \lvert u \rvert \leq c \, ;
		\\  1  &  \text{if } \lvert u \rvert > c \, , 
\end{cases}
\end{align}
The parameter $c > 0$ controls the  robustness (breakdown point) and efficiency 
of the resulting estimator. To obtain maximal protection against outliers we select the 
function $\rho_0^{[c]}$ in \eqref{eq:tukey} that yields 
$\kappa = E[ \rho_0( \varepsilon ) ] = 1/2$. 
We refer the interested 
reader to  \citep{maronna2019robust}.

We now describe our two-stage approach in detail.

\begin{itemize}[leftmargin=1.5em]
\item \textbf{Stage 1:} Initial robust predictor and residual scale estimator.

Given a function $\rho_0$ as above, and $\kappa = E[\rho_0(\varepsilon)]$,
with $\varepsilon$ as in \eqref{eq:model0}, 
$\hat{F}_t$ solves 
\begin{equation} \label{eq:empirical.S}
\min_{F  \in \mathcal{F}} \ \hat{\sigma}(F) \, ,
\end{equation} 
where $\mathcal{F}$ is the class of functions in \eqref{eq:fun.class}, 
and $\hat{\sigma}(F)$ is given implicitly as the solution of
\begin{equation} \label{eq:s:1}
   \frac{1}{n} 
	\sum_{i=1}^n 
	\rho_0 \left( \frac{y_i - F(x_i)}{\hat{\sigma}(F)}\right) = \kappa \, . 
\end{equation}
If the equation above has no solution (e.g. 
$(1/n) \sum_i \rho_0((y_i - F(x_i))/s) < \kappa$ for all $s > 0$),
then $\hat{\sigma}(F) = 0$, and the algorithm 
returns $\hat{F}$. See the Supporting Information S1 for 
more details.

Note that in our general discussion of gradient boosting,
this stage corresponds to using a loss function 
in \eqref{eq:empirical}
that cannot be written explicitly as the sum of 
individual losses over the training set. 
Nevertheless, as long as $\rho_0$ is differentiable, we can still
calculate the negative gradient of $\hat{\sigma}(F)$ with respect to  $(F(x_1), F(x_2), \ldots, F(x_n))^\top$.

Let $(\hat{F}_{t}(x_1), \hat{F}_{t}(x_2), \ldots, 
\hat{F}_{t}(x_n))^\top$ be the current fit for the $t$-th iteration, 
with associated scale estimator $\hat{\sigma}( \hat{F}_t )$. The negative 
gradient of $\hat{\sigma}(F)$ at the current iteration has components
\begin{equation*}
u_{t,i} \,  = \, \Bigl.-
\frac{ \partial \hat{\sigma}(F) }{ \partial F(x_{i})}
\Bigr \vert_{F(x_{i}) = \hat{F}_{t}(x_i)}
\, = \, C_t \, \rho_0' \left(\frac{y_{i}- \hat{F}_{t}(x_{i})} {\hat{\sigma}(\hat{F}_{t})} \right) \, ,
\end{equation*}
for $i = 1, \ldots, n$, 
where $\rho_0'$ is the derivative of $\rho_0$, and 
\begin{equation} \label{eq:ct}
C_t \, =  \, \left[ \sum_{\ell=1}^n \rho_0' \left( \frac{
y_\ell - \hat{F}_{t}(x_\ell)}{\hat{\sigma}(\hat{F}_{t} )}
\right) \left( \frac{y_\ell - 
\hat{F}_{t}(x_\ell)}{\hat{\sigma}(\hat{F}_{t} )}\right)\right]^{-1} \, .
\end{equation}
We show in the Supporting Information S1 that 
if $\hat{\sigma}(\hat{F}_t) > 0$ then 
$C_t > 0$.

The algorithm now proceeds as in the general case: find $\hat{h}_t$ in  \eqref{eq:fit.grad}, 
compute the optimal step size $\hat{\alpha}_t$ 
minimizing the objective function in \eqref{eq:empirical.S} 
along the direction of $\hat{h}_t$, 
and update $\hat{F}_t$ as in \eqref{eq:update}. 
The step $\hat{\alpha}_t$ can be computed using standard univariate 
optimization algorithms (e.g., using the \texttt{optimize} function in 
R \citep{RLang}).

Standard gradient boosting iterations are typically initialized with a constant fit, $\hat{F}_1 \equiv \bar{y}_n$, the sample mean of the responses. To protect ourselves against outliers, we use the median instead: $\hat{F}_1 \equiv \text{median}(y_1, \ldots, y_n)$. Alternatively, but at a higher computational cost, one can also initialize these Stage 1 iterations with an $L_1$ gradient boosting fit (see Section \ref{sec:discussion}).

Let $T_1$ be the early stop iteration
(see Section \ref{sec:tuning}), so that 
$\hat{F}_{T_1}$ is the resulting gradient boosting predictor, and
let $\hat{\sigma}( \hat{F}_{T_1})$ 
be the corresponding robust residual scale estimate
given by \eqref{eq:s:1}.

\item \textbf{Stage 2:} Improving the efficiency of the Stage 1 predictor.

Consider another function $\rho_1$ that satisfies the same conditions 
as $\rho_0$ above, with $\rho_1(u) \le \rho_0(u)$ for all $u \in \mathbb{R}$,
and $\sup_u \rho_1(u) = \sup_u \rho_0(u)$. If $\rho_0$ is one of 
\eqref{eq:tukey}, then such a $\rho_1$ can be another bisquare
function with a larger parameter $c$. In the linear regression case 
$c$ is chosen to obtain highly efficient estimators under Gaussian errors \citep{yohai1987high}.

Fix $\hat{\sigma} = \hat{\sigma}( \hat{F}_{T_1})$,
the residual M-scale estimate from the final fit in Stage 1. The second stage estimator solves
\begin{equation} \label{eq:mest}
\min_{F  \in \mathcal{F}} \ \sum_{i=1}^n \rho_1 \left(\frac{y_i - F(x_i)}{\hat{\sigma}} \right) \, ,
\end{equation}
The intuition is that a minimum computed from a
robust initial point using a bounded (and hence robust) loss function 
that is closer to the least squares one will yield a more
efficient (and still robust) fit.

At the $t$-th iteration of Stage 2, which is the $(T_1+t)$-th iteration
of the algorithm overall, the negative gradient of 
\eqref{eq:mest} has components
\begin{align*}
    u_{T_1+t,i} &= -
	\frac{\partial}{\partial  F(x_i)}  \rho_1 \left( \frac{y_i  -
	F(x_i)}{
\hat{\sigma}} \right)  \Bigr\vert_{F(x_{i}) = \hat{F}_{T_1+t}(x_i)} \\
 &=  \frac{1}{\hat{\sigma}} \rho_1' \left( \frac{y_i - \hat{F}_{T_1+t}(x_i)}{
	\hat{\sigma}} \right) \, ,
 \end{align*} 
for $i = 1, \ldots, n$.  
Note that $\hat{\sigma}$ is fixed throughout 
these Stage 2 iterations.

As in \eqref{eq:fit.grad}, we now find a base learner that approximates
the gradient, and update the predictor:
$$
\hat{F}_{T_1+t + 1}(x) \, = \, \hat{F}_{T_1+t}(x) \, + \, \gamma \, 
\hat{\alpha}_{T_1+t} \,  \hat{h}_{T_1+t}(x) \, ,
$$
where $\gamma \in (0, 1)$ is the (fixed) learning rate, and the 
step length $\hat{\alpha}_{T_1+t}$ is determined as before 
with a line search minimizing the objective function in \eqref{eq:mest}
along the direction of $\hat{h}_{T_1+t}$. This line search can be done as in Stage 1 using standard univariate optimization algorithms.

\end{itemize}

As is the case for estimators for the 
finite-dimensional 
linear regression model, the functions $\rho_0$ and $\rho_1$ above 
are expected to affect
the robustness and efficiency of the resulting predictor $\hat{F}_T$. Unfortunately, current theoretical tools and frameworks to 
quantify and study this relationship have been derived for
finite-dimensional parametric models and do not extend
naturally to non-parametric or infinite-dimensional settings,
like functional regression (see, e.g., \citet{salibian26}
for a longer discussion). Our numerical experiments 
(see also the Supporting Information Tables S1–S8)  
suggest that the robustness properties of 
$\hat{F}_T$ mimic those of 
the related robust MM-estimators 
for finite-dimensional linear regression models. 
Specifically, larger values of $\kappa$ result in stronger resistance
to outliers without 
    significantly affecting the accuracy of the second stage predictor. 
    We also note that 
    when the data follow the model
    our choice of $c$ in equation (9) generally results in 
    a negligible change in prediction performance compared
    to that of the 
    classical estimator, which suggests a minimal 
    efficiency loss. 

Since in finite-dimensional linear regression
models a more robust (and less efficient)
first stage estimator does not affect substantially
the variability of the second-stage predictions,
we anticipate little to be gained by 
selecting $\kappa$ adaptively. 
Our simulation results confirm this observation
(see Tables S1-S8 in the 
Supporting Information). 
Similarly, one can add $\rho_1$ (e.g. the tuning constant
$c$ in equation \eqref{eq:tukey}) to the 
other parameters being selected
using a validation
set as described in Section \ref{sec:tuning}. 
The results 
in Tables S1-S8 of the Supporting Information show a minor
difference in prediction accuracy between the 
least-squares approach (\texttt{TFBoost(L2)}) and our proposal
with a fixed $c$ when the data do not contain outliers. 

\subsection{Base Learners: Functional Multi-index Trees} \label{sec:mitrees}

The choice of base learners
plays a key role in the overall performance of gradient
boosting algorithms. 
Base learners need to balance two competing goals. On the one hand, 
they should be flexible enough to approximate relatively complex
regression functionals well. On the other hand, we need to be able
to solve \eqref{eq:fit.grad} very efficiently.  The functional multi-index 
trees proposed in \citet{ju2024tree} offer a good compromise between 
flexibility and computational efficiency. Furthermore, the resulting algorithm 
scales well to  large sample sizes, and can naturally incorporate scalar or 
vector-valued  explanatory variables in addition to the functional ones.

Binary decision trees are a widely used family of base learners 
when $X \in \mathbb{R}^d$. For functional predictors $X \in \mathcal{H}$, we construct 
regression trees using projections $\langle X, \beta \rangle$ as 
features. This approach is similar to that of index models and projection
pursuit techniques. See, for example, 
\citet{friedmanstuetzle81, huber85, 
fraimansvarc13, Thanei2017}. %
Naturally, the more projections we use, the ``richer'' 
(more flexible) this class of base learners becomes. Note that
the computational cost of binary decision trees grows 
linearly with the number of indices, so it is typically feasible to use 
a relatively large number of projections.

Formally, the functional multi-index tree with $P \in \mathbb{N}$ indices 
approximating the gradient at the $t$-th iteration is 
\begin{multline}  \label{eq:trees}
\hat{h}_t(\langle \cdot, \hat{\beta}_t^{(1)} \rangle, \dots, \langle \cdot, \hat{\beta}_t^{(P)} \rangle)
= \argmin_{\beta^{(1)}, \dots, \beta^{(P)}} \argmin_h \\
\sum_{i=1}^n \left( u_{t,i} - h\big( \langle x_i, \beta^{(1)} \rangle, \dots, \langle x_i, \beta^{(P)} \rangle \big) \right)^2
\end{multline}

where $h: \mathbb{R}^P \rightarrow \mathbb{R}$ is a binary decision tree, 
and $\beta^{(j)} \in {\cal H}$ are the projection 
directions. Note that the $\beta^{(j)}$'s above may not be identifiable, 
since one can always adjust the splits of a tree $h$ to accommodate
changes of scale $\beta^{(j)} \to a \, \beta^{(j)}$, say, for $a \in \mathbb{R}$.  
Hence, in what follows we will assume that $\| \beta^{(j)} \| = 1$, for $j = 1, \ldots, P$.

For a fixed set of projection directions,  
$\beta^{(1)}$, \ldots,  $\beta^{(P)}$, finding an approximate optimal tree 
(the inner optimization in \eqref{eq:trees}) is easy to do using the standard 
CART algorithm \citep{breiman1984}. However, the outer minimization is challenging. 
We propose to approximate its solution by choosing $\beta$'s from a 
pre-computed pool of random candidates. Furthermore, in order
to increase the flexibility of our approach, and control the possibility of overfitting,  
we adapt the idea behind Random Forests \citep{breiman2001random} and draw new
random pools at each gradient boosting iteration.
To generate the sets of projection candidates, we first fix a sufficiently rich orthonormal set 
$\boldsymbol{\psi} = \{\psi_1$, \ldots, $\psi_q \} \subset {\cal H}$.
In our experiments, $\boldsymbol{\psi}$ was an orthonormal 
version of a cubic B-splines basis with 3 internal 
knots ($q=7$). Results did not  improve noticeably for larger bases.
We randomly pick $P$ directions $\beta^{(j)}$'s with
$\| \beta^{(j)} \| = 1$
from the subspace spanned by 
$\boldsymbol{\psi}$. 
Specifically, write $\beta^{(j)} = \sum_{\ell = 1}^q c_{\ell}^{(j)} \psi_\ell$, 
and note that for $\| \beta^{(j)} \| = 1$ we need 
$\| \mathbf{c}^{(j)} \|  = \| (c_{1}^{(j)}, \ldots, c_{q}^{(j)})^\top \| = 1$. Hence, 
to generate random directions $\beta^{(j)}$ on the unit sphere in ${\cal H}$, 
we sample random vectors $\mathbf{c}^{(j)}$ with a uniform distribution over the unit sphere 
in $\mathbb{R}^q$. For example, we can use 
$\mathbf{c}^{(j)} = \mathbf{z}_j / \| \mathbf{z}_j \|$, 
$1 \le j \le P$,
with $\mathbf{z}_j \sim {\cal N}_q( \mathbf{0},  \mathbf{I}_q)$ \citep{mullerunitball}.

With this construction, for any $x \in {\cal H}$, we have 
$$ \langle x, \beta^{(j)} \rangle \, = \, \sum_{\ell = 1}^q c_{\ell}^{(j)} \langle x, \psi_\ell \rangle \, = \,
\langle x, \boldsymbol{\psi} \rangle^\top \, \mathbf{c}^{(j)} \, ,
$$
where, with a slight abuse of notation, we define the vector
$$
\langle x, \boldsymbol{\psi} \rangle  = (\langle x, \psi_1 \rangle , \ldots, 
\langle x, \psi_q \rangle)^T \in \mathbb{R}^q \, .
$$ 
Note that given $\beta^{(1)}$, \ldots, $\beta^{(P)}$
(equivalently, given $\mathbf{c}^{(1)}$, \ldots, $\mathbf{c}^{(P)}$)
the tree constructed for the inner optimization in \eqref{eq:trees}
minimizes
\begin{equation}
\sum_{i=1}^n \left( u_{t,i} - 
h ( \langle x_i, \boldsymbol{\psi} \rangle^\top \mathbf{c}^{(1)}, \ldots, 
\langle x_i,  \boldsymbol{\psi} \rangle^\top  \mathbf{c}^{(P)} 
) \right)^2 \, . \label{eq:approx}
\end{equation} 
\normalsize
where the $n$ vectors of projections $\langle x_i, \boldsymbol{\psi} \rangle \in  
\mathbf{R}^q$, $1 \le i \le n$, need to be computed only once at the start of the algorithm. 
The binary trees in \eqref{eq:approx} select one variable to construct each split, 
which in this case means selecting one vector from $\mathcal{C} = \{ 
\mathbf{c}^{(1)}, \ldots, \mathbf{c}^{(P)} \}$, so that the corresponding 
projected feature $\mathbf{v}_j = (v_{j,1}, v_{j, 2}, \ldots, v_{j, n})^\top$, with
$v_{j, i} = \langle x_i, \beta^{(j)} \rangle = \langle x_i, \boldsymbol{\psi} \rangle^\top 
\mathbf{c}^{(j)}$, $1 \le i \le n$, is optimal.  

\subsection{Early Stopping and Tuning Parameters Selection} \label{sec:tuning}

As with any greedy iterative algorithm, one needs to consider
the potential problem of overfitting. The standard approach, which 
we adopt here, is to use an ``early stopping'' rule
based on a measure of prediction error over the validation set 
$\mathcal{I}_{\text{val}}$. Specifically, let 
\begin{equation} \label{eq:earlystop}
    T_{\text{stop}} \, = \, \arg \min_{1 \le t \le T_{\text{max}}} \, 
    PE(r_1^{(t)}, r_2^{(t)}, \ldots, r_{m-n}^{(t)}) \, ,
\end{equation}
where $r_i^{(t)} = y_i - \hat{F}_t(x_i)$,
$i \in \mathcal{I}_\text{val}$ are the prediction errors 
on the validation set
at the $t$-th 
iteration, $PE$ is a measure of the ``size'' of these errors, 
and $T_{\text{max}}$ is a pre-set maximum number of allowed iterations 
(i.e. the computing budget). 
If ${\cal D}_m$ contains no outliers or other atypical
observations, then a sensible choice
for $PE$ is the mean squared prediction 
error
\begin{equation} \label{eq:mspe}
MSPE(r_1^{(t)}, r_2^{(t)}, \ldots, r_{m-n}^{(t)}) \, = \,
    \frac{1}{m-n} \sum_{i=1}^{m-n} \left(r_i^{(t)}\right)^2 \, .
\end{equation}
However, since we are concerned with the
situation where outliers may be present in the
training or validation sets (or both) we consider 
a robust version of the criterion above instead. 
Recalling the usual ``variance plus bias squared'' decomposition
of a sum of squares, a natural robust measure of prediction error 
(RPE) criterion is
\begin{multline} \label{chap4:eq:rmspe}
RPE(r_1^{(t)}, r_2^{(t)}, \ldots, r_{m-n}^{(t)}) = 
\hat{\mu}^2(r_1^{(t)}, r_2^{(t)}, \ldots, r_{m-n}^{(t)}) \\ + 
\hat{\sigma}^2(r_1^{(t)}, r_2^{(t)}, \ldots, r_{m-n}^{(t)}),
\end{multline}
where $\hat{\mu}$ and $\hat{\sigma}$ are robust
estimators of location and dispersion. 
Note that setting
$\hat{\mu} = \sum r_i^{(t)} / (m-n)$ and 
$\hat{\sigma}^2 = \sum (r_i^{(t)} - \hat{\mu})^2 / (m-n)$
reduces the above to \eqref{eq:mspe}.
A simple robust alternative is given by $\hat{\mu} = \text{median}(r_1, \ldots, r_{m-n})$ and 
$\hat{\sigma} = \text{MAD}(r_1, \ldots, r_{m-n})$, the median absolute
deviation from the median. 
However, in our experience, RPE is more stable when $\hat{\mu}$ and $\hat{\sigma}$ 
are smooth robust M-estimators. In our calculations we use 
high breakdown point location and
dispersion M-estimators, tuned to achieve 95\% asymptotic efficiency for 
Gaussian errors. They can be computed using  
the \texttt{locScaleM} function from the \verb=RobStatTM= package in \verb=R=
\citep{robstattm}.

There are typically several tuning parameters associated 
with the different components of these algorithms. For example, 
if the base learners $h_t$ are binary decision trees, the
maximum depth allowed needs to be selected in advance. 
We select these tuning parameters by comparing the
predictive performance of the corresponding fits as measured
by \eqref{eq:mspe} or \eqref{chap4:eq:rmspe}
at $t = T_{\text{stop}}$ from \eqref{eq:earlystop}.
In other words, we select the tuning parameters that produce the 
best predictions over the validation set.

Algorithms \ref{algo1} and 
\ref{algo2} describe the two stages of our approach
in pseudo-code form. Note that the inputs
$\hat{F}_{T_1}$ and $\hat{\sigma}$ of Stage 2
are the outputs from Stage 1. 

\begin{algorithm}[tbp]
\caption{Robust Gradient Boosting: Stage 1} \label{algo1}
\begin{algorithmic}[1]
\State \textbf{Input}: ${\cal D}_m$, 
$\mathcal{I}_{\text{train}}$, $\mathcal{I}_{\text{val}}$, 
$\rho_0$, $\kappa$, $T_{\text{max}}$, $d$ (base learner tuning parameters), 
$P$, $\{ \psi_1, \ldots, \psi_q \}$, $\hat{F}_0$, $\gamma$
\State $\mathbf{v}_i \gets (\langle X_i, \psi_1 \rangle, 
\ldots, \langle X_i, \psi_q \rangle)^\top$, 
\ $i \in \mathcal{I}_{\text{train}}$
\State $\hat{\sigma}(\hat{F}_0) \gets \hat{\sigma}(
y_i - \hat{F}_{0}(x_i), \, i \in \mathcal{I}_{\text{train}} \, )$, 
with $\hat{\sigma}$ as in \eqref{eq:mest1}
\State $r_j^{(0)} \gets y_j - \hat{F}_0(x_j)$, 
\ $j \in \mathcal{I}_{\text{val}}$
\State $RPE_0 \gets \hat{\mu}^2(r_j^{(0)}) + \hat{\sigma}^2(r_j^{(0)})$
\For{$t=1, \ldots, T_{\text{max}}$}
\State $u_i\gets C_{t-1} \, \rho_0' ( [ 
y_{i}- \hat{F}_{t-1}(x_{i})] / \hat{\sigma}(\hat{F}_{t-1})
)$, \ $i \in \mathcal{I}_{\text{train}}$,  
\quad $C_{t-1}$ as 
in \eqref{eq:ct}
\State $\mathbf{c}_\ell \gets \mathbf{z}_\ell / \| \mathbf{z}_\ell \|$, 
\ $\mathbf{z}_\ell \sim {\cal N}_q( \mathbf{0}, \mathbf{I}_q)$, 
\ $\ell = 1, \ldots, P$
\State $\mathbf{g}_i \gets (\mathbf{v}_i^\top \mathbf{c}_1, 
\mathbf{v}_i^\top \mathbf{c}_2, \ldots, 
\mathbf{v}_i^\top \mathbf{c}_P)^\top$, 
\ $i \in \mathcal{I}_{\text{train}}$
\State $\hat{h}_{t-1} \gets $ \verb=CART= with $\{ (u_i, \mathbf{g}_i), 
i \in \mathcal{I}_{\text{train}} \}$ and tuning parameters $d$
\State $\hat{\alpha}_{t-1} \gets \arg \min_a 
\hat{\sigma}(y_i - \hat{F}_{t-1}(x_i) - a \, \hat{h}_{t-1}(x_i),
\, i \in \mathcal{I}_{\text{train}} \, )$
\State $\hat{F}_t \gets \hat{F}_{t-1} + \gamma \, \hat{\alpha}_{t-1} \, \hat{h}_{t-1}$
\State $\hat{\sigma}(\hat{F}_t) \gets \hat{\sigma}(
y_i - \hat{F}_{t}(x_i), \, i \in \mathcal{I}_{\text{train}} \, )$
\State $r_j^{(t)} \gets y_j - \hat{F}_t(x_j)$, 
\ $j \in \mathcal{I}_{\text{val}}$
\State $RPE_t \gets \hat{\mu}^2(r_j^{(t)}) + \hat{\sigma}^2(r_j^{(t)})$
\EndFor
\State $t_0 \gets \arg \min (RPE_0, RPE_1, \ldots RPE_{T_{\text{max}}})$
\State \textbf{Return} $\hat{F}_{t_0}$, $\hat{\sigma}( \hat{F}_{t_0})$, 
$RPE_{t_0}$ 
\end{algorithmic}
\end{algorithm}

\begin{algorithm}[tbp]
\caption{Robust Gradient Boosting: Stage 2} \label{algo2}
\begin{algorithmic}[1]
\State \textbf{Input}: ${\cal D}_m$, 
$\mathcal{I}_{\text{train}}$, $\mathcal{I}_{\text{val}}$, 
$\rho_1$, $\hat{F}_{T_1}$, $\hat{\sigma}$, 
$T_{\text{max}}$, $d$ (weak learners tuning parameters), 
$P$, $\{ \psi_1, \ldots, \psi_q \}$, $\gamma$
\State $\mathbf{v}_i \gets (\langle X_i, \psi_1 \rangle, 
\ldots, \langle X_i, \psi_q \rangle)^\top$, 
\ $i \in \mathcal{I}_{\text{train}}$
\State $r_j^{(0)} \gets y_j - \hat{F}_{T_1}(x_j)$, 
\ $j \in \mathcal{I}_{\text{val}}$
\State $RPE_0 \gets \hat{\mu}^2(r_j^{(0)}) + \hat{\sigma}^2(r_j^{(0)})$
\For{$t=1, \ldots, T_{\text{max}}$}
\State $u_i\gets (1/\hat{\sigma}) \,  
\rho_1'( [y_i - \hat{F}_{T_1 + t -1 }(x_i)] / \hat{\sigma}) \, ,
\ i \in \mathcal{I}_{\text{train}}$
\State $\mathbf{c}_\ell \gets \mathbf{z}_\ell / \| \mathbf{z}_\ell \|$, 
\ $\mathbf{z}_\ell \sim {\cal N}_q( \mathbf{0}, \mathbf{I}_q)$, 
\ $\ell = 1, \ldots, P$
\State $\mathbf{g}_i \gets (\mathbf{v}_i^\top \mathbf{c}_1, 
\mathbf{v}_i^\top \mathbf{c}_2, \ldots, 
\mathbf{v}_i^\top \mathbf{c}_P)^\top$, 
\ $i \in \mathcal{I}_{\text{train}}$
\State $\hat{h}_{t-1} \gets $ \verb=CART= with $\{ (u_i, \mathbf{g}_i), 
i \in \mathcal{I}_{\text{train}} \}$ and tuning parameters $d$
\State $\hat{\alpha}_{t-1} \gets \arg \min_a 
\sum_{i=1}^n \rho_1 ( [
y_i - \hat{F}_{T_1 + t-1}(x_i) - a \, \hat{h}_{t - 1}(x_i) ]
 / \hat{\sigma} )$
\State $\hat{F}_{T_1+t} \gets
\hat{F}_{T_1+t-1} + \gamma \, \hat{\alpha}_{t-1} \, \hat{h}_{t-1}$
\State $r_j^{(t)} \gets y_j - \hat{F}_{T_1+t}(x_j)$, 
\ $j \in \mathcal{I}_{\text{val}}$
\State $RPE_t \gets \hat{\mu}^2(r_j^{(t)}) + \hat{\sigma}^2(r_j^{(t)})$
\EndFor
\State $t_0 \gets \arg \min (RPE_0, RPE_1, \ldots RPE_{T_{\text{max}}})$
\State \textbf{Return} $\hat{F}_{T_1+t_0}$,  
$RPE_{t_0}$ 
\end{algorithmic}
\end{algorithm}

\section{Simulation} \label{sec:sim}
We conducted an extensive simulation study to explore the properties of 
our robust tree-based functional boosting predictor, and compare
it with relevant alternatives in the literature. We considered different
regression functionals, distributions for the explanatory variables, and types
and proportions of atypical observations in the training sets. Here we discuss a representative subset of our results, while complete results can be found in Figures~S2--S17 and Tables~S1--S10 of the Supporting Information. 

\subsection{Set Up}
We generated  independent observations  $(y_i, x_i)$ from a random object $(Y, X)$, where  $X\in L^2 (\mathcal{I})$, $Y \in \mathbb{R}$,
and 
 \begin{equation} \label{chap4:eq:gen}
Y = F(X) + \sigma \varepsilon \, , \quad \varepsilon \sim {\cal N}(0, 1) \, . 
\end{equation} 
The error scale $\sigma > 0$ was chosen to yield a signal-to-noise
ratio $V(F(X))/V(\sigma\epsilon)$ of $5$.  
We used four regression functions $F$: 
\begin{align}
F_1(X) & \, = \, \left(\int_{\mathcal{I}} (X(t) - \mu(t)) (\phi_1(t) + \phi_2(t)) dt \right)^{1/3} \, , 
\notag \\
F_2(X) & \, = \,  5 \  \text{exp} \left (- \left\vert \int_{\mathcal{I}} x(t) 
\log(\vert x(t) \vert)dt  \right\vert/2 \right) \, , \notag \\
F_3(X) & \, = \,  5 \  \text{logistic}\left(2\int_{\mathcal{I}}X(t)^2 
\sin(2\pi t) dt \right) \, , \ \mbox{ and} \notag \\
F_4(X) & \, = \, 5 \left( \sqrt{\left\vert \int_{\mathcal{I}_1} \cos(2\pi t^2) X(t) dt \right \vert} + \sqrt{\left \vert \int_{\mathcal{I}_2} \sin(X(t)) dt \right \vert} \right) \, , \label{eq:functions}
\end{align}
where the functions $\mu$,  $\phi_1$, and $\phi_2$ in $F_1$ 
are the mean and the first two principal components of 
the distribution of $X$, and in $F_3$, $\mbox{logistic}(a) =  1/(1+ \exp(-a))$. The intervals ${\cal I}_1$ and ${\cal I}_2$ in $F_4$ split ${\cal I}$, the  domain of $X$, in half.

Following \cite{ferraty2013functional} and \cite{boente2021robust} we  considered two distributions for $X$. In $M_1$ we have
\begin{equation} \label{eq:m1}
X(t) = A + B \, t^2 + C \, \text{exp}(t) + \text{sin}(D \, t) \, , \quad t \in [-1, 1] \, ,
\end{equation}
where $A$ and $B$ follow a ${\cal U}(0, 1)$ distribution, 
$C \sim {\cal U}(-1, 1)$, and $D \sim {\cal U}(-2 \pi, 2 \pi)$. 
For $M_2$, $X$ is a Gaussian process with
a ``truncated" Mat\'ern covariance function, where we only use its
first 4 eigenfunctions. More specifically, we have 
\begin{equation} \label{eq:m2}
X(t) = \mu(t) + \sum_{j=1}^4 \sqrt{\lambda_j} \xi_{j} \phi_j(t) \, , \quad t \in [0, 1] \, ,
\end{equation}
where  the mean function $\mu(t) = 2\,  \text{sin}\, (t \pi) \, \text{exp}(1-t)$, the scores $\xi_{j}$ are i.i.d. ${\cal N}(0,1)$, 
$\lambda_1 = 0.8$, $\lambda_2 = 0.3$,  $\lambda_3 = 0.2$, $\lambda_4 = 0.1$,  and $\phi_j$'s are the first four eigenfunctions of a Mat\'ern covariance function with parameters $\rho = 3$, $\sigma = 1$ and $\nu = 1/3$.  Each function $X$ is evaluated on an evenly spaced grid of points $t_i$, $1 \le i \le 100$, with $t_i \in [-1, 1]$ for $M_1$, and $t_i \in [0, 1]$ for $M_2$.

To explore the effect of different contamination scenarios,  we considered 6 combinations of outliers affecting  the explanatory variables $X$ and the errors $\varepsilon$. 
We used a gross-error model, where observations
are drawn from a mixture distribution $(1 - \delta) \, D_0 + \delta D_k$, 
where $D_0$ denotes the distribution of $(Y, X)$ under \eqref{chap4:eq:gen}, 
and $D_k$, $1 \le k \le 6$, is the distribution of the $k$-th contamination 
scenario described below. The constant $\delta \in [0, 1/2)$ is the 
expected proportion of atypical observations in each scenario. We set
$\delta = 0.1$ and $0.3$ to represent 
relatively small and moderate contamination levels, respectively.

The first contaminated setting $D_1$, contains outliers in both $X$ and $\varepsilon$.  For cases where clean $X$'s follow $M_1$, the outlying explanatory variables are sampled from the following process: 
\begin{equation} \label{eq:out.linear}
\tilde{X}(t) = A \, t + B \, , \quad A \sim {\cal U}(3, 4) \, , 
B \sim {\cal U}(0, 2) \, ,
\end{equation}
When $X \sim M_2$ we contaminate them by changing
the mean function and the second principal component:
$$
\tilde{X}(t) = \tilde{\mu}(t) +  \sum_{j \ne 2}^4 
\sqrt{\lambda_j} \xi_{j} \phi_j(t) 
+ \sqrt{\lambda_2} \tilde{\xi}_{2} \phi_2(t)
\, , \quad t \in [0, 1] \, ,
$$
where $\lambda_j$, $\xi_j$ and $\phi_j$ are as before, 
$\tilde{\xi}_2 \sim {\cal N}(2, 0.25)$ and $\tilde{\mu}(t) = 
1 + 2 \cos( 2 \, t \, \pi )$. The contaminated errors 
introduce ``vertical outliers'' with an asymmetric distribution $\tilde{\varepsilon}  \sim {\cal N}(-30, 0.25)$.

Our second contamination setting $D_2$ differs from $D_1$ 
in that the distribution of the outlying errors is now 
symmetric: $\tilde{\varepsilon} \sim 0.5 \, {\cal N}(-30, 0.25) + 
0.5 \, {\cal N}(30, 0.25)$. For $D_3$ the outlying $X$'s were generated by  re-scaling and shifting them: $\tilde{X} = 2 \, X + 5$, and  the atypical errors follow the same symmetric distribution 
as in $D_2$.  In the fourth setting, $D_4$, the contaminated $X$'s have ``interval outliers'',  where $\tilde{X}$ differs from $X$ only over a small range of its support. Specifically, 
$\tilde{X}(t_i) = X(t_i) + \eta_i$,  with $\eta_i \sim {\cal N}(10, 0.25)$,  if $t_i \in {\cal I}_c$, and $\tilde{X}(t_i) = X(t_i)$ otherwise. The  interval ${\cal I}_c$ is chosen at random from 10
equal-length subintervals ${\cal I}_\ell$ with ${\cal I} = \cup_{\ell=1}^{10}{\cal I}_\ell$. The outlying errors $\tilde{\varepsilon}$ have a symmetric
distribution as in $D_2$. Finally, the last two contamination scenarios contain only ``vertical outliers'': in $D_5$ the errors $\tilde{\varepsilon}$ are distributed as in $D_2$, 
while in $D_6$ we generate $\tilde{\varepsilon}$ with the 
asymmetric distribution used in $D_1$.

\begin{figure}[tbp]
\centering
\includegraphics[width=0.85\textwidth,page=1]{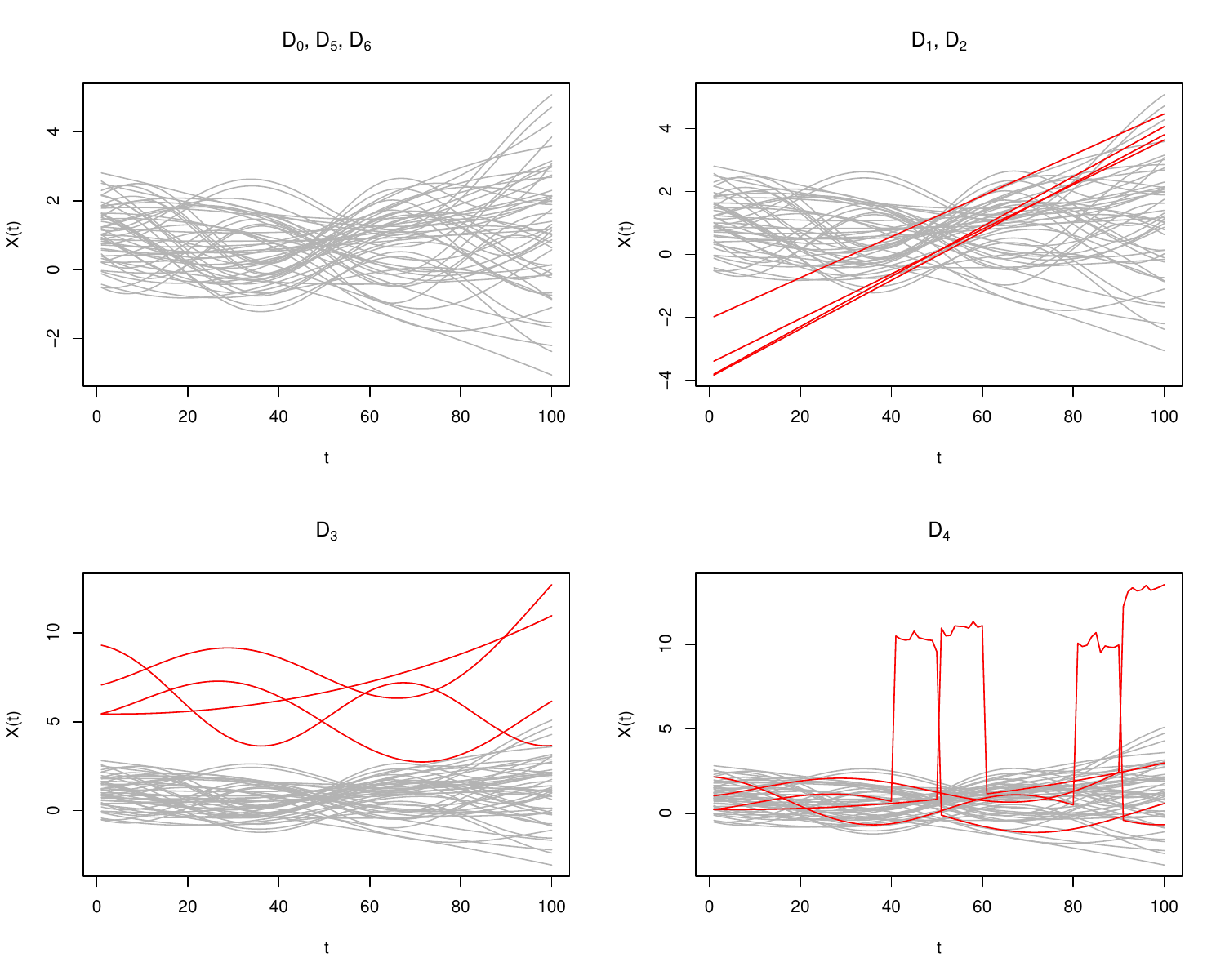}
\caption[50 random samples generated from $M_1$ settings.]{50 random samples generated from $M_1$ settings with the red curves representing outliers in the predictors. The top left panel shows data generated from $D_0$, $D_5$, and $D_6$; top right panel  $D_1$ and $D_2$; bottom left panel $D_3$; and bottom right panel $D_4$. }
\label{fig:contamiation}
\end{figure}

\Cref{fig:contamiation} shows samples of $m = 50$ curves generated 
under the six different contamination scenarios when $X$
follows setting $M_1$ and $\delta = 0.1$. 
The first panel corresponds to 
``clean'' $X$'s (settings $D_0$, $D_5$
and $D_6$). The second panel shows the atypical linear functions $\tilde{X}$
in settings $D_1$ and $D_2$ (see \eqref{eq:out.linear} above). 
Re-scaled and shifted covariates (corresponding to $D_3$)
can be seen in the third panel, and the last panel shows
$\tilde{X}$'s with ``interval outliers'' ($D_4$). The corresponding
figure when $X$ follows $M_2$ is presented in Figure~S1 of the Supporting Information.

For each combination of predictor model ($M_1$ or $M_2$), regression function  ($F_1$ to $F_4$), contamination scenario ($D_0$ to $D_6$), and proportion of  outliers ($\delta = 0.1$ or $\delta = 0.3$), we generated 100 data sets consisting 
of a training subset of 400 observations,  a validation set with 200  points, and an independent test set of size 1000.  The training and validation sets were generated using the different gross-error  models $(1 - \delta) D_0 + \delta \, D_k$, $1 \le k \le 6$, and the test sets  follow $D_0$. 

\subsection{Implementation Details} \label{sec:simimp}

We compared our proposal (\texttt{RTFBoost}) with existing robust methods for 
linear and non-linear functional regression estimators, and also 
standard (non-robust) estimators for non-linear models. Specifically, the following estimators were included in our experiments:
\begin{itemize}[leftmargin=1.5em]
\item \texttt{FPPR}: functional projection pursuit regression \citep{ferraty2013functional};
\item \texttt{FGAM}: functional generalized additive regression \citep{mclean2014functional}; 
\item \texttt{MFLM}: an M-estimator for partial-functional linear regression models \citep{huang2015sieve}; 
\item \texttt{RFPLM}: an MM-estimator for partial-functional linear regression models \citep{boente2020robust};
\item \texttt{RFSIR}: robust functional sliced inverse regression \citep{wang2017robust};
\item \texttt{FSIQ}: functional single-index quantile regression \citep{sang2020functional}; and
\item  \texttt{TFBoost(L2)} and \texttt{TFBoost(LAD)}:  tree-based functional boosting 
with the squared and LAD losses  \citep{ju2024tree}.
\end{itemize} 

For \texttt{FPPR}, we used cubic B-splines with 
3 evenly spaced interior knots (7 basis functions). 
To account for potential outliers in the validation sets, the number of additive components (ranging from 1 to 15) was selected by minimizing the robust prediction error (RPE) defined in \eqref{chap4:eq:rmspe}. The implementation was based on code provided by the authors of \citet{ferraty2013functional}.

For \texttt{FGAM}, we adopted the implementation in the \texttt{refund} package  \citep{rrefund}, using a bivariate cubic B-spline basis of dimension 15.  The \texttt{MFLM} and \texttt{RFPLM} estimators  %
were computed using the \texttt{RobustFPLM} package 
\citep{RobustFPLM}. Although originally proposed 
for partial-functional regression, both methods can be adapted to settings  involving only functional predictors. \texttt{MFLM} uses a Huber's loss tuned  to achieve 95\% asymptotic efficiency for 
Gaussian errors, and \texttt{RFPLM} uses a Tukey's bisquare loss  tuned to achieve a 50\% breakdown point and 95\%  asymptotic efficiency for Gaussian errors.

\texttt{RFSIR} and \texttt{FSIQ} were included as competing index-based  estimators. For \texttt{RFSIR} we used the code provided by the authors  of \cite{wang2017robust}, and selected the number of indices (ranging from 1 to 10) by minimizing the Bayesian information criterion (BIC).  \texttt{FSIQ} %
was fitted using code from   \url{https://github.com/caojiguo/FunSIQ}. We estimated the conditional median using a cubic spline basis, where the number basis functions (between 4 and 7) was selected by minimizing the RPE criterion \eqref{chap4:eq:rmspe}.

An \texttt{R} implementation for \texttt{TFBoost} and \texttt{RTFBoost} is publicly available at \url{https://github.com/xmengju/RTFBoost}.
The base learners (binary decision trees) were fitted by adapting the \verb=rpart= package in \verb=R= \citep{rpart}. 
We used $P = 200$ indices, generated using the same cubic B-splines basis
as for \verb=FPPR= (cubic B-splines
with 3 interior knots placed at 
the quantiles of the time grid, yielding $q=7$ in Section \ref{sec:mitrees}).
The maximum tree depth (between 1 and 4) was selected using the RPE 
criterion in \eqref{chap4:eq:rmspe}. For \texttt{TFBoost(L2)} and \texttt{TFBoost(LAD)}, the maximum number of iterations was set to  $T_{\texttt{max}} = 2000$ and for \texttt{RTFBoost}, we set $T_{1, \texttt{max}} = T_{2, \texttt{max}} = 1000$. These configurations provided sufficient iterations for convergence.  The learning rate was set to $\gamma = 0.05$, estimators were initialized at the median of the training responses, 
and we used the validation RPE \eqref{chap4:eq:rmspe} for early stopping.

To assess how the robustness of the Stage 1 estimator affects
 the final performance of \texttt{RTFBoost}, we compared two 
values of the tuning parameter in the M-scale estimator in 
\eqref{eq:s:1}, using $\kappa = 0.2$ and $0.5$
(which 
correspond to $c = 3.421$ and $c = 1.548$ for $\rho_0$,
respectively). 
For Stage 2 we used 
a fixed value of $c = 4.685$
for $\rho_1$ (which yields 
95\% efficiency under Gaussian errors in finite-dimensional
linear regression models).

The results reported in \Cref{sec:res} correspond to $\kappa = 0.5$, with a 
detailed comparison of the two choices provided in Tables S1--S8 of the Supporting Information.    
We also explored a variant of \texttt{RTFBoost} in which Stage~1 
is learned using the LAD loss, equivalent to \texttt{TFBoost(LAD)}. 
This variant, although computationally faster, was found to be less 
stable and performed poorly in certain settings (particularly  $D_1$ and $D_6$, 
which involve asymmetric outliers). This  suggests the importance of 
using an S-type boosting estimator in Stage 1 
of \texttt{RTFBoost}. Detailed results can be found in the Supporting Information Tables S1–S8.  

\subsection{Results} \label{sec:res}
We evaluated the prediction performance of the different methods
calculating their mean squared prediction error on test sets:
$$
\text{MSPE} = \frac{1}{ \vert {\cal I}_{\text{test}} \vert } 
\sum_{i \in {\cal I}_{\text{test}} } \left( y_i - \hat{F}(x_i) \right)^2 \, .
$$
When no outliers are present in the data ($D_0$), \texttt{MFLM}, \texttt{RFPLM}, 
and \texttt{FSIQ} perform poorly due to model misspecification arising from their 
linear or single-index assumptions.  In contrast, its multi-index assumptions results
in \texttt{RFSIR} performing significantly better in this scenario without outliers. 
Our proposed \texttt{RTFBoost} 
performs consistently well across all $D_0$ settings. Furthermore, below we show that its performance  under contamination is comparable to that in these $D_0$ settings, 
illustrating its reliability.

\begin{figure}[tbp]
\centering
	\includegraphics[width=0.85\textwidth]{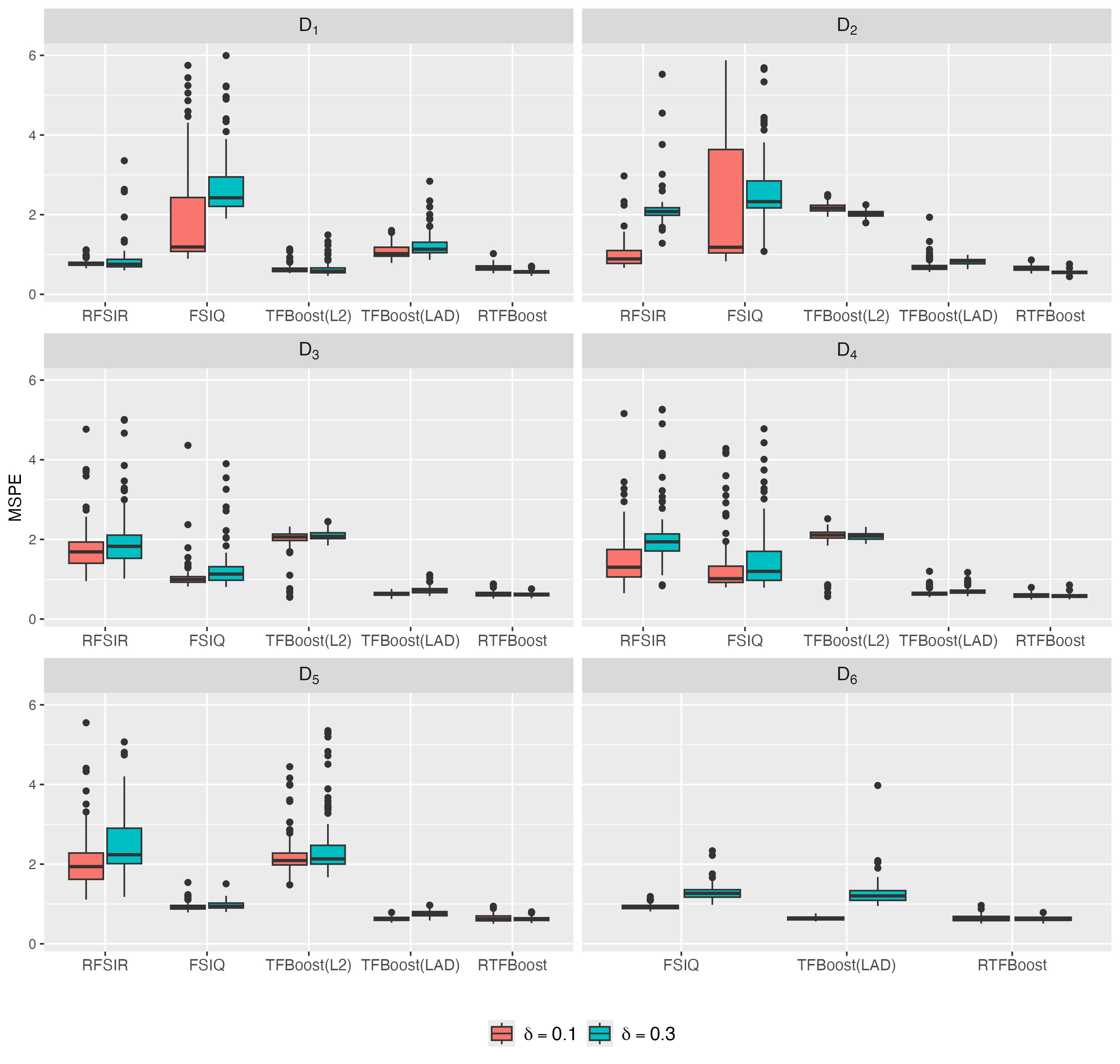}
	\caption{Test MSPEs based on 100 simulation runs for data generated from model ($M_1$, $F_4$) under settings $D_1$ to $D_6$ with $\delta \in \{0.1, 0.3\}$.}
	 \label{fig:sim:mspe}
\end{figure}

As a representative case, \Cref{fig:sim:mspe} presents test MSPEs for contaminated distributions 
$D_1$ to $D_6$ when the true regression function is $F_4$ in
\eqref{eq:functions} and the 
explanatory variables follow $M_1$ \eqref{eq:m1}.  Note that $F_4$ is the 
most complex regression function considered in our study, and similar results were observed for the other settings. In \Cref{fig:sim:mspe}, 
we omit methods that perform poorly across all scenarios, including methods 
not designed to handle outliers (\texttt{FPPR} and \texttt{FGAM}) and robust 
methods for linear regression (\texttt{MFLM} and \texttt{RFPLM}) that suffer from model misspecification. In the $D_6$ panel we also excluded \texttt{RFSIR} and \texttt{TFBoost(L2)} because of their poor performance. The y-axis was truncated to highlight the differences 
among the top-performing methods.

These results show that \texttt{RTFBoost} consistently achieves the lowest 
prediction errors with minimal variability across all scenarios, demonstrating 
strong robustness  to various types of contamination. In contrast, other methods 
show varying degrees of sensitivity to contamination depending on the nature 
of the outliers.    For instance, \texttt{FSIQ} is more sensitive to the outliers in 
$D_1$ than in $D_5$, while \texttt{RFSIR} shows the opposite trend. Note that 
\texttt{RTFBoost} maintains strong predictive accuracy and stability, 
even under severe contamination (30\% outliers), 
while the performance of alternative methods deteriorates notably. 
The strong performance of \texttt{RTFBoost} in terms of predictive accuracy 
across contamination types and levels in the other simulation 
settings is reported in Figures~S3, S5, S7, S11, S13, S15, and S17 of the Supporting Information.

We also observe that the performance of the different methods can depend heavily on 
the type of outliers present in the explanatory variables. The full results 
of our experiments show, for example, that when outlying 
$X$'s follow $M_2$ \eqref{eq:m2}, \texttt{FGAM} performs notably better than in the 
$M_1$ case, achieving prediction errors comparable to those of 
\texttt{RTFBoost} for $F_2$ and $F_4$. This occurs because outliers under $M_2$ 
deviate  from the clean curves across their entire support, while under $M_1$ 
the difference is less pronounced. The flexibility of \texttt{FGAM} allows it to 
accommodate locally to the high-leverage outliers without significantly affecting the  rest of the fit.

Our experiments also show that MM-type estimators yield improved  performance over M-type estimators.  Among linear estimators, \texttt{RFPLM} consistently outperforms \texttt{MFLM}, while among nonlinear estimators, \texttt{RTFBoost} shows better performance compared to \texttt{TFBoost(LAD)}.

In Tables S1--S8 of the Supporting Information, we further compare the performance of \texttt{RTFBoost}  with  two
variants: one that replaces the S-type boosting estimator in Stage 1 with
\texttt{TFBoost(LAD)}, and another that uses a more efficient 
S-type Stage 1 estimator (setting $\kappa = 0.2$ in \eqref{eq:s:1}).  For the first variant, the Stage 2 refinement notably improves the performance of \texttt{TFBoost(LAD)}, but the resulting predictor tends to
 be less robust than using the original Stage 1 step, especially under $D_1$ 
and $D_6$ settings. The second variant provides marginal improvements over 
\texttt{RTFBoost}  in some cases with 
10\% contamination, but, as expected, its performance deteriorates substantially when the 
outlier proportion increases to 30\%. Since the proportion of outliers is unknown 
in practice, using $\kappa = 0.5$  provides a safe and reliable 
choice, although setting $\kappa = 0.2$ 
would be a reasonable alternative if the contamination level were known to be low.

Although it would be of interest to formally characterize the statistical efficiency of \texttt{RTFBoost}, doing so for this nonparametric functional regression setting
is beyond the scope of this paper. We used the 
MSPE under the uncontaminated setting as a practical surrogate for evaluating the potential efficiency loss associated with robustification.
The numerical results for the uncontaminated setting 
($D_0$ in Tables S1--S8 and Figures S2, S4, S6, S8, 
S10, S12, S14, and S16 of the Supporting Information) show that \texttt{RTFBoost} remains competitive with the non-robust boosting method \texttt{TFBoost}, indicating that the additional robustness does not come at a high cost in predictive performance.  

\section{Application} \label{sec:application}
Accurate prediction of solar radiation is important for agricultural decision making and the planning of renewable energy production. In regions where historical solar radiation data are unavailable,   it is especially useful to develop predictive models using more accessible environmental predictors.  Air temperature, in particular, is one of the most widely and reliably measured environmental variables and is strongly correlated with solar radiation.  In this application, we demonstrate a case where  air temperature curves from three days prior are used to predict solar radiation for the current day.  This setup mimics a forecasting scenario where the goal is to estimate solar radiation in advance, using previously observed temperature data.  Given the smooth variation of air temperature throughout the day, it is natural to treat it  as a functional feature.

We analyzed weather data for the city of Alamo in North Dakota, USA, using the North Dakota Agricultural Weather Network (NDAWN) database, accessible at \url{https://ndawn.ndsu.nodak.edu/}.  We obtained hourly air temperature from January 1, 2020, to December 31, 2023, and daily average solar radiation over the same period. In the regression context, we define the functional predictor variable $X$ on day $d$ as the hourly air temperature, and the response variable $Y$ as the daily average solar radiation observed on day $d + 3$. After aligning the temperature and radiation records accordingly, the resulting dataset includes observations from 1460 days.

\begin{figure}[tbp]
\centering 
   \includegraphics[width=0.85\textwidth]{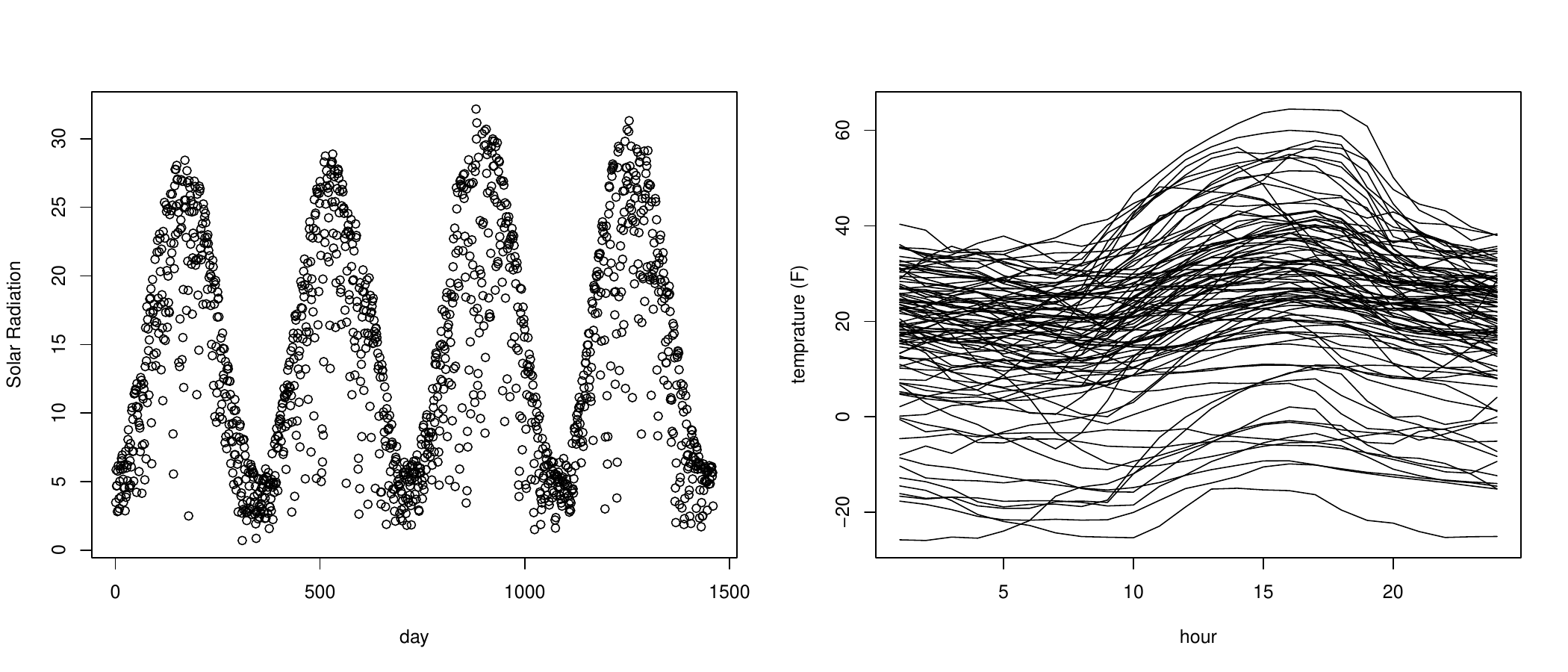} 
   \caption{Left: Daily average solar radiation from January 1, 2020 to December 31, 2023. Right: Hourly temperature curves for the first 100 days of 2020.}
   \label{fig:case}
\end{figure}

The left panel of \Cref{fig:case} displays the daily solar radiation values for the complete data set, and the right panel shows a sample of 100 daily temperature curves. 
Notably, we observe low solar radiation outliers, which may be due to unusual weather conditions such as cloud cover or thunderstorms.
Some temperature curves also display irregular patterns, e.g. flattened shapes without the usual midday peak, suggesting the presence of functional outliers. These observations suggest that a robust approach may be necessary for this analysis.

We evaluated all methods considered in \Cref{sec:simimp}, including \texttt{FPPR}, \texttt{FGAM}, \texttt{MFLM}, \texttt{RFPLM}, \texttt{RFSIR}, \texttt{FSIQ}, \texttt{TFBoost(L2)}, \texttt{TFBoost(LAD)}, and \texttt{RTFBoost}. The experiment was repeated over 50 independent runs, with the data randomly partitioned into 700 training, 200 validation, and 560 test observations in each run.  Since test sets may contain outliers, we used the robust performance criterion RPE defined in \eqref{chap4:eq:rmspe} to evaluate the out-of-sample prediction accuracy. All methods were implemented following the procedures described in \Cref{sec:simimp}.  For boosting methods (\texttt{TFBoost(L2)}, \texttt{TFBoost(LAD)}, and \texttt{RTFBoost}), we report results with the maximum tree depth selected from $\{1, 2, 3\}$ to minimize the validation RPE averaged over the 50 runs. As in \Cref{sec:simimp}, we also examined two variants of \texttt{RTFBoost}: one that replaces the Stage 1 S-type boosting estimator with \texttt{TFBoost(LAD)}, and another that fixes $\kappa = 0.2$ in Stage 1. The results for these variants are summarized in this section, with details provided in Figures~S18--S20 of the Supporting Information. The \texttt{FSIQ} method was excluded from the reported results due to its poor predictive performance.

\captionsetup[subfigure]{font=normalsize}
\begin{figure}[tbp] 
\centering
\begin{subfigure}[b]{0.5\textwidth}
    \centering
    \includegraphics[width=\textwidth]{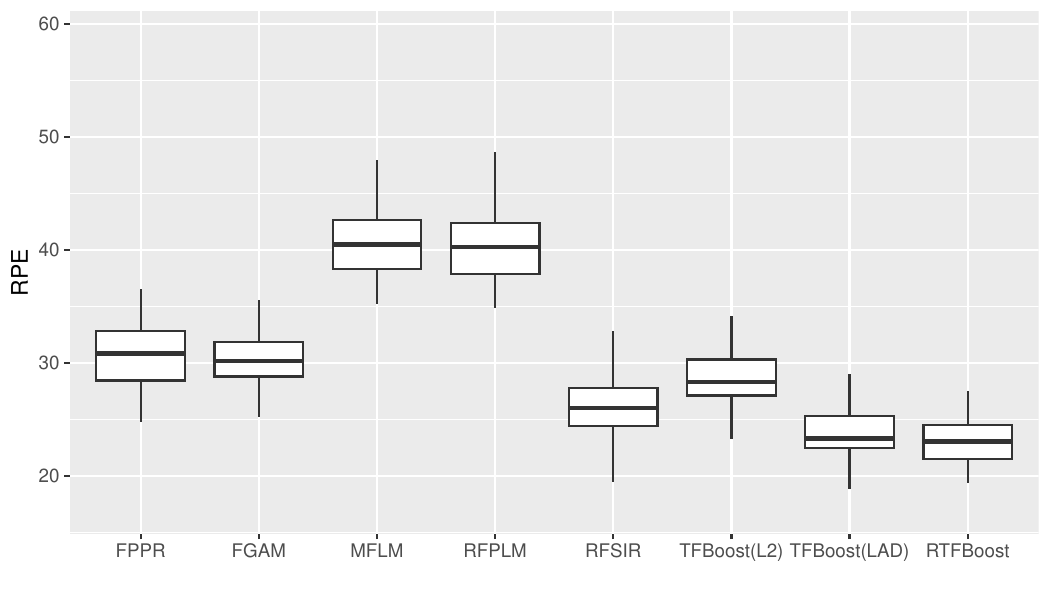}
   \caption{Original data}
\end{subfigure}

\vspace{0.4cm}
\begin{subfigure}[b]{0.48\textwidth}
    \centering
    \includegraphics[width=\textwidth]{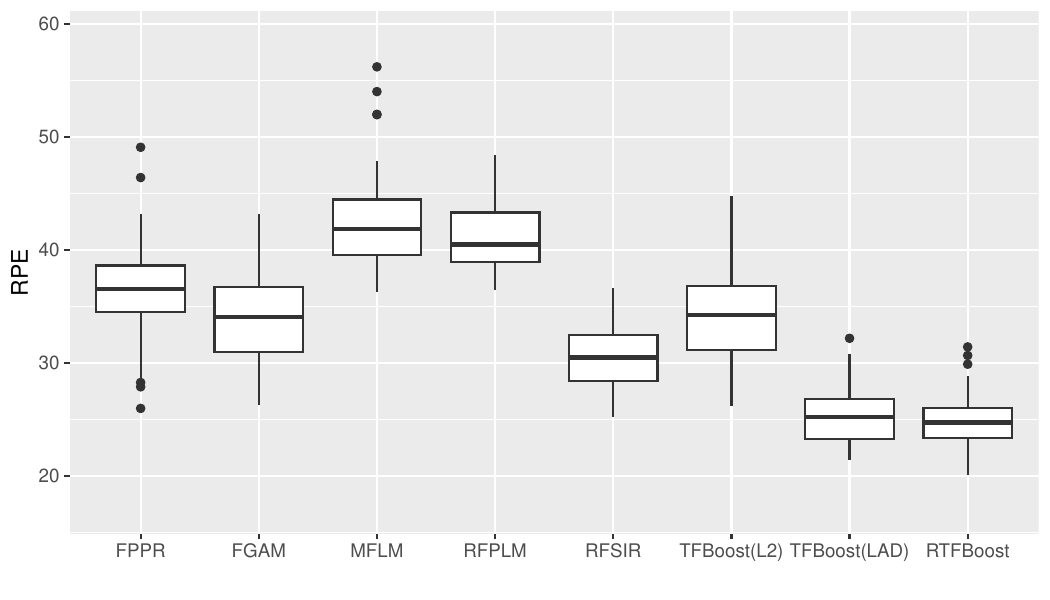}
    \caption{Symmetric contamination}
\end{subfigure}
\hfill
\begin{subfigure}[b]{0.48\textwidth}
    \centering
    \includegraphics[width=\textwidth]{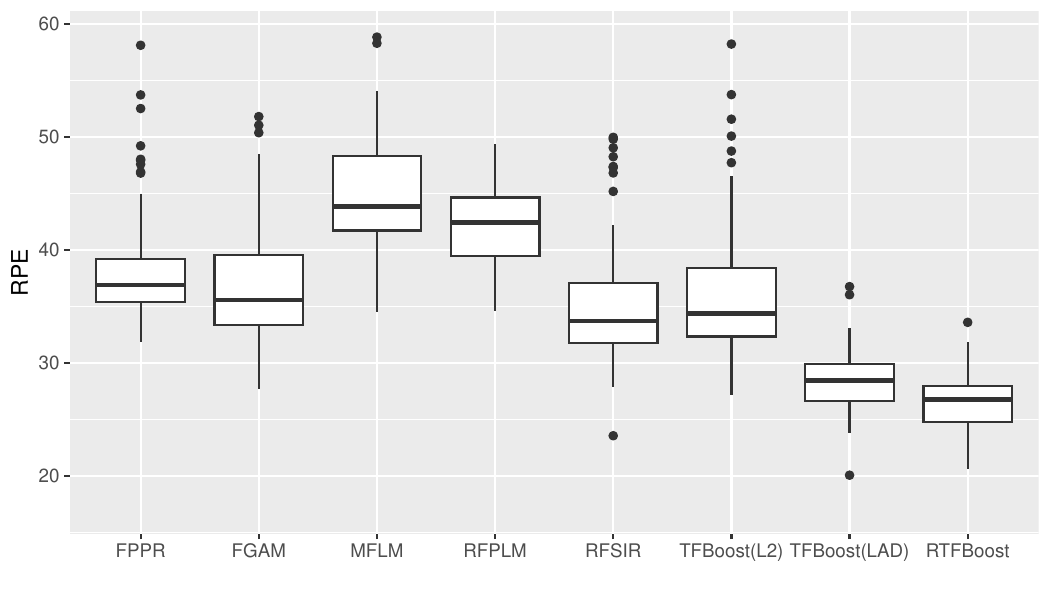}
    \caption{Asymmetric contamination}
\end{subfigure}
\caption{RPE evaluated on test sets from 50 runs of the experiment.
Top (panel (a)): results using the original data (no added contamination).
Bottom: results with symmetric (panel (b)) and asymmetric (panel (c)) contamination added to the training and validation sets.}
 \label{fig:case:res}
\end{figure}

The boxplots in panel (a) of  \Cref{fig:case:res} correspond to test RPE values obtained from 50 random data splits. All boosting approaches (\texttt{TFBoost(L2)}, \texttt{TFBoost(LAD)}, and \texttt{RTFBoost}) leverage the flexibility of additive tree learners and achieve better performance than the other linear and nonlinear methods, 
with \texttt{RTFBoost} yielding the best predictions.  
Among the three boosting methods, \texttt{TFBoost(LAD)} and \texttt{RTFBoost} outperform \texttt{TFBoost(L2)}, reinforcing the 
need for robust methods when outliers are present in the data.

To further assess the robustness of different methods under more severe contamination, we introduced additional outliers into the response variable (daily average solar radiation), following the vertical outlier setting in \Cref{sec:simimp}. To complement the negative-direction outliers already present in the original data, we considered two types of additional contamination: (i) symmetric outliers in both positive and negative directions, and (ii) asymmetric outliers in the positive direction.  The positive-direction outliers are motivated by potential real-world conditions such as heat waves, where unusually high solar radiation values may occur.  We randomly selected 20\% of the training and validation data and contaminated the response by setting
 $\tilde{Y} = Y  + \tilde{\epsilon}, $
where $\tilde{\epsilon} \sim 0.5 \mathcal{N}(20, 1) + 0.5 \mathcal{N}(-20, 1)$ for (i) symmetric outliers and  $\tilde{\epsilon} \sim \mathcal{N}(20, 1)$ for (ii) asymmetric outliers.  This choice of contaminating both the training and validation sets reflects practical scenarios where all available data may be affected by anomalous observations.

Panels (b) and (c) of \Cref{fig:case:res}  summarize the test RPE values under the contaminated settings described above. \texttt{RTFBoost} consistently achieves the best predictive performance among all methods. Under symmetric contamination, \texttt{RTFBoost} exhibits slightly lower average RPE compared to \texttt{TFBoost(LAD)} and demonstrates greater stability indicated by a smaller standard deviation. In the case of asymmetric contamination, the performance gap widens, with \texttt{RTFBoost} clearly outperforming \texttt{TFBoost(LAD)}. In Figures~S18--S20 of the Supporting Information, we report test RPEs for two variants of \texttt{RTFBoost}: one with $\kappa = 0.2$, and another that uses \texttt{TFBoost(LAD)} in the first stage. Both variants perform slightly worse than \texttt{RTFBoost} ($\kappa = 0.5$) on the original data and show substantially worse performance when symmetric and asymmetric outliers are introduced. 

\section{Discussion} \label{sec:discussion}
We proposed \texttt{RTFBoost}, a robust and flexible boosting algorithm for scalar-on-function regression,  that leverages the MM-estimation framework to  improve resistance to outliers.   Through a comprehensive simulation study, we examined the performance of \texttt{RTFBoost} and compared it against a range of robust and non-robust methods, including linear and nonlinear approaches. Across diverse contamination settings with high-leverage and vertical outliers, \texttt{RTFBoost} consistently yielded stable predictions, achieving  the lowest test errors.  We also examined the selection of the tuning parameter $\kappa$ and found that when the contamination level is unknown,  using $\kappa = 0.5$ is generally preferable. In lower-contamination scenarios,  smaller values of $\kappa$ may offer slight improvements in predictive performance.  In the case study using daily temperature curves to predict average daily solar radiation, \texttt{RTFBoost} achieved the best predictive performance compared to alternative methods. Its advantage became more pronounced in the presence of added outliers.

Since the loss function of \texttt{RTFBoost} is non-convex, a well-chosen initial point can help avoid convergence to suboptimal local minima with large objective values. In our implementation, we used the median of the training responses as a simple and robust initialization strategy. While this approach performed well in most cases, it can produce large residuals for clean observations when the response variable spans a wide range, increasing the risk of mistreating them as outliers. In such settings, a more refined initialization based on a preliminary predictor-dependent robust fit could improve the performance of \texttt{RTFBoost}. One practical option is an LAD tree-based initialization, obtained from a regression tree-based fit that minimizes the L1
 loss. We have included this initialization method as an option in our R package \url{https://github.com/xmengju/RTFBoost}, allowing users to select the maximum tree depth and minimum number of observations per terminal node using the validation set. In addition, the \texttt{RTFBoost} framework is readily extendable to more complex regression scenarios involving multiple functional predictors or additional scalar covariates. Exploring these extensions would enhance the practical utility of the method, leading to a broader range of applications. 

\subsection*{Author Contributions}
Xiaomeng Ju: Conceptualization, Methodology, Data analysis, Software, Visualization, Writing – original draft, Writing – review $\&$ editing. Mat\'ias Salibi\'an-Barrera: Conceptualization, Methodology, Writing – original draft, Writing – review $\&$ editing, Funding acquisition

\subsection*{Acknowledgments}
This research was supported by the Natural Sciences and Engineering Research Council of Canada [Discovery Grant RGPIN-2023-04489]. 

\subsection*{Conflicts of Interest}

The authors declare no conflicts of interest.

\subsection*{Data Availability Statement}
The weather data used in this study from the North Dakota Agricultural Weather Network (NDAWN) database is publicly accessible at \url{https://ndawn.ndsu.nodak.edu/}. 

\subsection*{Ethics Statement}
Not applicable. 

\subsection*{Supporting Information}
Additional information for this article is available in the Supporting Information following the references, supplementing \Cref{sec:rtfboost,sec:sim,sec:application}.

\bibliographystyle{plainnat} 
\bibliography{mybibfile}

\input{appendix}

\end{document}

%% file: appendix.tex
\clearpage
\begin{center}
{\Large\bfseries Supporting Information for ``Robust Gradient Boosting for Functional Regression''}
\end{center}
\bigskip

\setcounter{section}{0}\setcounter{figure}{0}\setcounter{table}{0}\setcounter{equation}{0}
\renewcommand{\thesection}{S\arabic{section}}
\renewcommand{\thefigure}{S\arabic{figure}}
\renewcommand{\thetable}{S\arabic{table}}
\renewcommand{\theequation}{S\arabic{equation}}
\renewcommand{\theHsection}{S\arabic{section}}
\renewcommand{\theHfigure}{S\arabic{figure}}
\renewcommand{\theHtable}{S\arabic{table}}
\renewcommand{\theHequation}{S\arabic{equation}}
\setlength{\tabcolsep}{1.7pt}
\renewcommand{\arraystretch}{1.15}

This document provides a supplementary proof corresponding to Section 2 and additional results corresponding to Sections 3 and 4 of the main paper ``Robust Gradient Boosting for Functional Regression''.

\section{Supplementary Proof}
\textbf{Remark}: From
equation~\eqref{eq:ct},  $
C_t \, =  \, \left[ \sum_{\ell=1}^n \rho_0' \left( \frac{
y_\ell - \hat{F}_{t}(x_\ell)}{\hat{\sigma}(\hat{F}_{t} )}
\right) \left( \frac{y_\ell - 
\hat{F}_{t}(x_\ell)}{\hat{\sigma}(\hat{F}_{t} )}\right)\right]^{-1} \,$. If $\rho_0$ belongs to Tukey's family and $\hat{\sigma}(\hat{F}) > 0$, then $C_t >0$.  If $\hat{\sigma}(\hat{F}) = 0$, the algorithm stops.

\textbf{Proof}: 
If $\rho_0$ belongs to Tukey's family with tuning parameter $c>0$, then it is  differentiable, 
symmetric around zero, 
$\rho_0(0) = 0$, bounded ($\sup_u \rho_0(u) = 1$), 
strictly increasing in $[0, c)$ and constant in
$[c, \infty)$ for some $c > 0$. Since our argument below holds for any iteration $t$,
to simplify the notation in what follows we drop the 
index $t$, and let $r_i = y_i - \hat{F}(x_i)$ be the  current residuals.

If all the residuals $r_i$'s are zero, 
then $\hat{F}$ fits all the training set
exactly, in which case 
$\hat{\sigma}(\hat{F}) = 0$, the
Stage 1 (and Stage 2) solution is the current $\hat{F}$,
and the algorithm stops.

Assume then that 
at least one $0 < |r_i|$, and consider 
the function $h: [0, +\infty) \to \mathbb{R}$ given by
$$
h(a) = \frac{1}{n} \, \sum_{i=1}^n \rho_0 \left( \frac{r_i}{a} \right) \, .
$$
Since $\rho_0$ is differentiable we have
$$
h'(a) = -\frac{1}{n}  \frac{1}{a} \, 
\sum_{i=1}^n \left[ \rho_0' \left( \frac{r_i}{a} \right) \, 
\left( \frac{r_i}{a} \right) \right] \, ,
$$
and note that
$$
C_t^{-1} = -n\hat{\sigma}(\hat{F}) \times h'( \hat{\sigma}(\hat{F}) ) \, .
$$
We will show that if $\hat{\sigma}(\hat{F}) > 0$ then 
$h'( \hat{\sigma}(\hat{F}) ) < 0$, and thus $C_t > 0$. 
In what follows we prove that this occurs unless $\hat{F}$ 
fits perfectly more than $(1-\kappa)100\%$
of the training set, in which case $\hat{\sigma}(\hat{F}) = 0$, and the 
algorithm stops with the current $\hat{F}$ as the
solution for Stage 1 and Stage 2).

Let $\alpha$ be 
the proportion of non-zero residuals. Since
at least one $0 < |r_i|$,
$$
0 \, < \, \alpha = \frac{1}{n} \, \# \left\{ i : |r_i| > 0 \right\} \, .
$$
Then $h$ is non-increasing in $[0, \infty)$
(because there is at least one non-zero (and thus non-increasing) 
term $\rho_0(r_i/a)$ in the sum above), and also
\begin{equation} \label{eq:limits}
\lim_{a \searrow 0} h(a) = \alpha \, , \quad
\text{ and } \quad 
\lim_{a \to \infty} h(a) = 0 \, .
\end{equation}

Recall that the M-scale 
estimator $\hat{\sigma}(\hat{F})$ satisfies
\begin{equation} \label{eq:mscale}
h( \hat{\sigma}(\hat{F}) ) = \kappa \, .
\end{equation}
It follows from \eqref{eq:limits} that \eqref{eq:mscale} 
has a solution only if
$\alpha > \kappa$, or equivalently: only if the proportion of 
zero residuals is less than $1 - \kappa$:
$$
\frac{1}{n} \, \# \left\{ i : r_i = 0 \right\} \, = 1 - \alpha
< 1 - \kappa \, .
$$

If $\alpha \le \kappa$, or 
$\rho_0$ is not continuous,
equation \eqref{eq:mscale} may not have 
a solution, and thus a more general definition of M-scale
estimators is used \citep{rousseeuw1984robust}:
\begin{equation} \label{eq:grldef}
\hat{\sigma} = \inf \left\{ s > 0 \, : \, 
\frac{1}{n} \, \sum_{i=1}^n \rho_0 \left( r_i / s \right)
\le \, \kappa \, \right\} \, ,
\end{equation}
Since in our case
$\rho_0$ is differentiable, we use 
equation \eqref{eq:mscale} to compute $\hat{\sigma}$
when a solution exists.

When $\alpha \le \kappa$ (i.e. when there are
more than 
$(1 - \alpha)100\%$ of zero residuals in the 
training set), we see from 
equation \eqref{eq:grldef} that  
$\hat{\sigma} = 0$, 
and the algorithm returns the current $\hat{F}$ as the solution
of Stage 1 and Stage 2.

Hence, we only need to 
consider the case where $\alpha > \kappa$:
the proportion of zero residuals is less than 
$(1-\kappa)100\%$ (and thus 
necessarily $\hat{\sigma}(\hat{F}) > 0$).
Since $h$ is differentiable and 
non-increasing, at the M-scale estimator we have
$$
0 \ge h'(\hat{\sigma}(\hat{F})) = - C_t^{-1} / 
\hat{\sigma}(\hat{F}) \, .
$$
Thus it is sufficient to show that 
$h'( \hat{\sigma}(\hat{F}) ) < 0$.

When $\rho_0$ is in
Tukey's family, 
$\rho_0$ is strictly increasing in
the interval
$(0, c)$, and $\rho_0(u) = 1$ when $u \in [c, +\infty)$,
for some $c > 0$. 
Thus, as long as one $r_i$ satisfies $| r_i / \hat{\sigma}(\hat{F}) | < c$
the function $h$ will be strictly decreasing at $\hat{\sigma}(\hat{F})$ and 
$h'(\hat{\sigma}(\hat{F})) < 0$. 
Finally, note that one cannot have 
$| r_i / \hat{\sigma}(\hat{F}) | \ge c$
for all non-zero $r_i$'s, because in that
case  
$h(\hat{\sigma}(\hat{F})) = \alpha > \kappa$, which contradicts
the definition of $\hat{\sigma}(\hat{F})$ in 
\eqref{eq:mscale} or \eqref{eq:grldef}. Thus,
either $C_t > 0$, or the current $\hat{F}$
provides a perfect fit to more than $(1-\kappa)100\%$ 
of the training set, in which case the
algorithm stops
returning the solution $\hat{F}$.

\section{Supplementary Simulation Results}
\begin{figure}[H]
\centering
\includegraphics[scale=0.4,page=2]{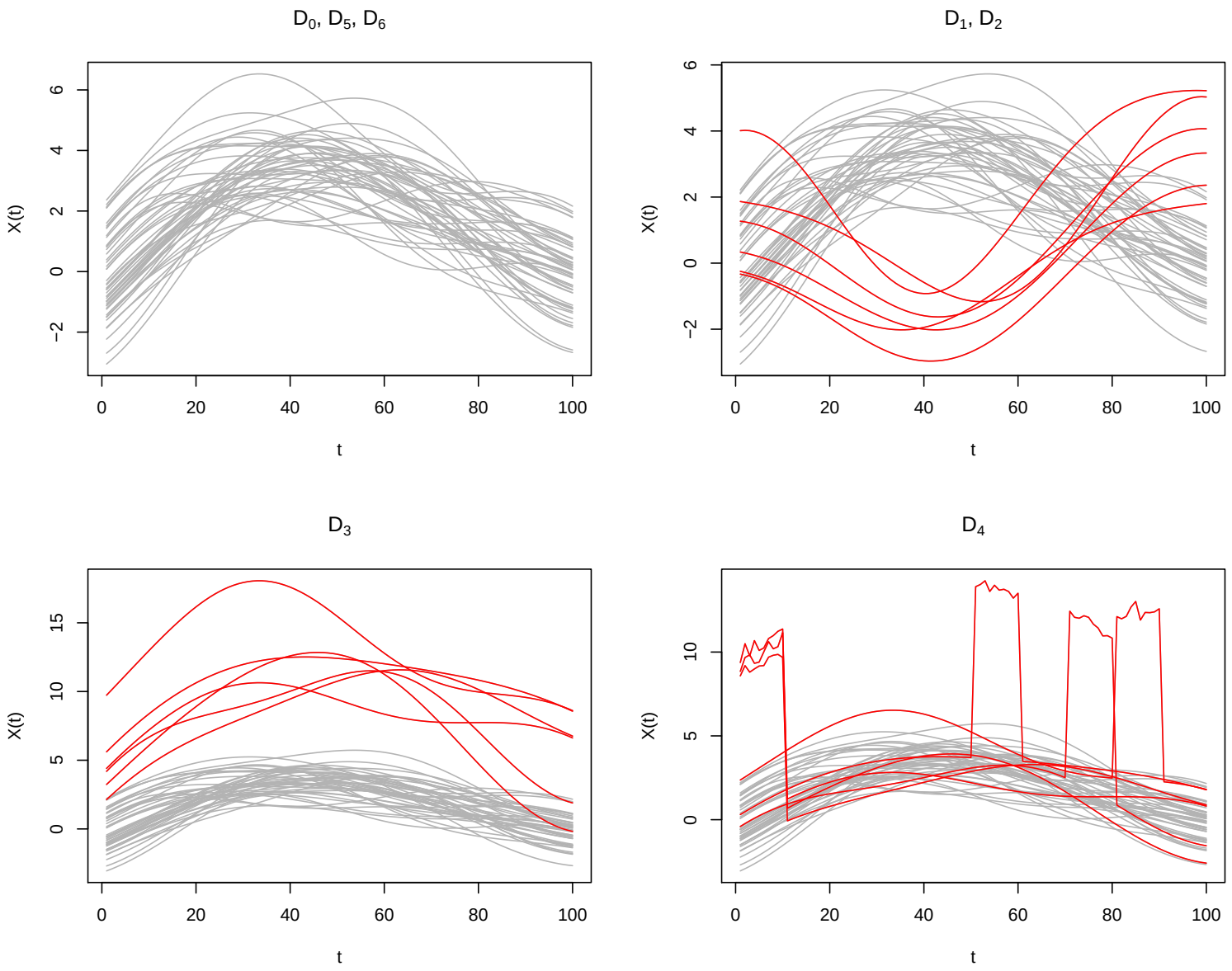}
\caption[50 random samples generated from $M_2$ settings.]{50 random samples generated from $M_2$ settings with the red curves representing outliers in the predictors. The top left panel shows data generated from $D_0$, $D_5$, and $D_6$; top right panel  $D_1$ and $D_2$; bottom left panel $D_3$; and bottom right panel $D_4$. }
\label{chap4:fig:m2}
\end{figure}

\begin{figure}[H] 
\centering
	\includegraphics[height=0.27\textheight]{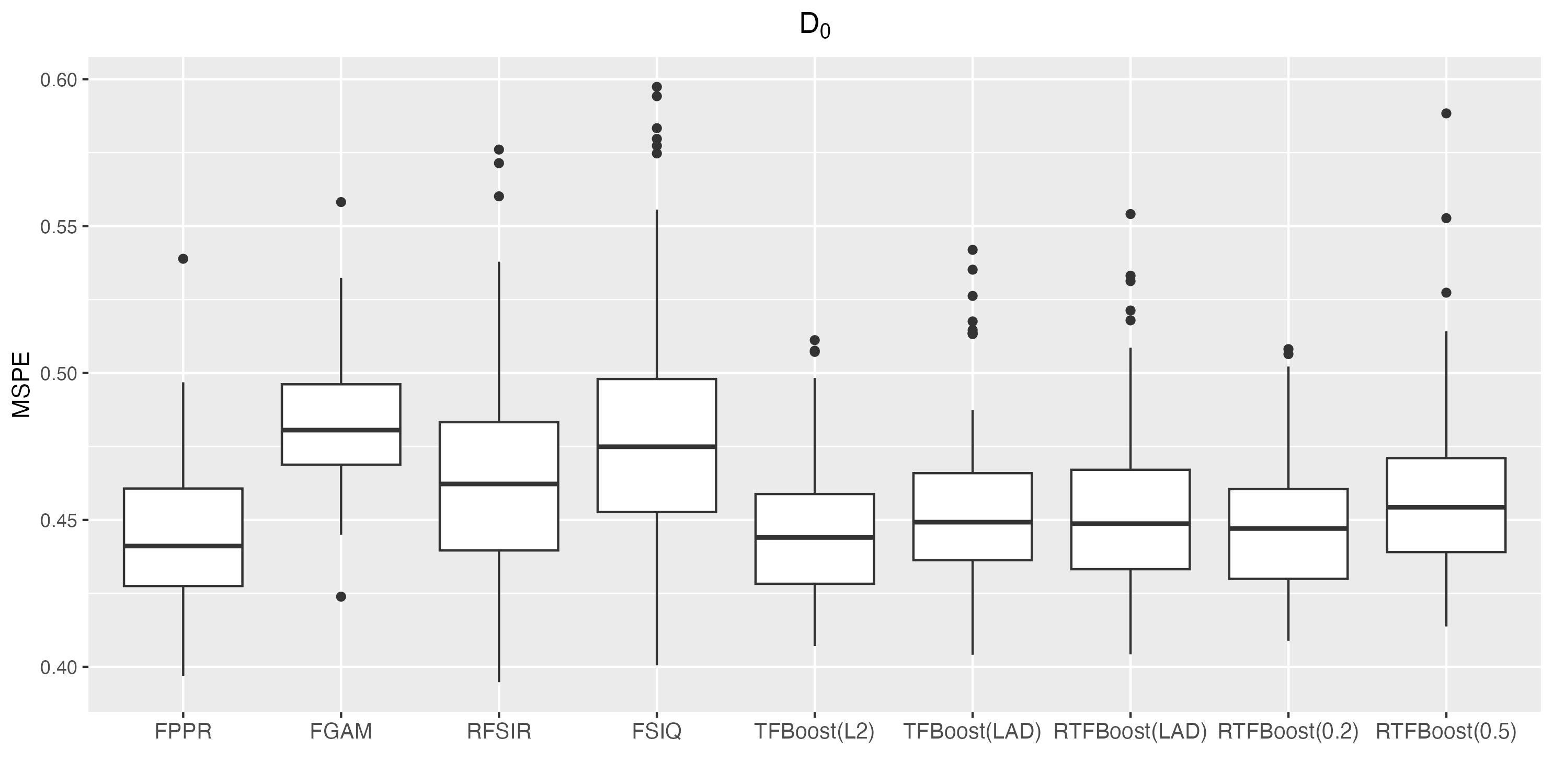}
    \vspace{-0.1cm}
	\caption{Test MSPEs based on 100 simulation runs for data generated from model ($M_1$, $F_1$) under setting $D_0$.}
	\label{fig:x1:g1:d0}
\end{figure}

\begin{figure}[H] 
\centering
	\includegraphics[height=0.5\textheight]{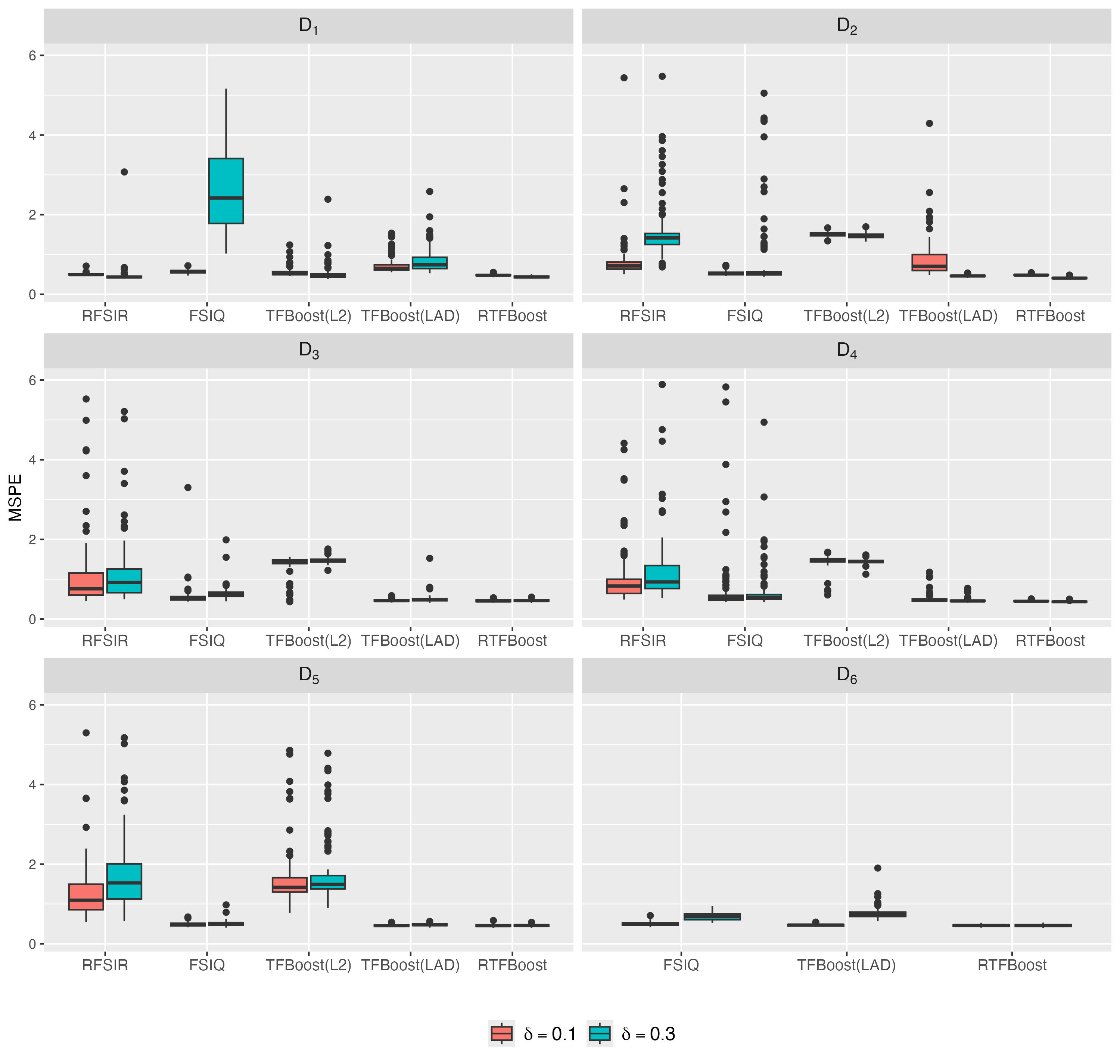}
        \vspace{-0.1cm}
	\caption{Test MSPEs based on 100 simulation runs for data generated from model ($M_1$, $F_1$) under settings $D_1$ to $D_6$ with $\delta \in \{0.1, 0.3\}$.}
	\label{fig:x1:g1}
\end{figure}

\begin{figure}[H] 
\centering
	\includegraphics[height=0.27\textheight]{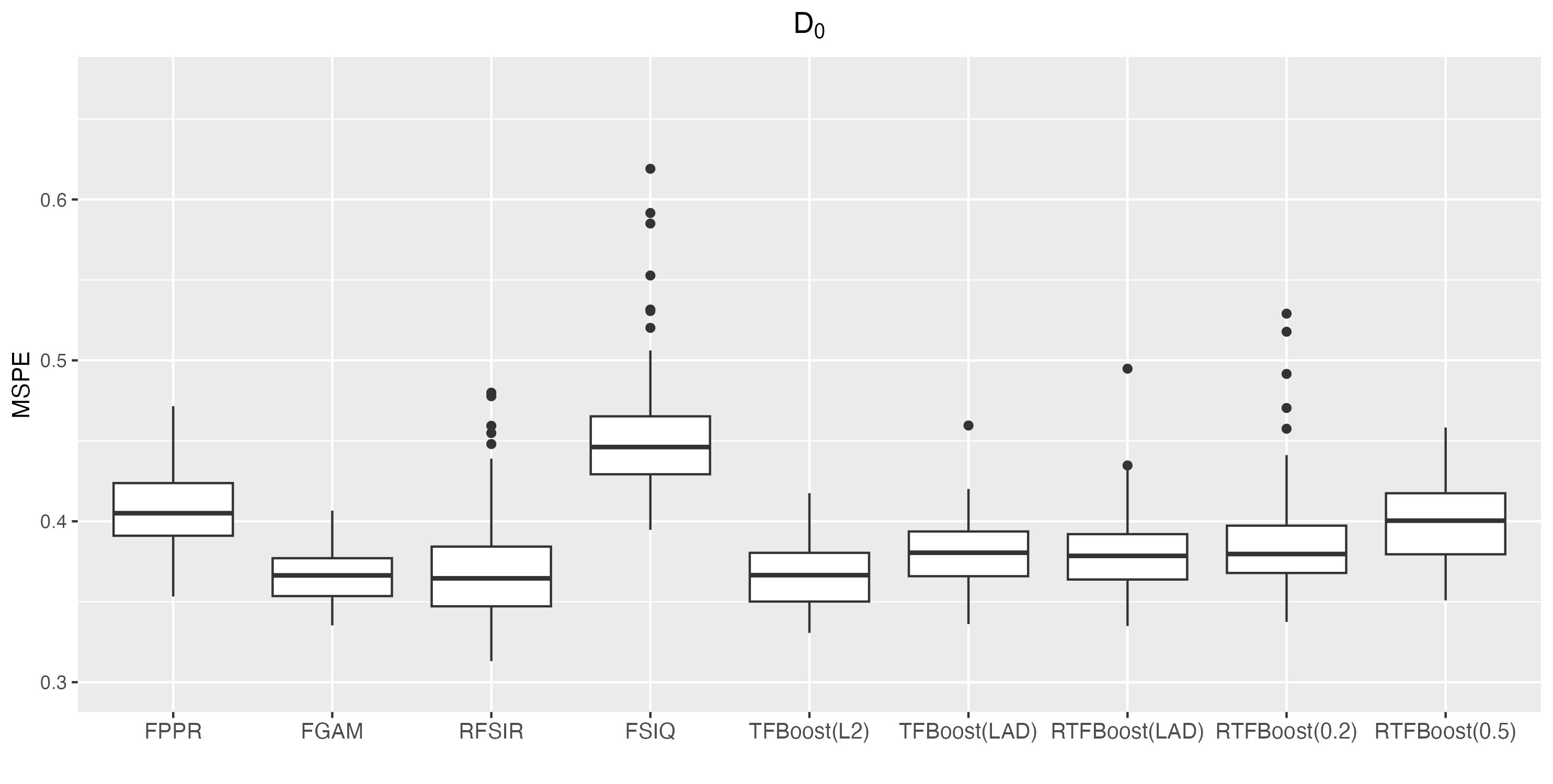}
    \vspace{-0.1cm}
	\caption{Test MSPEs based on 100 simulation runs for data generated from model ($M_1$, $F_2$) under setting $D_0$.}
	\label{fig:x1:g2:d0}
\end{figure}

\begin{figure}[H] 
\centering
	\includegraphics[height=0.5\textheight]{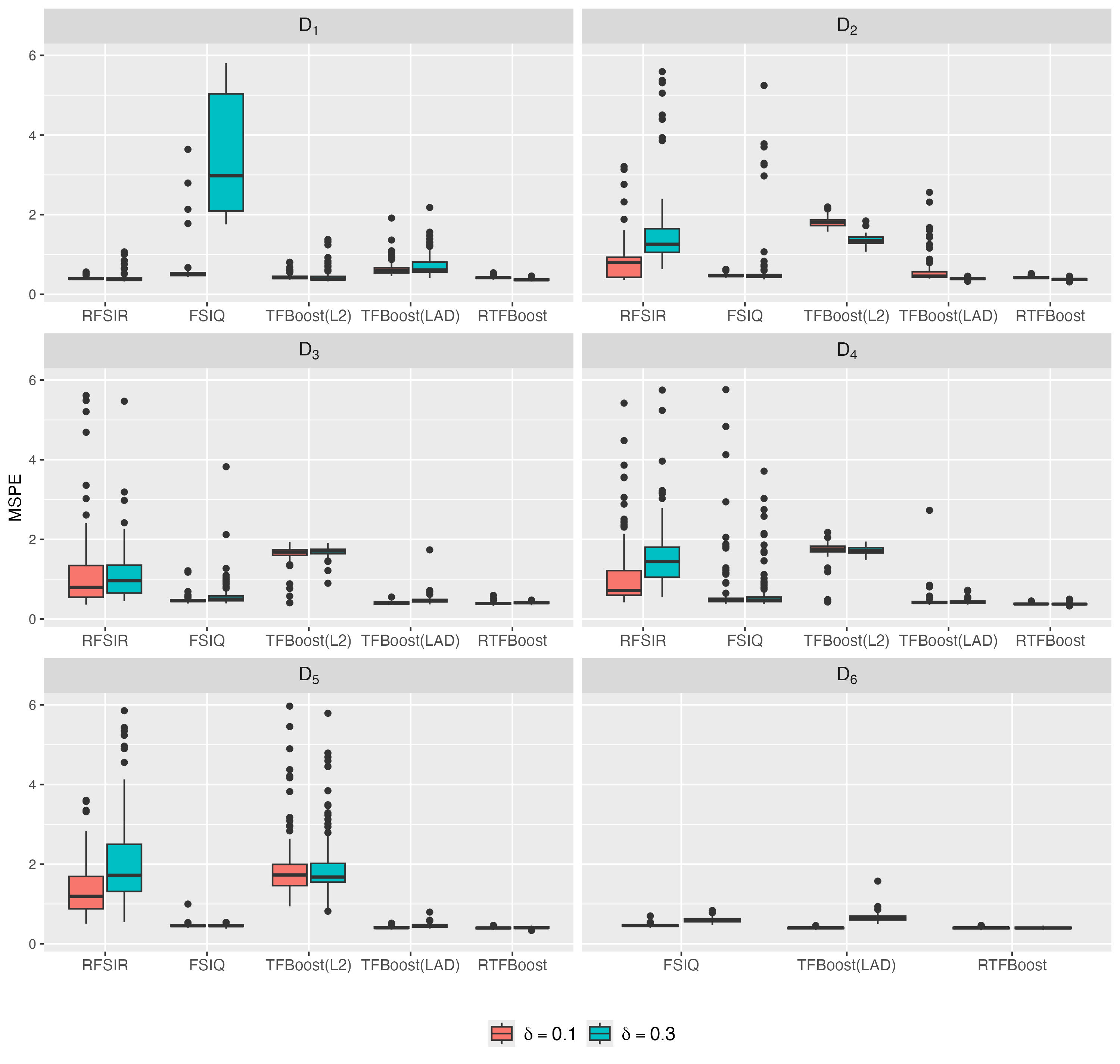}
        \vspace{-0.1cm}
	\caption{Test MSPEs based on 100 simulation runs for data generated from model ($M_1$, $F_2$) under settings $D_1$ to $D_6$ with $\delta \in \{0.1, 0.3\}$.}
	\label{fig:x1:g2}
\end{figure}

\begin{figure}[H] 
\centering
	\includegraphics[height=0.27\textheight]{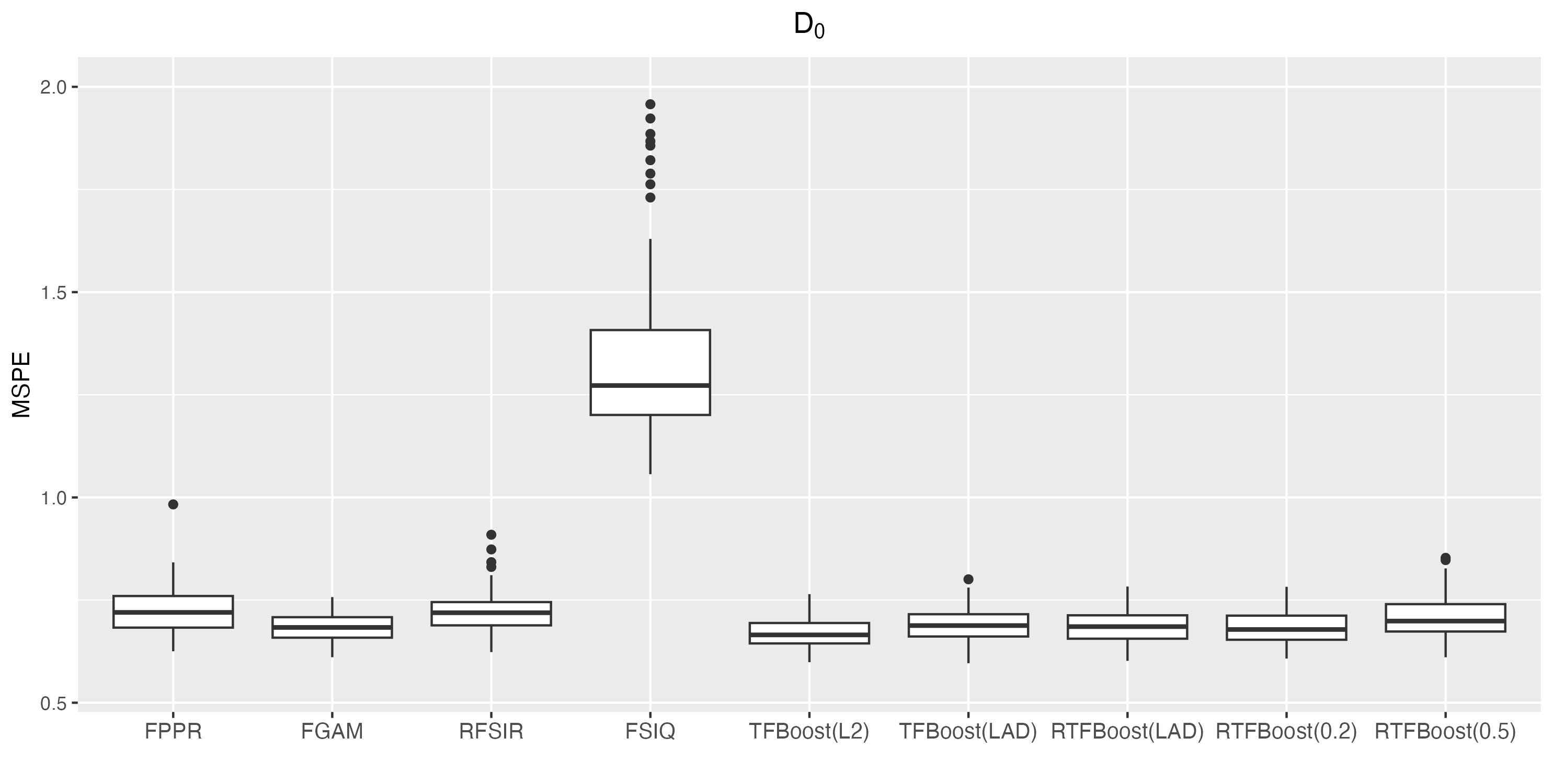}
    \vspace{-0.1cm}
	\caption{Test MSPEs based on 100 simulation runs for data generated from model ($M_1$, $F_3$) under setting $D_0$.}
	\label{fig:x1:g3:d0}
\end{figure}

\begin{figure}[H] 
\centering
	\includegraphics[height=0.5\textheight]{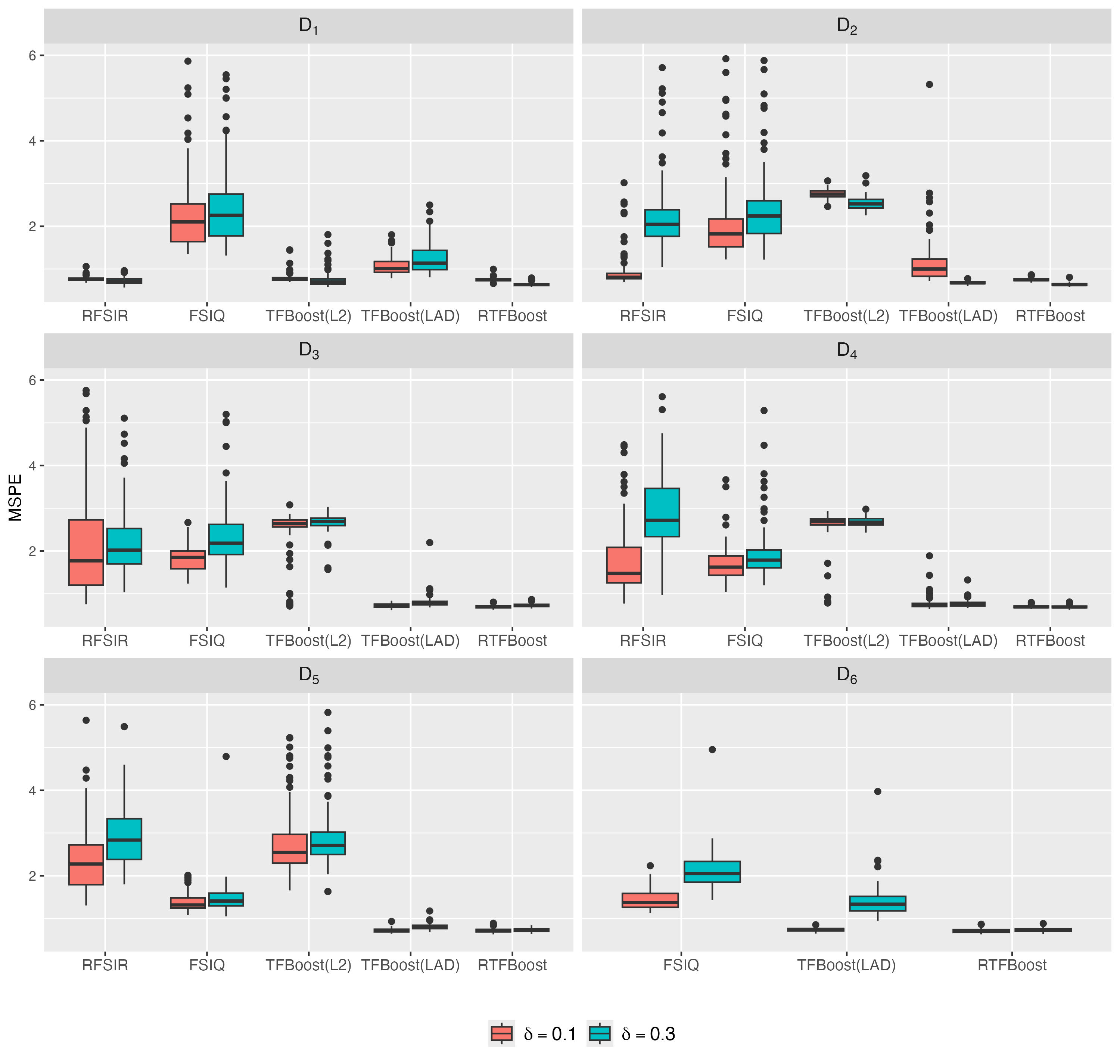}
        \vspace{-0.1cm}
	\caption{Test MSPEs based on 100 simulation runs for data generated from model ($M_1$, $F_3$) under settings $D_1$ to $D_6$ with $\delta \in \{0.1, 0.3\}$.}
	\label{fig:x1:g3}
\end{figure}

\begin{figure}[H] 
\centering
	\includegraphics[height=0.27\textheight]{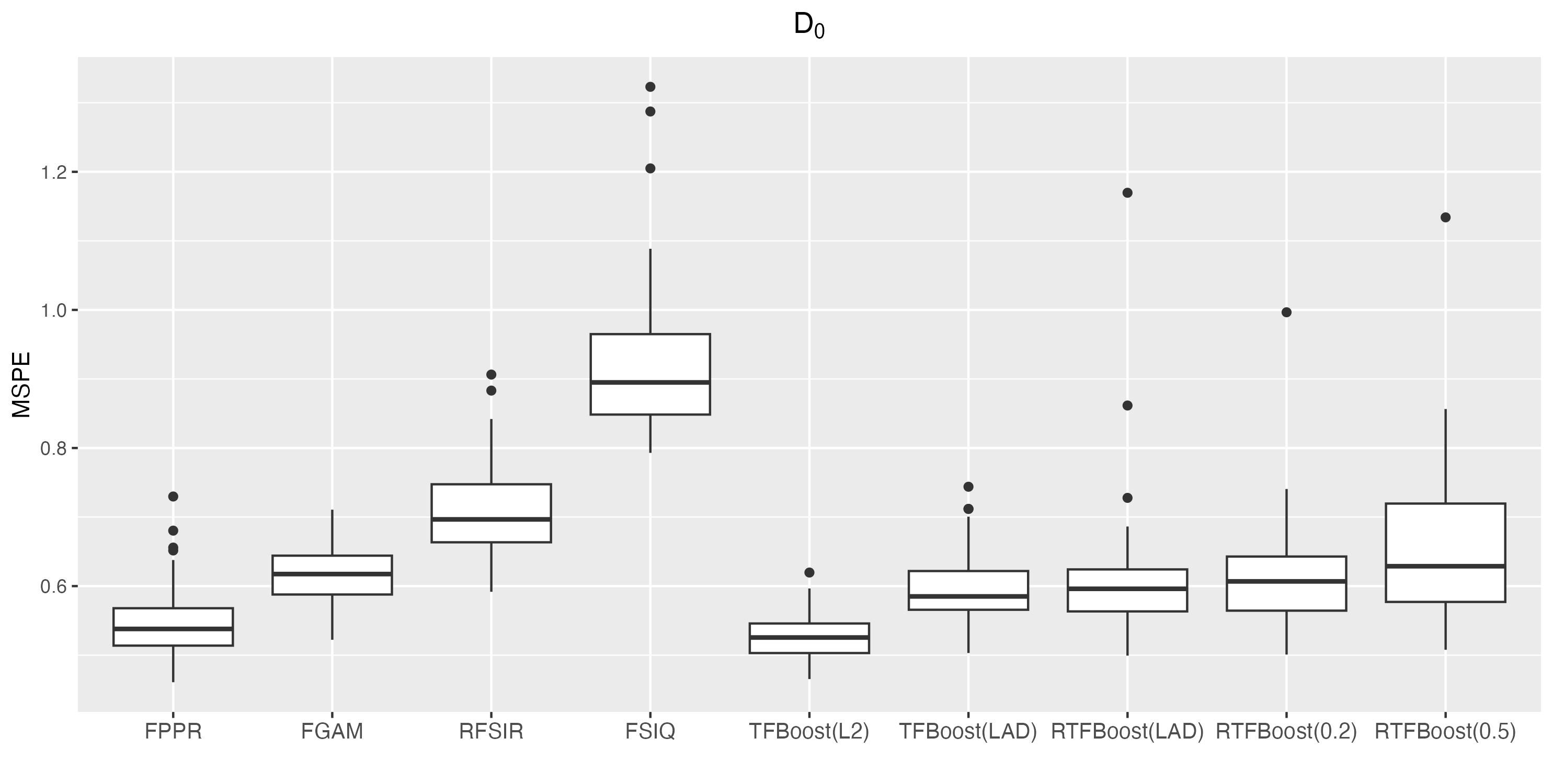}
    \vspace{-0.1cm}
	\caption{Test MSPEs based on 100 simulation runs for data generated from model ($M_1$, $F_4$) under setting $D_0$.}
	\label{fig:x1:g4:d0}
\end{figure}

\begin{figure}[H] 
\centering
	\includegraphics[height=0.5\textheight]{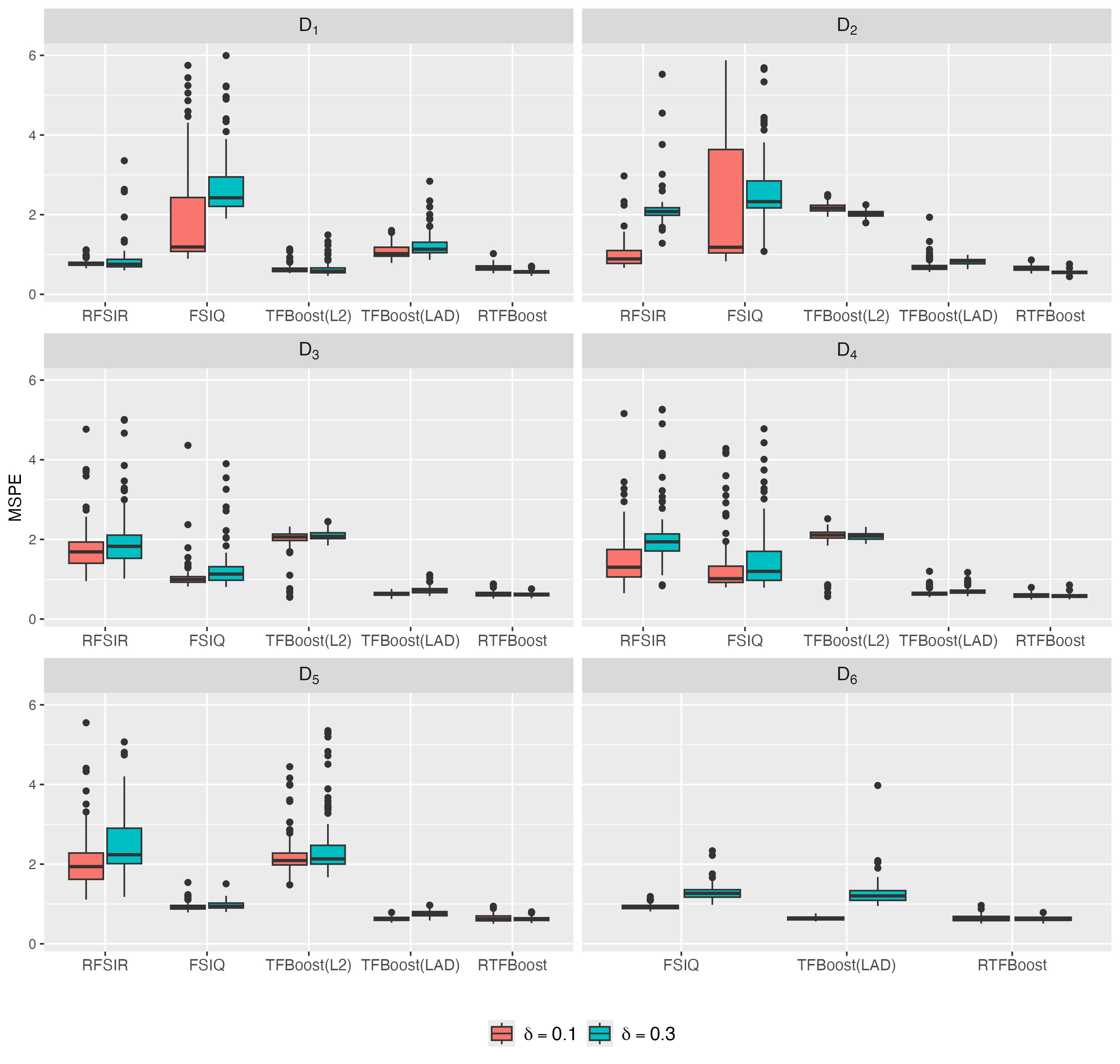}
        \vspace{-0.1cm}
	\caption{Test MSPEs based on 100 simulation runs for data generated from model ($M_1$, $F_4$) under settings $D_1$ to $D_6$ with $\delta \in \{0.1, 0.3\}$.}
	\label{fig:x1:g4}
\end{figure}

\begin{figure}[H] 
\centering
	\includegraphics[height=0.27\textheight]{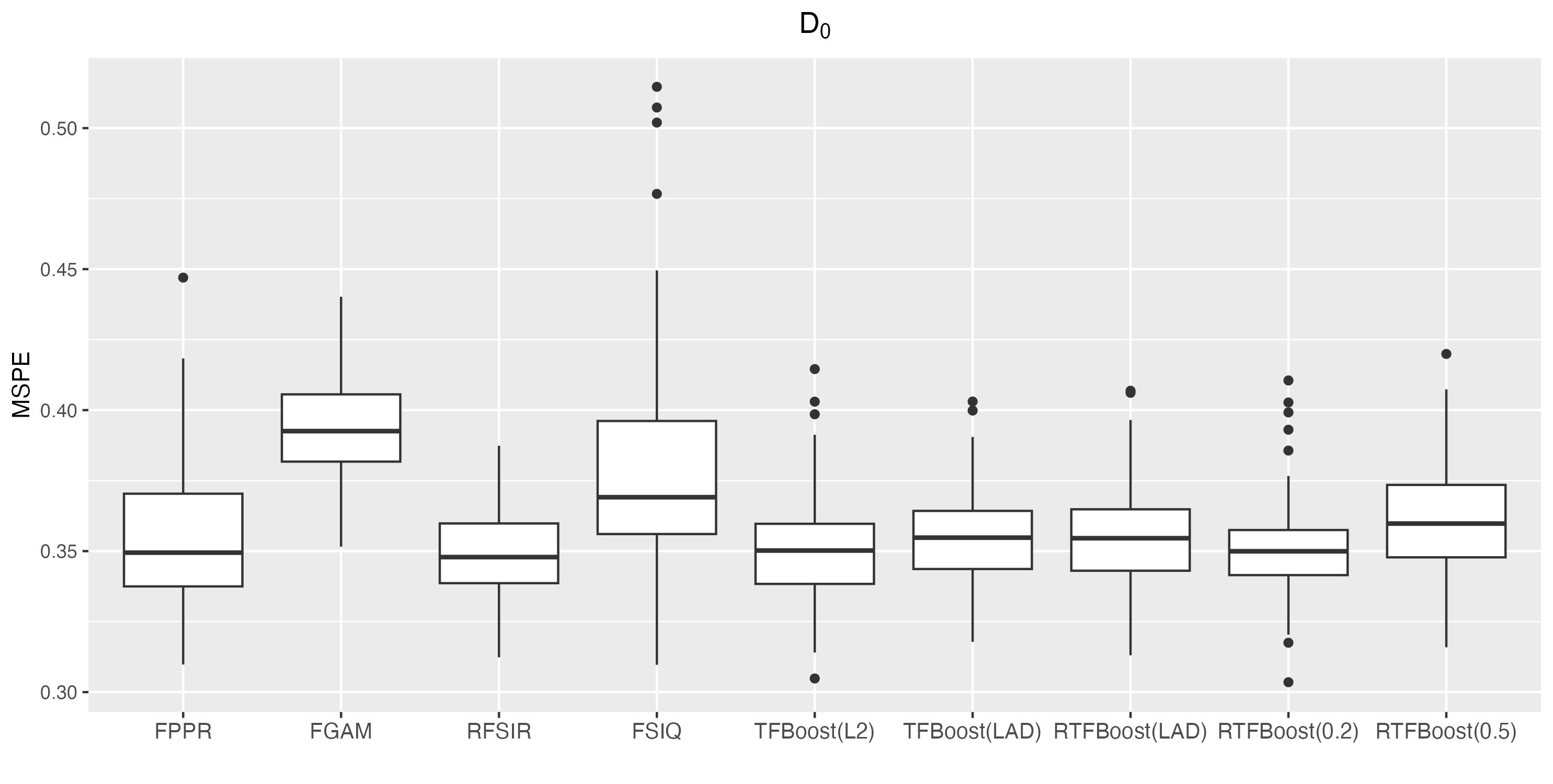}
    \vspace{-0.1cm}
	\caption{Test MSPEs based on 100 simulation runs for data generated from model ($M_2$, $F_1$) under setting $D_0$.}
	\label{fig:x2:g1:d0}
\end{figure}

\begin{figure}[H] 
\centering
	\includegraphics[height=0.5\textheight]{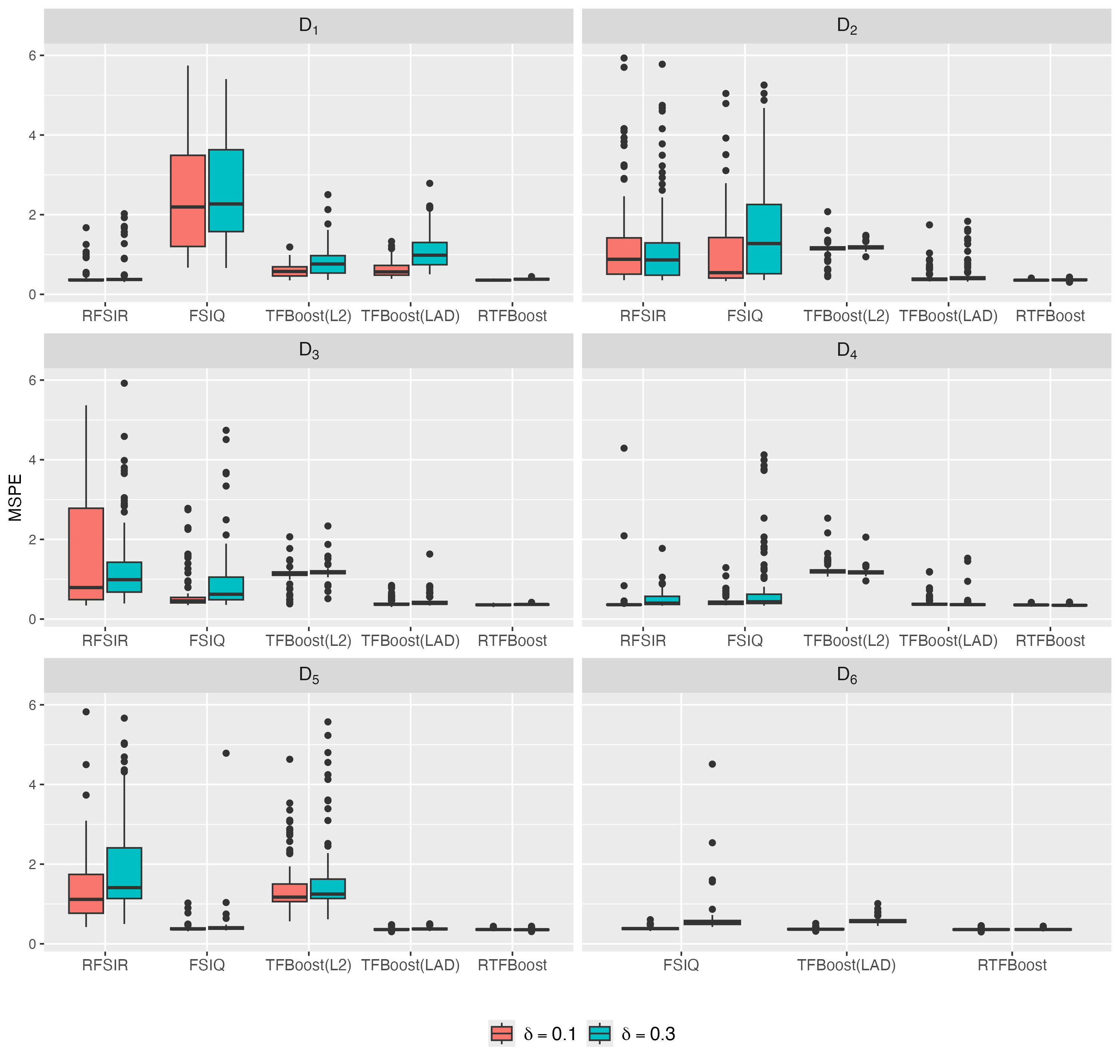}
        \vspace{-0.1cm}
	\caption{Test MSPEs based on 100 simulation runs for data generated from model ($M_2$, $F_1$) under settings $D_1$ to $D_6$ with $\delta \in \{0.1, 0.3\}$.}
	\label{fig:x2:g1}
\end{figure}

\begin{figure}[H] 
\centering
	\includegraphics[height=0.27\textheight]{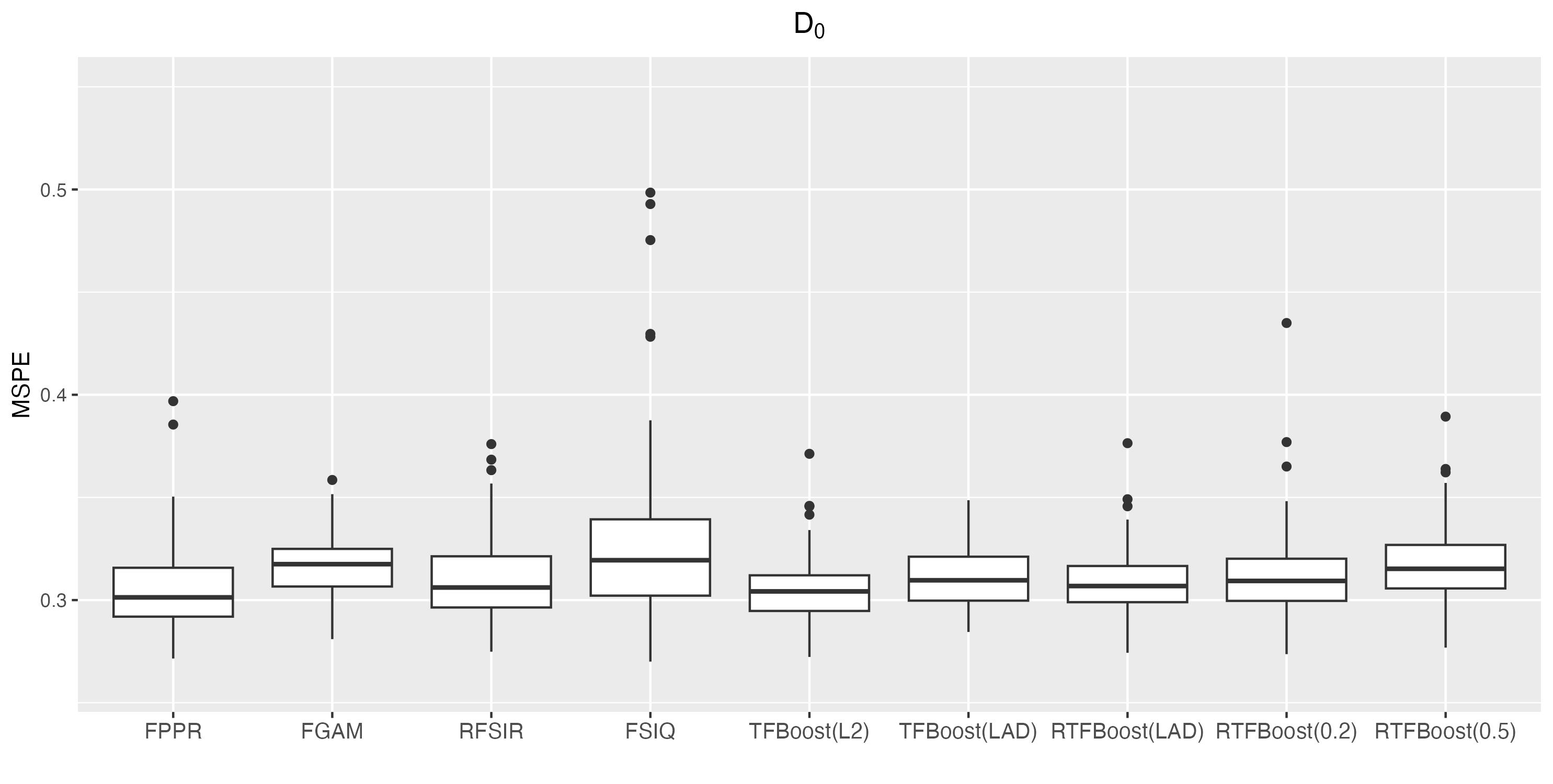}
    \vspace{-0.1cm}
	\caption{Test MSPEs based on 100 simulation runs for data generated from model ($M_2$, $F_2$) under setting $D_0$.}
	\label{fig:x2:g2:d0}
\end{figure}

\begin{figure}[H] 
\centering
	\includegraphics[height=0.5\textheight]{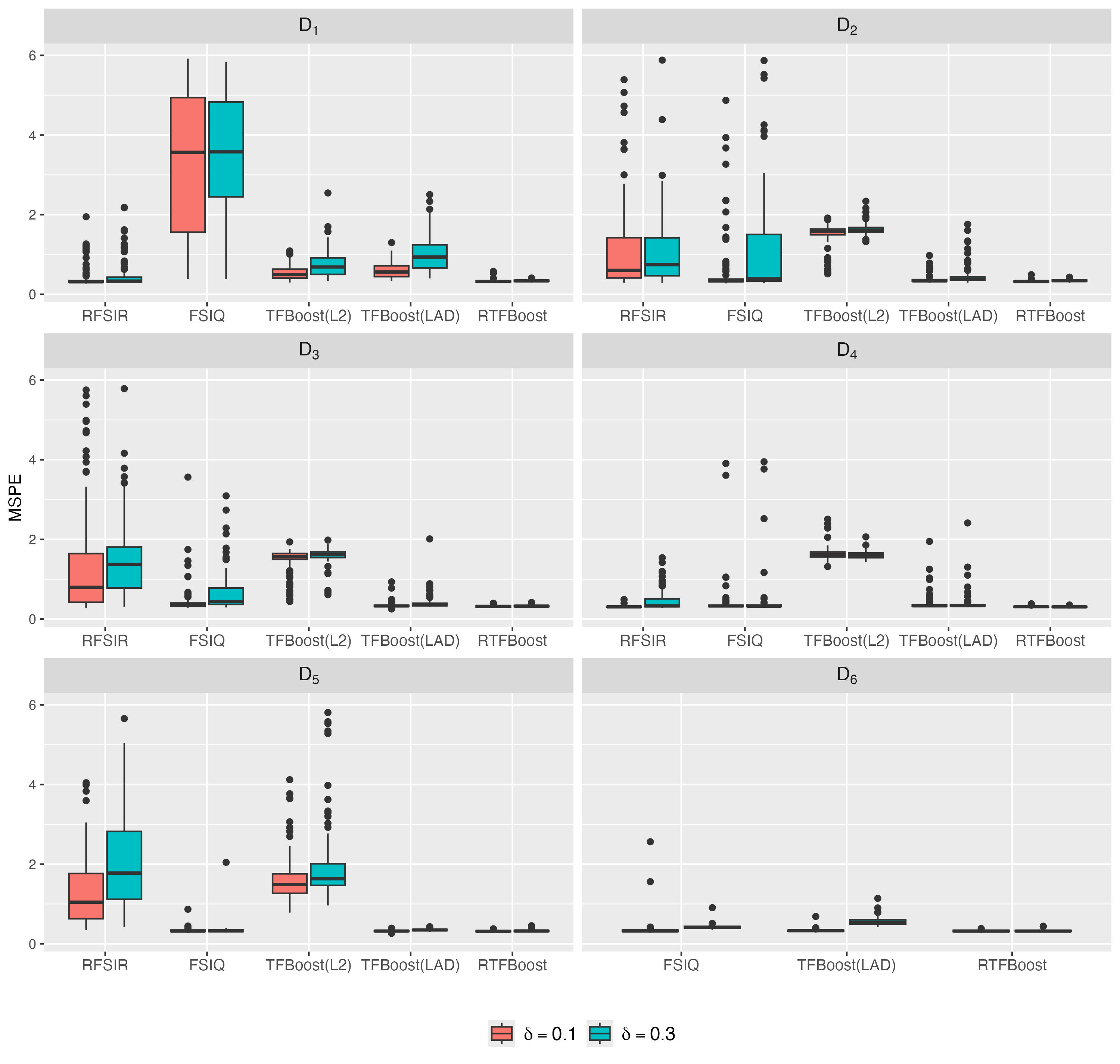}
        \vspace{-0.1cm}
	\caption{Test MSPEs based on 100 simulation runs for data generated from model ($M_2$, $F_2$) under settings $D_1$ to $D_6$ with $\delta \in \{0.1, 0.3\}$.}
	\label{fig:x2:g2}
\end{figure}

\begin{figure}[H] 
\centering
	\includegraphics[height=0.27\textheight]{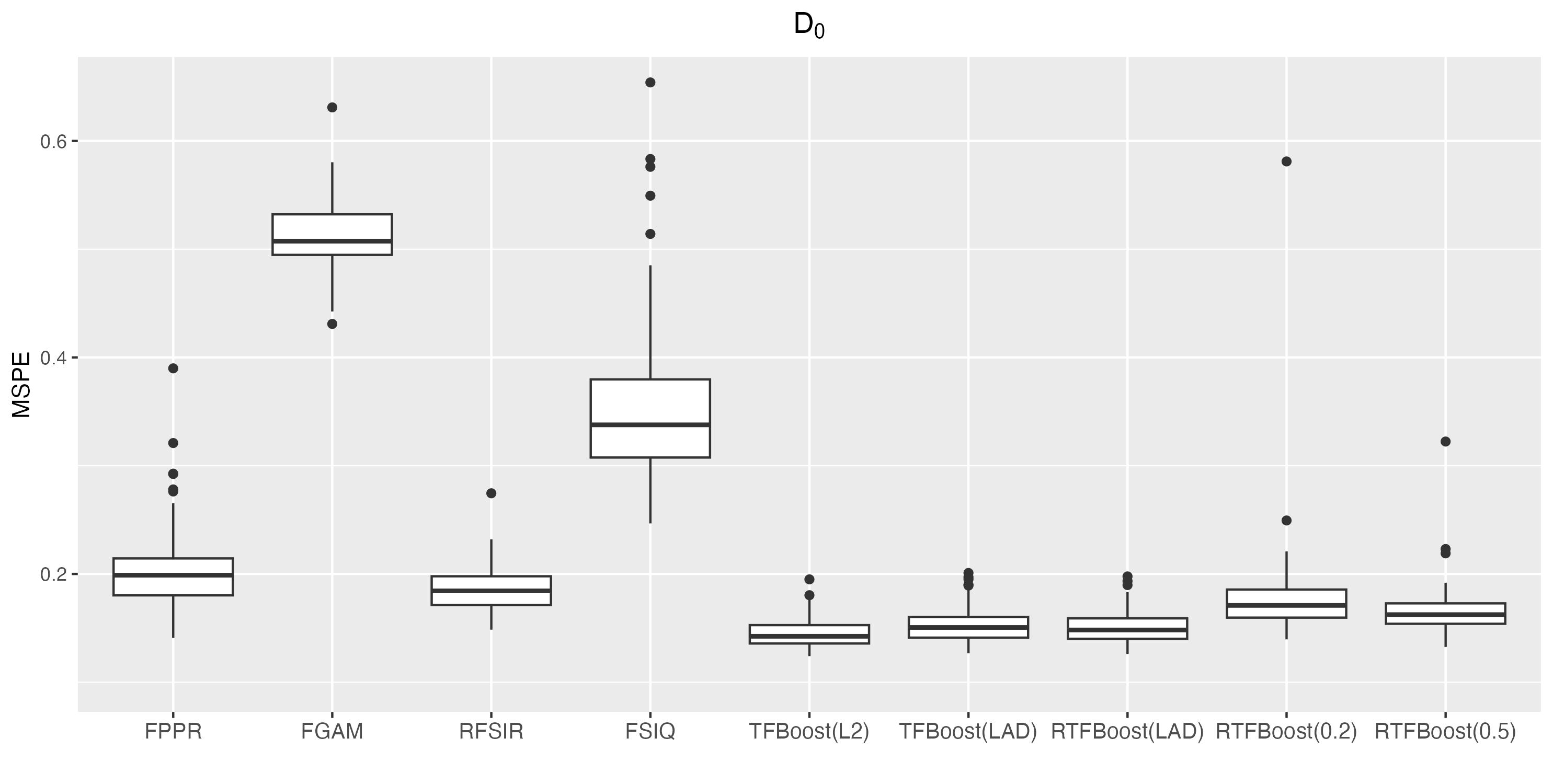}
    \vspace{-0.1cm}
	\caption{Test MSPEs based on 100 simulation runs for data generated from model ($M_2$, $F_3$) under setting $D_0$.}
	\label{fig:x2:g3:d0}
\end{figure}

\begin{figure}[H] 
\centering
	\includegraphics[height=0.5\textheight]{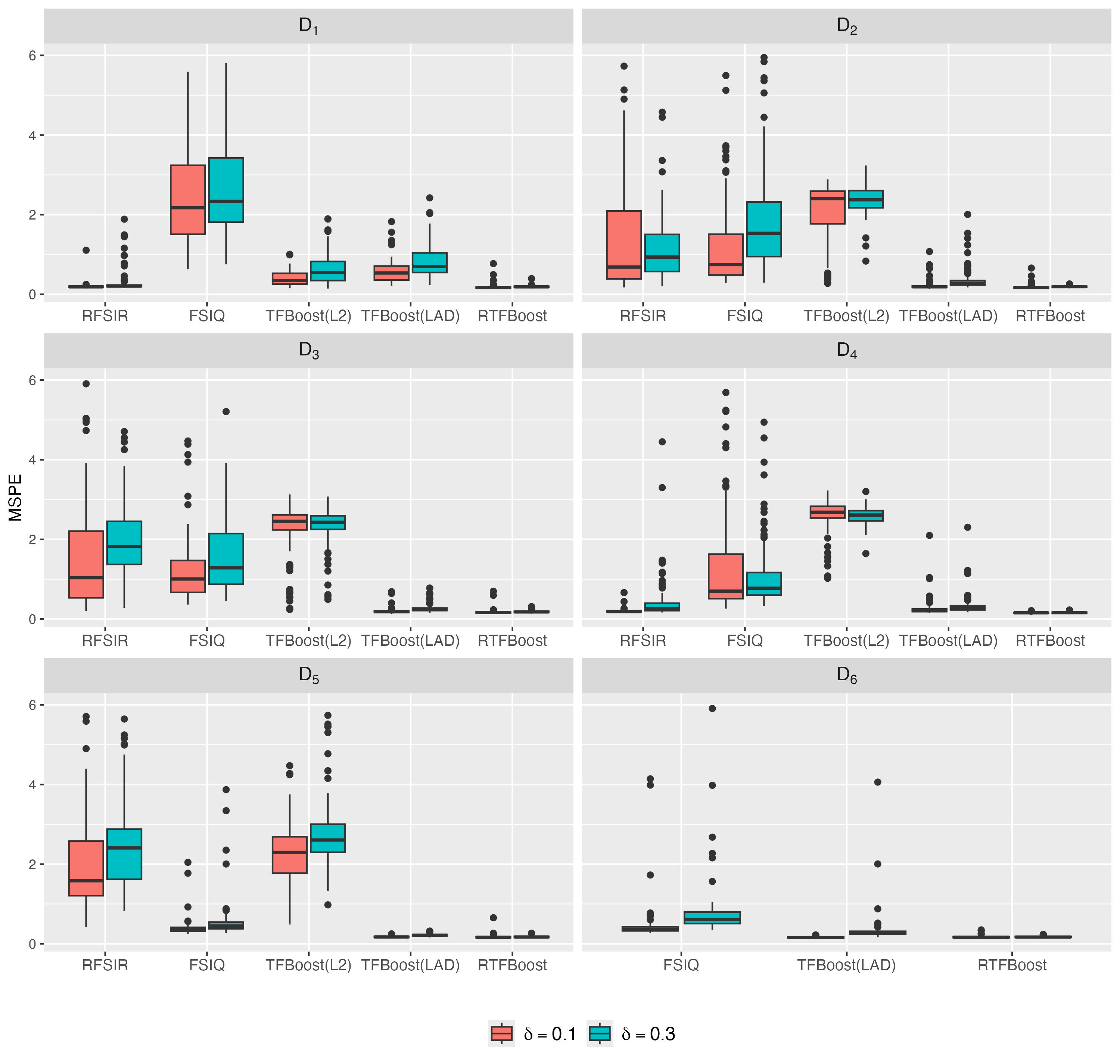}
        \vspace{-0.1cm}
	\caption{Test MSPEs based on 100 simulation runs for data generated from model ($M_2$, $F_3$) under settings $D_1$ to $D_6$ with $\delta \in \{0.1, 0.3\}$.}
	\label{fig:x2:g3}
\end{figure}

\begin{figure}[H] 
\centering
	\includegraphics[height=0.27\textheight]{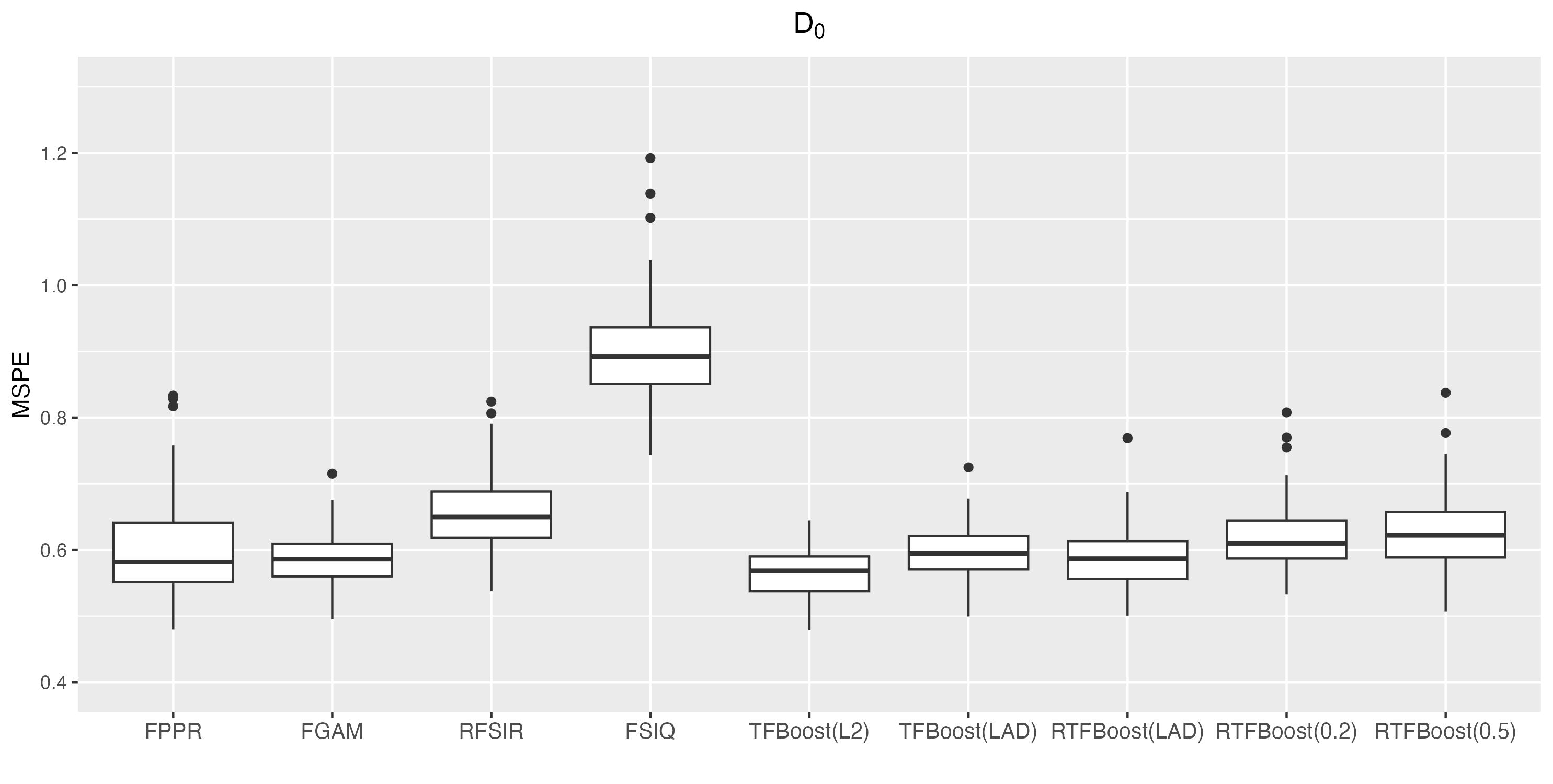}
    \vspace{-0.1cm}
	\caption{Test MSPEs based on 100 simulation runs for data generated from model ($M_2$, $F_4$) under setting $D_0$.}
	\label{fig:x2:g4:d0}
\end{figure}

\begin{figure}[H] 
\centering
	\includegraphics[height=0.5\textheight]{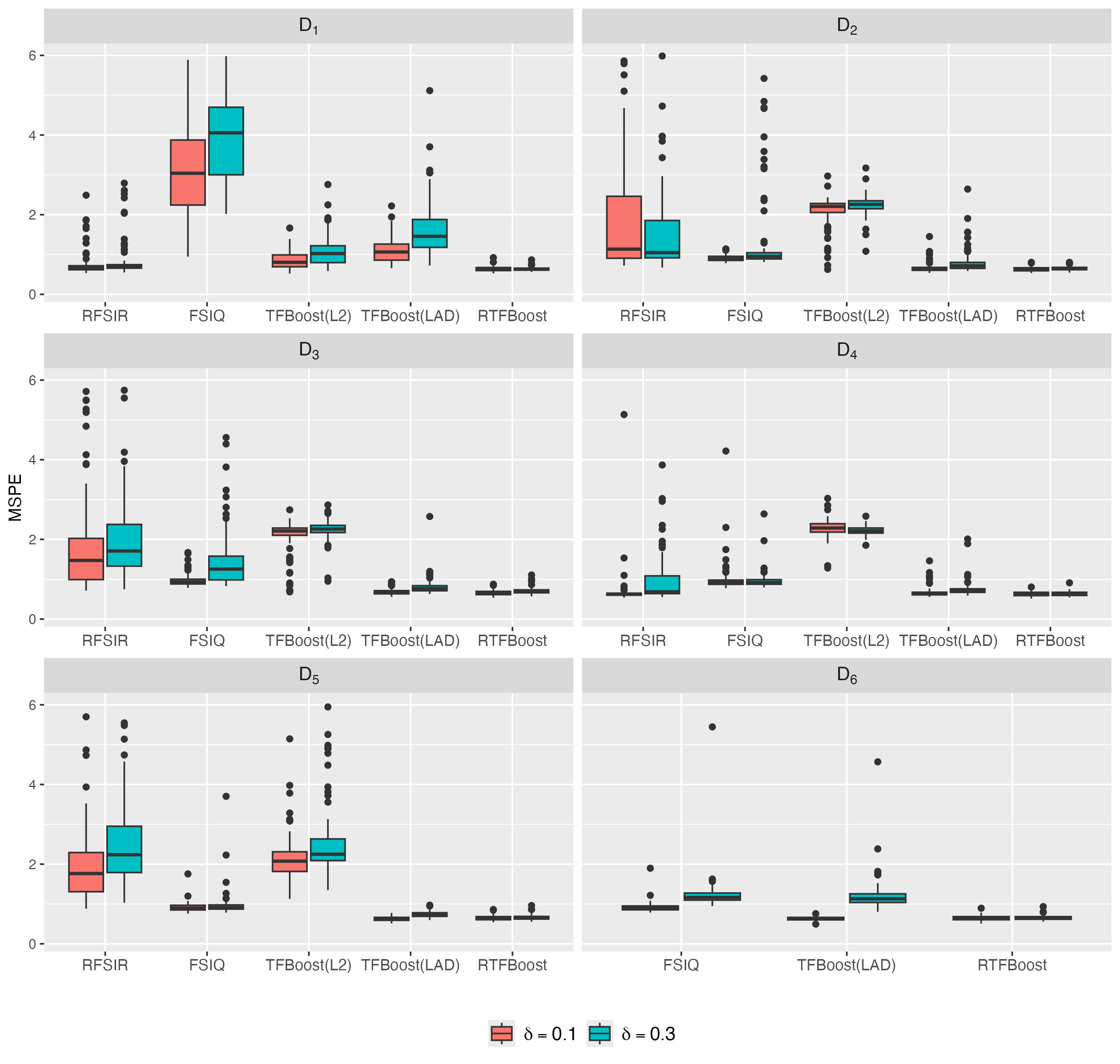}
        \vspace{-0.1cm}
	\caption{Test MSPEs based on 100 simulation runs for data generated from model ($M_2$, $F_4$) under settings $D_1$ to $D_6$ with $\delta \in \{0.1, 0.3\}$.}
	\label{fig:x2:g4}
\end{figure}

We provide an illustration of the functional outliers under the ${M_2}$ setting in \Cref{chap4:fig:m2}. Boxplots of prediction errors on test sets for both the clean and contaminated settings are presented for the full set of simulation configurations. 
\begin{itemize}
   \item $(M_1,F_1)$, $(M_1,F_2)$, $(M_1,F_3)$, and $(M_1,F_4)$ in \Cref{fig:x1:g1:d0,fig:x1:g1}, \Cref{fig:x1:g2:d0,fig:x1:g2}, \Cref{fig:x1:g3:d0,fig:x1:g3}, and \Cref{fig:x1:g4:d0,fig:x1:g4}, respectively;
   \item $(M_2,F_1)$, $(M_2,F_2)$, $(M_2,F_3)$, and $(M_2,F_4)$ in \Cref{fig:x2:g1:d0,fig:x2:g1}, \Cref{fig:x2:g2:d0,fig:x2:g2}, \Cref{fig:x2:g3:d0,fig:x2:g3}, and \Cref{fig:x2:g4:d0,fig:x2:g4}, respectively.
\end{itemize}

For each configuration, results for the clean setting ($D_0$) are presented first, followed by the  results for the contaminated settings ($D_1$--$D_6$). For the clean settings, we exclude \texttt{MFLM} and \texttt{RFPLM}, two linear robust methods, from the boxplots due to their poor performance across settings. For the contaminated settings, we likewise omit methods with poor performance for readability and focus on comparisons among \texttt{RFSIR}, \texttt{FSIQ}, \texttt{TFBoost(L2)}, \texttt{TFBoost(LAD)}, and \texttt{RTFBoost(0.5)} in the boxplots. 
The summary statistics of prediction errors for all methods is provided in \Cref{tt:x1:g1,tt:x1:g2,tt:x1:g3,tt:x1:g4,tt:x2:g1,tt:x2:g2,tt:x2:g3,tt:x2:g4}. For the contaminated settings $D_1$--$D_6$, \Cref{tt:compare:1} and \Cref{tt:compare:2} provide further comparisons between \texttt{TFBoost(LAD)} and \texttt{RTFBoost} under the $M_1$ and $M_2$ settings, respectively.

We list the methods considered for comparison below. For brevity, in \Cref{fig:x1:g1,fig:x1:g2,fig:x1:g3,fig:x1:g4,fig:x2:g1,fig:x2:g2,fig:x2:g3,fig:x2:g4}, the name ``\texttt{RTFBoost}'' is used to denote ``\texttt{RTFBoost(0.5)}''. 

\begin{itemize}[leftmargin=1.5em,parsep=0pt]
\raggedright
\setlength\itemsep{0em}
\item \texttt{FPPR}: functional projection pursuit regression \citep{ferraty2013functional};
\item \texttt{FGAM}: functional generalized additive regression \citep{mclean2014functional}; 
\item \texttt{MFLM}: an M-estimator for partial-functional linear regression models \citep{huang2015sieve}; 
\item \texttt{RFPLM}: an MM-estimator for partial-functional linear regression models \citep{boente2020robust};
\item \texttt{RFSIR}: robust functional sliced inverse regression \citep{wang2017robust};
\item \texttt{FSIQ}: functional single-index quantile regression \citep{sang2020functional}; 
\item  \texttt{TFBoost(L2)}:  tree-based functional boosting with the squared loss  \citep{ju2024tree};
\item  \texttt{TFBoost(LAD)}:  tree-based functional boosting with the LAD loss  \citep{ju2024tree};
\item  \texttt{RTFBoost}:  the proposed robust tree-based functional boosting with $\kappa = 0.5$ in Stage 1;  in \Cref{fig:x1:g1,fig:x1:g2,fig:x1:g3,fig:x1:g4,fig:x2:g1,fig:x2:g2,fig:x2:g3,fig:x2:g4};
\item  \texttt{RTFBoost(LAD)}:  a variant  of the proposed robust tree-based functional boosting with \texttt{TFBoost(LAD)} used as Stage 1;  in \Cref{tt:x1:g1,tt:x1:g2,tt:x1:g3,tt:x1:g4,tt:x2:g1,tt:x2:g2,tt:x2:g3,tt:x2:g4}; 
 \item  \texttt{RTFBoost(0.2)}:  the proposed robust tree-based functional boosting with $\kappa = 0.2$ in Stage 1;  in \Cref{tt:x1:g1,tt:x1:g2,tt:x1:g3,tt:x1:g4,tt:x2:g1,tt:x2:g2,tt:x2:g3,tt:x2:g4}; \item  \texttt{RTFBoost(0.5)}:  the proposed robust tree-based functional boosting with $\kappa = 0.5$ in Stage 1;  in \Cref{tt:x1:g1,tt:x1:g2,tt:x1:g3,tt:x1:g4,tt:x2:g1,tt:x2:g2,tt:x2:g3,tt:x2:g4};
\end{itemize}

\newpage

\begin{table}[H] 
\centering\footnotesize
\begin{tabular}{llccccccccccc}
  \hline
&  & \multirow{2}{*}{FPPR} & \multirow{2}{*}{FGAM} &  \multirow{2}{*}{MFLM}  & \multirow{2}{*}{RFPLM}& \multirow{2}{*}{RFSIR} & \multirow{2}{*}{FSIQ} & TFBoost & TFBoost & RTFBoost & RTFBoost & RTFBoost \\ 
&  &  & & &  &  &  & (L2) & (LAD) & (LAD) & (0.2) & (0.5) \\ 
   \hline
\multirow{2}{*}{$D_0$} & mean & 0.45 & 0.48 & 0.60 & 0.60 & 0.46 & 0.48 & 0.45 & 0.45 & 0.45 & 0.45 & 0.46 \\ 
   & sd & (0.02) & (0.02) & (0.02) & (0.03) & (0.04) & (0.04) & (0.02) & (0.03) & (0.03) & (0.02) & (0.03) \\ 
  \multirow{2}{*}{$D_1$(0.1)} & mean & 1.01 & 1.67 & 11.47 & 0.63 & 0.50 & 0.57 & 0.56 & 0.72 & 0.71 & 0.48 & 0.48 \\ 
   & sd & (0.66) & (0.47) & (0.52) & (0.02) & (0.03) & (0.05) & (0.12) & (0.19) & (0.18) & (0.01) & (0.02) \\ 
  \multirow{2}{*}{$D_1$(0.3)} & mean & 2.25 & 2.45 & 13.95 & 0.55 & 0.47 & 13.94 & 0.52 & 0.84 & 0.81 & 0.58 & 0.44 \\ 
   & sd & (4.04) & (0.66) & (0.58) & (0.02) & (0.27) & (16.73) & (0.23) & (0.31) & (0.31) & (0.12) & (0.03) \\ 
  \multirow{2}{*}{$D_2$(0.1)} & mean & 3.36 & 2.69 & 1.36 & 0.63 & 0.83 & 0.53 & 1.51 & 0.88 & 0.89 & 0.48 & 0.49 \\ 
   & sd & (2.64) & (0.50) & (0.09) & (0.02) & (0.55) & (0.05) & (0.06) & (0.52) & (0.52) & (0.01) & (0.02) \\ 
  \multirow{2}{*}{$D_2$(0.3)} & mean & 0.88 & 3.73 & 2.20 & 0.55 & 1.87 & 1.96 & 1.47 & 0.46 & 0.46 & 0.44 & 0.41 \\ 
   & sd & (0.11) & (0.22) & (0.13) & (0.02) & (1.65) & (4.66) & (0.07) & (0.02) & (0.02) & (0.03) & (0.02) \\ 
  \multirow{2}{*}{$D_3$(0.1)} & mean & 1.33 & 1.10 & 0.96 & 0.60 & 1.50 & 0.57 & 1.37 & 0.47 & 0.47 & 0.45 & 0.46 \\ 
   & sd & (1.32) & (2.05) & (0.30) & (0.03) & (2.04) & (0.29) & (0.25) & (0.03) & (0.04) & (0.02) & (0.03) \\ 
  \multirow{2}{*}{$D_3$(0.3)} & mean & 1.71 & 1.55 & 1.25 & 0.60 & 1.32 & 0.65 & 1.47 & 0.50 & 0.49 & 0.54 & 0.47 \\ 
   & sd & (1.67) & (0.74) & (0.68) & (0.03) & (1.56) & (0.19) & (0.07) & (0.12) & (0.11) & (0.11) & (0.03) \\ 
  \multirow{2}{*}{$D_4$(0.1)} & mean & 4.69 & 1.41 & 0.84 & 0.62 & 1.02 & 0.77 & 1.45 & 0.51 & 0.51 & 0.44 & 0.45 \\ 
   & sd & (2.50) & (1.17) & (0.07) & (0.04) & (0.71) & (0.86) & (0.16) & (0.12) & (0.12) & (0.01) & (0.02) \\ 
  \multirow{2}{*}{$D_4$(0.3)} & mean & 7.49 & 2.41 & 1.10 & 0.74 & 1.65 & 0.86 & 1.44 & 0.47 & 0.45 & 0.68 & 0.44 \\ 
   & sd & (6.33) & (1.25) & (0.22) & (0.02) & (3.11) & (1.23) & (0.06) & (0.05) & (0.03) & (0.31) & (0.02) \\ 
  \multirow{2}{*}{$D_5$(0.1)} & mean & 2.68 & 1.46 & 0.75 & 0.60 & 1.28 & 0.49 & 1.61 & 0.46 & 0.46 & 0.45 & 0.46 \\ 
   & sd & (1.98) & (0.74) & (0.04) & (0.03) & (0.69) & (0.05) & (0.73) & (0.03) & (0.03) & (0.03) & (0.03) \\ 
  \multirow{2}{*}{$D_5$(0.3)} & mean & 7.48 & 2.96 & 0.89 & 0.60 & 2.13 & 0.51 & 2.00 & 0.48 & 0.47 & 2.20 & 0.46 \\ 
   & sd & (6.64) & (1.95) & (0.21) & (0.03) & (1.82) & (0.07) & (1.53) & (0.03) & (0.03) & (1.58) & (0.03) \\ 
  \multirow{2}{*}{$D_6$(0.1)} & mean & 11.67 & 10.26 & 1.05 & 0.60 & 15.65 & 0.50 & 6.18 & 0.47 & 0.46 & 0.45 & 0.46 \\ 
   & sd & (2.59) & (0.73) & (0.13) & (0.03) & (6.03) & (0.05) & (2.47) & (0.02) & (0.03) & (0.03) & (0.02) \\ 
  \multirow{2}{*}{$D_6$(0.3)} & mean & 85.09 & 83.12 & 17.57 & 0.60 & 89.54 & 0.82 & 63.87 & 0.77 & 0.52 & 47.46 & 0.46 \\ 
   & sd & (4.38) & (2.20) & (4.08) & (0.03) & (7.52) & (1.30) & (8.06) & (0.16) & (0.12) & (8.09) & (0.03) \\ 
   \hline
      \end{tabular}
\caption{Summary statistics (mean and standard deviation) of test MSPEs for data generated from ($M_1$, $F_1$), based on 100 simulation runs for  $D_0$ to $D_6$ and $\delta \in \{0.1, 0.3\}$.} 
\label{tt:x1:g1}
\end{table}

\newpage

\begin{table}[H]
\centering\footnotesize
\begin{tabular}{llccccccccccc}
  \hline
&  & \multirow{2}{*}{FPPR} & \multirow{2}{*}{FGAM} &  \multirow{2}{*}{MFLM}  & \multirow{2}{*}{RFPLM}& \multirow{2}{*}{RFSIR} & \multirow{2}{*}{FSIQ} & TFBoost & TFBoost & RTFBoost & RTFBoost & RTFBoost \\ 
&  &  & & &  &  &  & (L2) & (LAD) & (LAD) & (0.2) & (0.5) \\ 
   \hline
  \multirow{2}{*}{$D_0$} & mean & 0.41 & 0.37 & 3.49 & 3.50 & 0.37 & 0.45 & 0.37 & 0.38 & 0.38 & 0.39 & 0.40 \\ 
   & sd & (0.03) & (0.02) & (0.15) & (0.15) & (0.03) & (0.04) & (0.02) & (0.02) & (0.05) & (0.03) & (0.02) \\ 
  \multirow{2}{*}{$D_1$(0.1)} & mean & 1.33 & 1.55 & 14.31 & 3.51 & 0.40 & 0.59 & 0.44 & 0.65 & 0.62 & 0.40 & 0.42 \\ 
   & sd & (3.90) & (0.48) & (0.70) & (0.16) & (0.03) & (0.44) & (0.08) & (0.20) & (0.20) & (0.02) & (0.03) \\ 
  \multirow{2}{*}{$D_1$(0.3)} & mean & 1.69 & 2.40 & 16.89 & 18.71 & 0.41 & 29.42 & 0.45 & 0.73 & 0.68 & 0.54 & 0.37 \\ 
   & sd & (1.59) & (0.66) & (0.76) & (1.00) & (0.12) & (21.26) & (0.19) & (0.29) & (0.24) & (0.19) & (0.02) \\ 
  \multirow{2}{*}{$D_2$(0.1)} & mean & 1.00 & 2.72 & 4.48 & 3.51 & 0.92 & 0.47 & 1.82 & 0.59 & 0.71 & 0.40 & 0.42 \\ 
   & sd & (0.40) & (0.52) & (0.23) & (0.16) & (0.98) & (0.04) & (0.12) & (0.36) & (0.54) & (0.02) & (0.03) \\ 
  \multirow{2}{*}{$D_2$(0.3)} & mean & 1.06 & 3.14 & 7.36 & 3.61 & 1.75 & 1.88 & 1.36 & 0.39 & 0.37 & 0.36 & 0.38 \\ 
   & sd & (0.14) & (0.59) & (1.03) & (1.69) & (1.36) & (5.84) & (0.12) & (0.02) & (0.02) & (0.02) & (0.02) \\ 
  \multirow{2}{*}{$D_3$(0.1)} & mean & 1.40 & 0.92 & 6.23 & 3.78 & 1.45 & 0.49 & 1.62 & 0.41 & 0.39 & 0.38 & 0.40 \\ 
   & sd & (1.27) & (1.96) & (1.76) & (0.25) & (1.78) & (0.11) & (0.27) & (0.03) & (0.04) & (0.02) & (0.04) \\ 
  \multirow{2}{*}{$D_3$(0.3)} & mean & 1.60 & 1.70 & 8.34 & 4.17 & 1.21 & 0.67 & 1.69 & 0.48 & 0.43 & 0.47 & 0.41 \\ 
   & sd & (1.48) & (0.79) & (1.27) & (0.18) & (1.11) & (0.71) & (0.13) & (0.14) & (0.11) & (0.08) & (0.03) \\ 
  \multirow{2}{*}{$D_4$(0.1)} & mean & 4.57 & 1.24 & 9.48 & 3.48 & 1.20 & 0.73 & 1.71 & 0.46 & 0.43 & 0.37 & 0.38 \\ 
   & sd & (2.32) & (1.15) & (0.54) & (0.14) & (1.09) & (0.85) & (0.29) & (0.24) & (0.24) & (0.02) & (0.02) \\ 
  \multirow{2}{*}{$D_4$(0.3)} & mean & 7.29 & 2.70 & 10.04 & 3.69 & 1.85 & 0.96 & 1.73 & 0.44 & 0.39 & 0.67 & 0.38 \\ 
   & sd & (5.02) & (1.27) & (0.86) & (0.94) & (1.62) & (2.09) & (0.09) & (0.05) & (0.03) & (0.42) & (0.02) \\ 
  \multirow{2}{*}{$D_5$(0.1)} & mean & 2.98 & 1.49 & 3.75 & 3.50 & 1.50 & 0.46 & 1.95 & 0.41 & 0.39 & 0.38 & 0.40 \\ 
   & sd & (1.96) & (0.71) & (0.34) & (0.16) & (1.23) & (0.06) & (0.90) & (0.03) & (0.02) & (0.02) & (0.03) \\ 
  \multirow{2}{*}{$D_5$(0.3)} & mean & 6.98 & 3.02 & 7.63 & 3.50 & 2.93 & 0.45 & 2.19 & 0.46 & 0.42 & 2.49 & 0.40 \\ 
   & sd & (5.93) & (1.93) & (1.44) & (0.16) & (4.53) & (0.03) & (1.36) & (0.05) & (0.05) & (2.02) & (0.02) \\ 
  \multirow{2}{*}{$D_6$(0.1)} & mean & 11.42 & 10.36 & 6.48 & 3.50 & 15.97 & 0.51 & 6.27 & 0.40 & 0.38 & 0.38 & 0.40 \\ 
   & sd & (2.57) & (0.73) & (1.76) & (0.16) & (6.02) & (0.56) & (2.46) & (0.02) & (0.02) & (0.02) & (0.02) \\ 
  \multirow{2}{*}{$D_6$(0.3)} & mean & 84.97 & 83.28 & 25.32 & 3.50 & 88.42 & 0.59 & 65.06 & 0.84 & 0.44 & 47.91 & 0.40 \\ 
   & sd & (5.73) & (2.13) & (4.49) & (0.16) & (6.85) & (0.06) & (8.89) & (1.30) & (0.06) & (8.88) & (0.02) \\ 
   \hline
   \end{tabular}
\caption{Summary statistics (mean and standard deviation) of test MSPEs for data generated from ($M_1$, $F_2$), based on 100 simulation runs for  $D_0$ to $D_6$ and $\delta \in \{0.1, 0.3\}$.} 
\label{tt:x1:g2}
\end{table}

\newpage

\begin{table}[H]
\centering\footnotesize
\begin{tabular}{llccccccccccc}
  \hline
&  & \multirow{2}{*}{FPPR} & \multirow{2}{*}{FGAM} &  \multirow{2}{*}{MFLM}  & \multirow{2}{*}{RFPLM}& \multirow{2}{*}{RFSIR} & \multirow{2}{*}{FSIQ} & TFBoost & TFBoost & RTFBoost & RTFBoost & RTFBoost \\ 
&  &  & & &  &  &  & (L2) & (LAD) & (LAD) & (0.2) & (0.5) \\ 
  \hline
  \multirow{2}{*}{$D_0$} & mean & 0.73 & 0.68 & 2.32 & 2.36 & 0.72 & 1.34 & 0.67 & 0.69 & 0.69 & 0.68 & 0.71 \\ 
   & sd & (0.06) & (0.04) & (0.11) & (0.12) & (0.05) & (0.20) & (0.03) & (0.04) & (0.04) & (0.04) & (0.05) \\ 
  \multirow{2}{*}{$D_1$(0.1)} & mean & 1.54 & 1.77 & 12.00 & 2.37 & 0.77 & 2.67 & 0.79 & 1.08 & 1.03 & 0.72 & 0.75 \\ 
   & sd & (2.75) & (0.43) & (0.58) & (0.10) & (0.05) & (2.15) & (0.11) & (0.22) & (0.22) & (0.02) & (0.04) \\ 
  \multirow{2}{*}{$D_1$(0.3)} & mean & 1.77 & 2.59 & 13.94 & 2.25 & 0.73 & 3.89 & 0.75 & 1.25 & 1.19 & 0.80 & 0.64 \\ 
   & sd & (3.82) & (0.58) & (0.58) & (0.12) & (0.08) & (5.85) & (0.19) & (0.37) & (0.40) & (0.18) & (0.04) \\ 
  \multirow{2}{*}{$D_2$(0.1)} & mean & 2.16 & 2.82 & 3.79 & 2.37 & 0.95 & 2.23 & 2.76 & 1.16 & 1.17 & 0.72 & 0.75 \\ 
   & sd & (1.30) & (0.53) & (0.24) & (0.10) & (0.41) & (1.54) & (0.11) & (0.60) & (0.62) & (0.03) & (0.04) \\ 
  \multirow{2}{*}{$D_2$(0.3)} & mean & 1.52 & 4.62 & 3.57 & 2.25 & 2.42 & 3.58 & 2.54 & 0.68 & 0.66 & 0.62 & 0.64 \\ 
   & sd & (0.12) & (0.23) & (0.17) & (0.12) & (1.41) & (3.52) & (0.15) & (0.03) & (0.03) & (0.02) & (0.03) \\ 
  \multirow{2}{*}{$D_3$(0.1)} & mean & 2.34 & 1.29 & 3.35 & 2.34 & 2.46 & 1.83 & 2.49 & 0.72 & 0.70 & 0.68 & 0.70 \\ 
   & sd & (1.15) & (2.07) & (0.51) & (0.11) & (2.05) & (0.31) & (0.53) & (0.05) & (0.05) & (0.04) & (0.04) \\ 
  \multirow{2}{*}{$D_3$(0.3)} & mean & 2.93 & 2.64 & 3.79 & 2.43 & 2.72 & 2.35 & 2.66 & 0.80 & 0.74 & 0.78 & 0.73 \\ 
   & sd & (1.45) & (0.74) & (0.88) & (0.42) & (2.72) & (0.72) & (0.21) & (0.16) & (0.12) & (0.10) & (0.04) \\ 
  \multirow{2}{*}{$D_4$(0.1)} & mean & 5.99 & 1.83 & 3.68 & 2.54 & 2.03 & 1.71 & 2.58 & 0.77 & 0.74 & 0.67 & 0.69 \\ 
   & sd & (3.84) & (1.43) & (0.27) & (0.30) & (1.72) & (0.42) & (0.45) & (0.15) & (0.21) & (0.02) & (0.03) \\ 
  \multirow{2}{*}{$D_4$(0.3)} & mean & 8.93 & 4.17 & 3.92 & 3.13 & 3.59 & 2.26 & 2.68 & 0.77 & 0.69 & 1.06 & 0.69 \\ 
   & sd & (4.89) & (1.41) & (0.50) & (0.25) & (3.23) & (2.28) & (0.10) & (0.08) & (0.04) & (0.63) & (0.03) \\ 
  \multirow{2}{*}{$D_5$(0.1)} & mean & 4.06 & 2.49 & 3.03 & 2.34 & 2.71 & 1.39 & 2.82 & 0.72 & 0.70 & 0.68 & 0.72 \\ 
   & sd & (2.51) & (0.78) & (0.16) & (0.11) & (2.18) & (0.22) & (0.86) & (0.05) & (0.05) & (0.04) & (0.05) \\ 
  \multirow{2}{*}{$D_5$(0.3)} & mean & 8.65 & 4.24 & 3.31 & 2.33 & 3.29 & 1.49 & 3.17 & 0.81 & 0.74 & 3.25 & 0.73 \\ 
   & sd & (6.18) & (1.89) & (0.40) & (0.11) & (1.43) & (0.40) & (1.57) & (0.07) & (0.06) & (1.66) & (0.04) \\ 
  \multirow{2}{*}{$D_6$(0.1)} & mean & 13.12 & 11.41 & 3.42 & 2.34 & 16.40 & 1.45 & 7.02 & 0.74 & 0.70 & 0.68 & 0.71 \\ 
   & sd & (2.89) & (0.79) & (0.26) & (0.11) & (5.94) & (0.26) & (2.54) & (0.04) & (0.04) & (0.04) & (0.05) \\ 
  \multirow{2}{*}{$D_6$(0.3)} & mean & 86.87 & 84.59 & 20.66 & 2.33 & 89.04 & 2.12 & 66.06 & 1.57 & 1.01 & 48.29 & 0.73 \\ 
   & sd & (6.02) & (2.31) & (4.22) & (0.11) & (6.41) & (0.42) & (9.54) & (1.31) & (1.35) & (8.53) & (0.04) \\ 
   \hline
   \end{tabular}
\caption{Summary statistics (mean and standard deviation) of test MSPEs for data generated from ($M_1$, $F_3$), based on 100 simulation runs for  $D_0$ to $D_6$ and $\delta \in \{0.1, 0.3\}$.} 
\label{tt:x1:g3}
\end{table}

\newpage

\begin{table}[H]
\centering\footnotesize
\begin{tabular}{llccccccccccc}
  \hline
&  & \multirow{2}{*}{FPPR} & \multirow{2}{*}{FGAM} &  \multirow{2}{*}{MFLM}  & \multirow{2}{*}{RFPLM}& \multirow{2}{*}{RFSIR} & \multirow{2}{*}{FSIQ} & TFBoost & TFBoost & RTFBoost & RTFBoost & RTFBoost \\ 
&  &  & & &  &  &  & (L2) & (LAD) & (LAD) & (0.2) & (0.5) \\ 
 \hline
  \multirow{2}{*}{$D_0$} & mean & 0.54 & 0.62 & 6.07 & 6.12 & 0.71 & 0.92 & 0.53 & 0.60 & 0.60 & 0.61 & 0.65 \\ 
   & sd & (0.05) & (0.04) & (0.25) & (0.26) & (0.06) & (0.10) & (0.03) & (0.05) & (0.08) & (0.07) & (0.10) \\ 
  \multirow{2}{*}{$D_1$(0.1)} & mean & 1.42 & 1.72 & 16.69 & 6.13 & 0.78 & 2.60 & 0.63 & 1.08 & 0.93 & 0.59 & 0.67 \\ 
   & sd & (1.36) & (0.47) & (0.81) & (0.28) & (0.09) & (2.52) & (0.10) & (0.18) & (0.18) & (0.04) & (0.08) \\ 
  \multirow{2}{*}{$D_1$(0.3)} & mean & 2.67 & 2.45 & 18.95 & 19.41 & 1.06 & 8.42 & 0.64 & 1.23 & 1.08 & 0.79 & 0.57 \\ 
   & sd & (4.83) & (0.59) & (0.85) & (0.93) & (1.90) & (12.34) & (0.17) & (0.32) & (0.26) & (0.12) & (0.05) \\ 
  \multirow{2}{*}{$D_2$(0.1)} & mean & 3.65 & 3.56 & 7.35 & 6.13 & 1.14 & 3.89 & 2.17 & 0.71 & 0.92 & 0.60 & 0.66 \\ 
   & sd & (2.40) & (0.52) & (0.39) & (0.28) & (0.99) & (3.66) & (0.10) & (0.17) & (0.52) & (0.04) & (0.07) \\ 
  \multirow{2}{*}{$D_2$(0.3)} & mean & 1.87 & 5.51 & 10.37 & 16.17 & 2.34 & 2.82 & 2.02 & 0.82 & 0.61 & 0.53 & 0.56 \\ 
   & sd & (0.29) & (0.38) & (1.33) & (6.49) & (1.04) & (1.57) & (0.09) & (0.08) & (0.04) & (0.04) & (0.05) \\ 
  \multirow{2}{*}{$D_3$(0.1)} & mean & 2.13 & 1.28 & 10.47 & 6.14 & 2.19 & 1.07 & 1.98 & 0.63 & 0.58 & 0.56 & 0.63 \\ 
   & sd & (1.15) & (1.99) & (1.99) & (0.26) & (2.04) & (0.39) & (0.34) & (0.05) & (0.05) & (0.04) & (0.07) \\ 
  \multirow{2}{*}{$D_3$(0.3)} & mean & 2.39 & 2.57 & 12.78 & 6.21 & 2.02 & 1.44 & 2.10 & 0.73 & 0.62 & 0.62 & 0.62 \\ 
   & sd & (1.31) & (0.83) & (1.71) & (0.28) & (0.88) & (1.07) & (0.12) & (0.09) & (0.08) & (0.06) & (0.05) \\ 
  \multirow{2}{*}{$D_4$(0.1)} & mean & 5.35 & 1.66 & 13.81 & 6.14 & 1.61 & 1.32 & 2.05 & 0.65 & 0.63 & 0.55 & 0.59 \\ 
   & sd & (2.62) & (1.08) & (0.81) & (0.32) & (1.33) & (0.75) & (0.32) & (0.09) & (0.27) & (0.03) & (0.06) \\ 
  \multirow{2}{*}{$D_4$(0.3)} & mean & 7.62 & 3.45 & 14.86 & 11.17 & 2.10 & 1.91 & 2.08 & 0.71 & 0.57 & 0.81 & 0.58 \\ 
   & sd & (4.84) & (1.25) & (1.26) & (2.01) & (0.88) & (2.23) & (0.10) & (0.09) & (0.04) & (0.45) & (0.05) \\ 
  \multirow{2}{*}{$D_5$(0.1)} & mean & 3.86 & 2.49 & 6.43 & 6.09 & 2.13 & 0.94 & 2.29 & 0.63 & 0.60 & 0.56 & 0.64 \\ 
   & sd & (2.68) & (0.75) & (0.41) & (0.26) & (1.00) & (0.11) & (0.65) & (0.05) & (0.06) & (0.04) & (0.09) \\ 
  \multirow{2}{*}{$D_5$(0.3)} & mean & 7.72 & 4.11 & 11.33 & 6.10 & 2.93 & 0.97 & 2.66 & 0.76 & 0.63 & 2.96 & 0.63 \\ 
   & sd & (5.72) & (2.00) & (1.57) & (0.28) & (1.77) & (0.10) & (1.28) & (0.08) & (0.06) & (2.16) & (0.05) \\ 
  \multirow{2}{*}{$D_6$(0.1)} & mean & 12.72 & 11.29 & 9.18 & 6.09 & 17.30 & 0.93 & 7.18 & 0.64 & 0.60 & 0.56 & 0.64 \\ 
   & sd & (2.54) & (0.77) & (1.93) & (0.26) & (6.52) & (0.07) & (2.60) & (0.05) & (0.05) & (0.04) & (0.08) \\ 
  \multirow{2}{*}{$D_6$(0.3)} & mean & 86.91 & 84.23 & 29.36 & 6.10 & 89.52 & 1.35 & 65.87 & 1.36 & 0.83 & 49.04 & 0.63 \\ 
   & sd & (5.24) & (2.46) & (4.83) & (0.28) & (6.82) & (0.66) & (8.80) & (0.95) & (1.22) & (8.79) & (0.05) \\ 
   \hline
      \end{tabular}
\caption{Summary statistics (mean and standard deviation) of test MSPEs for data generated from ($M_1$, $F_4$), based on 100 simulation runs for  $D_0$ to $D_6$ and $\delta \in \{0.1, 0.3\}$.} 
\label{tt:x1:g4}
\end{table}

\newpage

\begin{table}[H]
\centering\footnotesize
\begin{tabular}{llccccccccccc}
  \hline
&  & \multirow{2}{*}{FPPR} & \multirow{2}{*}{FGAM} &  \multirow{2}{*}{MFLM}  & \multirow{2}{*}{RFPLM}& \multirow{2}{*}{RFSIR} & \multirow{2}{*}{FSIQ} & TFBoost & TFBoost & RTFBoost & RTFBoost & RTFBoost \\ 
&  &  & & &  &  &  & (L2) & (LAD) & (LAD) & (0.2) & (0.5) \\ 
\hline
  \multirow{2}{*}{$D_0$} & mean & 0.35 & 0.39 & 0.45 & 0.45 & 0.35 & 0.38 & 0.35 & 0.36 & 0.35 & 0.35 & 0.36 \\ 
   & sd & (0.02) & (0.02) & (0.02) & (0.02) & (0.02) & (0.04) & (0.02) & (0.02) & (0.02) & (0.02) & (0.02) \\ 
  \multirow{2}{*}{$D_1$(0.1)} & mean & 1.09 & 0.40 & 0.45 & 0.45 & 0.41 & 3.28 & 0.60 & 0.64 & 0.63 & 0.35 & 0.36 \\ 
   & sd & (1.07) & (0.02) & (0.02) & (0.02) & (0.20) & (3.10) & (0.16) & (0.22) & (0.21) & (0.02) & (0.02) \\ 
  \multirow{2}{*}{$D_1$(0.3)} & mean & 1.44 & 0.41 & 0.47 & 0.49 & 0.47 & 3.41 & 0.83 & 1.09 & 1.04 & 0.83 & 0.38 \\ 
   & sd & (1.46) & (0.02) & (0.02) & (0.02) & (0.34) & (3.00) & (0.37) & (0.45) & (0.44) & (0.32) & (0.02) \\ 
  \multirow{2}{*}{$D_2$(0.1)} & mean & 3.30 & 3.26 & 0.53 & 0.44 & 1.66 & 1.14 & 1.13 & 0.43 & 0.41 & 0.35 & 0.36 \\ 
   & sd & (3.32) & (7.90) & (0.15) & (0.02) & (2.11) & (1.24) & (0.19) & (0.19) & (0.13) & (0.02) & (0.02) \\ 
  \multirow{2}{*}{$D_2$(0.3)} & mean & 3.53 & 1.50 & 0.91 & 0.46 & 1.31 & 3.29 & 1.19 & 0.50 & 0.47 & 0.90 & 0.37 \\ 
   & sd & (3.74) & (0.83) & (0.22) & (0.02) & (1.45) & (3.87) & (0.08) & (0.29) & (0.29) & (0.56) & (0.02) \\ 
  \multirow{2}{*}{$D_3$(0.1)} & mean & 2.64 & 5.72 & 0.72 & 0.45 & 2.08 & 0.64 & 1.12 & 0.40 & 0.39 & 0.35 & 0.36 \\ 
   & sd & (2.59) & (11.55) & (0.27) & (0.02) & (2.36) & (0.49) & (0.22) & (0.10) & (0.09) & (0.02) & (0.02) \\ 
  \multirow{2}{*}{$D_3$(0.3)} & mean & 2.67 & 1.50 & 1.21 & 0.53 & 2.04 & 1.01 & 1.19 & 0.44 & 0.42 & 0.64 & 0.37 \\ 
   & sd & (3.41) & (0.95) & (0.52) & (0.04) & (4.33) & (1.11) & (0.18) & (0.16) & (0.15) & (0.30) & (0.02) \\ 
  \multirow{2}{*}{$D_4$(0.1)} & mean & 9.32 & 24.38 & 0.88 & 0.45 & 0.42 & 0.44 & 1.23 & 0.41 & 0.39 & 0.35 & 0.36 \\ 
   & sd & (4.93) & (66.83) & (0.06) & (0.01) & (0.43) & (0.14) & (0.19) & (0.13) & (0.09) & (0.01) & (0.02) \\ 
  \multirow{2}{*}{$D_4$(0.3)} & mean & 12.29 & 2.42 & 1.13 & 0.45 & 0.50 & 1.71 & 1.18 & 0.40 & 0.38 & 1.38 & 0.35 \\ 
   & sd & (6.64) & (1.11) & (0.26) & (0.02) & (0.21) & (4.84) & (0.11) & (0.17) & (0.15) & (0.82) & (0.02) \\ 
  \multirow{2}{*}{$D_5$(0.1)} & mean & 2.97 & 1.20 & 0.61 & 0.45 & 1.45 & 0.58 & 1.43 & 0.36 & 0.36 & 0.35 & 0.36 \\ 
   & sd & (2.41) & (0.52) & (0.18) & (0.02) & (1.36) & (1.33) & (0.68) & (0.03) & (0.02) & (0.02) & (0.02) \\ 
  \multirow{2}{*}{$D_5$(0.3)} & mean & 7.25 & 2.75 & 0.95 & 0.45 & 2.36 & 0.45 & 1.88 & 0.38 & 0.37 & 1.97 & 0.36 \\ 
   & sd & (6.35) & (2.11) & (0.18) & (0.02) & (2.21) & (0.45) & (1.57) & (0.03) & (0.03) & (1.66) & (0.02) \\ 
  \multirow{2}{*}{$D_6$(0.1)} & mean & 11.61 & 9.95 & 1.04 & 0.45 & 13.05 & 0.39 & 5.82 & 0.37 & 0.36 & 0.35 & 0.36 \\ 
   & sd & (2.54) & (0.62) & (0.11) & (0.02) & (4.34) & (0.04) & (2.59) & (0.03) & (0.02) & (0.02) & (0.02) \\ 
  \multirow{2}{*}{$D_6$(0.3)} & mean & 86.63 & 82.49 & 23.79 & 0.45 & 87.65 & 0.77 & 64.56 & 1.23 & 0.94 & 45.83 & 0.36 \\ 
   & sd & (6.04) & (1.64) & (2.91) & (0.02) & (7.61) & (1.62) & (8.55) & (2.94) & (2.81) & (8.30) & (0.02) \\ 
   \hline
\end{tabular}
\caption{Summary statistics (mean and standard deviation) of test MSPEs for data generated from ($M_2$, $F_1$), based on 100 simulation runs for  $D_0$ to $D_6$ and $\delta \in \{0.1, 0.3\}$.} 
\label{tt:x2:g1}
\end{table}

\newpage

\begin{table}[H]
\centering\footnotesize
\begin{tabular}{llccccccccccc}
  \hline
&  & \multirow{2}{*}{FPPR} & \multirow{2}{*}{FGAM} &  \multirow{2}{*}{MFLM}  & \multirow{2}{*}{RFPLM}& \multirow{2}{*}{RFSIR} & \multirow{2}{*}{FSIQ} & TFBoost & TFBoost & RTFBoost & RTFBoost & RTFBoost \\ 
&  &  & & &  &  &  & (L2) & (LAD) & (LAD) & (0.2) & (0.5) \\ 
  \hline
  \multirow{2}{*}{$D_0$} & mean & 0.31 & 0.32 & 0.38 & 0.38 & 0.31 & 0.33 & 0.30 & 0.31 & 0.31 & 0.31 & 0.32 \\ 
   & sd & (0.02) & (0.01) & (0.02) & (0.02) & (0.02) & (0.04) & (0.02) & (0.01) & (0.04) & (0.02) & (0.02) \\ 
  \multirow{2}{*}{$D_1$(0.1)} & mean & 1.26 & 0.32 & 0.38 & 0.38 & 0.43 & 6.14 & 0.54 & 0.60 & 0.58 & 0.32 & 0.33 \\ 
   & sd & (1.69) & (0.02) & (0.02) & (0.02) & (0.30) & (3.94) & (0.17) & (0.20) & (0.19) & (0.02) & (0.04) \\ 
  \multirow{2}{*}{$D_1$(0.3)} & mean & 1.25 & 0.33 & 0.39 & 0.40 & 0.52 & 12.09 & 0.77 & 1.03 & 0.96 & 0.78 & 0.34 \\ 
   & sd & (1.34) & (0.02) & (0.02) & (0.02) & (0.40) & (10.50) & (0.35) & (0.45) & (0.43) & (0.29) & (0.02) \\ 
  \multirow{2}{*}{$D_2$(0.1)} & mean & 3.15 & 3.20 & 0.39 & 0.38 & 1.42 & 0.90 & 1.49 & 0.38 & 0.36 & 0.32 & 0.33 \\ 
   & sd & (3.47) & (7.73) & (0.03) & (0.02) & (2.19) & (2.29) & (0.31) & (0.12) & (0.10) & (0.02) & (0.03) \\ 
  \multirow{2}{*}{$D_2$(0.3)} & mean & 3.75 & 1.49 & 0.69 & 0.38 & 1.23 & 2.99 & 1.64 & 0.47 & 0.41 & 0.83 & 0.34 \\ 
   & sd & (4.08) & (0.88) & (0.66) & (0.02) & (1.43) & (4.56) & (0.14) & (0.26) & (0.23) & (0.52) & (0.02) \\ 
  \multirow{2}{*}{$D_3$(0.1)} & mean & 2.44 & 6.12 & 0.53 & 0.38 & 2.05 & 0.45 & 1.49 & 0.35 & 0.34 & 0.31 & 0.32 \\ 
   & sd & (2.45) & (15.05) & (0.43) & (0.02) & (2.47) & (0.39) & (0.30) & (0.08) & (0.09) & (0.02) & (0.02) \\ 
  \multirow{2}{*}{$D_3$(0.3)} & mean & 2.74 & 1.54 & 1.33 & 0.43 & 1.59 & 0.68 & 1.59 & 0.41 & 0.37 & 0.57 & 0.33 \\ 
   & sd & (3.63) & (0.89) & (1.13) & (0.05) & (1.10) & (0.53) & (0.21) & (0.19) & (0.16) & (0.30) & (0.02) \\ 
  \multirow{2}{*}{$D_4$(0.1)} & mean & 9.22 & 21.66 & 2.53 & 0.38 & 0.31 & 0.42 & 1.65 & 0.39 & 0.35 & 0.31 & 0.32 \\ 
   & sd & (3.96) & (58.29) & (0.22) & (0.02) & (0.02) & (0.49) & (0.18) & (0.22) & (0.12) & (0.01) & (0.02) \\ 
  \multirow{2}{*}{$D_4$(0.3)} & mean & 11.34 & 2.55 & 3.04 & 0.37 & 0.46 & 0.53 & 1.61 & 0.39 & 0.36 & 1.44 & 0.31 \\ 
   & sd & (6.91) & (1.24) & (0.41) & (0.02) & (0.27) & (0.98) & (0.10) & (0.25) & (0.23) & (0.82) & (0.02) \\ 
  \multirow{2}{*}{$D_5$(0.1)} & mean & 2.58 & 1.15 & 0.40 & 0.38 & 1.37 & 0.33 & 1.72 & 0.32 & 0.31 & 0.31 & 0.32 \\ 
   & sd & (2.04) & (0.51) & (0.03) & (0.02) & (1.01) & (0.06) & (1.05) & (0.02) & (0.02) & (0.02) & (0.02) \\ 
  \multirow{2}{*}{$D_5$(0.3)} & mean & 6.68 & 2.70 & 0.92 & 0.38 & 2.75 & 0.48 & 2.25 & 0.35 & 0.33 & 2.43 & 0.33 \\ 
   & sd & (6.78) & (2.10) & (0.95) & (0.02) & (3.11) & (1.34) & (2.16) & (0.03) & (0.03) & (2.17) & (0.03) \\ 
  \multirow{2}{*}{$D_6$(0.1)} & mean & 11.78 & 9.85 & 1.39 & 0.38 & 13.96 & 0.36 & 6.39 & 0.33 & 0.32 & 0.31 & 0.32 \\ 
   & sd & (2.51) & (0.58) & (0.99) & (0.02) & (5.55) & (0.26) & (2.76) & (0.04) & (0.02) & (0.02) & (0.02) \\ 
  \multirow{2}{*}{$D_6$(0.3)} & mean & 87.84 & 82.39 & 25.24 & 0.38 & 87.14 & 0.42 & 63.23 & 1.20 & 0.89 & 45.42 & 0.32 \\ 
   & sd & (7.45) & (1.68) & (2.92) & (0.02) & (7.57) & (0.06) & (9.19) & (2.94) & (2.84) & (8.27) & (0.02) \\ 
   \hline
\end{tabular}
\caption{Summary statistics (mean and standard deviation) of test MSPEs for data generated from ($M_2$, $F_2$), based on 100 simulation runs for  $D_0$ to $D_6$ and $\delta \in \{0.1, 0.3\}$.} 
\label{tt:x2:g2}
\end{table}

\newpage

\begin{table}[H]
\centering\footnotesize
\begin{tabular}{llccccccccccc}
  \hline
&  & \multirow{2}{*}{FPPR} & \multirow{2}{*}{FGAM} &  \multirow{2}{*}{MFLM}  & \multirow{2}{*}{RFPLM}& \multirow{2}{*}{RFSIR} & \multirow{2}{*}{FSIQ} & TFBoost & TFBoost & RTFBoost & RTFBoost & RTFBoost \\ 
&  &  & & &  &  &  & (L2) & (LAD) & (LAD) & (0.2) & (0.5) \\ 
   \hline
  \multirow{2}{*}{$D_0$} & mean & 0.21 & 0.51 & 0.76 & 0.91 & 0.19 & 0.35 & 0.14 & 0.15 & 0.15 & 0.19 & 0.17 \\ 
   & sd & (0.04) & (0.03) & (0.04) & (0.16) & (0.02) & (0.06) & (0.01) & (0.02) & (0.01) & (0.14) & (0.02) \\ 
  \multirow{2}{*}{$D_1$(0.1)} & mean & 1.25 & 0.52 & 0.77 & 0.99 & 0.20 & 2.62 & 0.40 & 0.58 & 0.54 & 0.18 & 0.18 \\ 
   & sd & (1.39) & (0.03) & (0.05) & (0.23) & (0.09) & (1.54) & (0.18) & (0.29) & (0.25) & (0.03) & (0.07) \\ 
  \multirow{2}{*}{$D_1$(0.3)} & mean & 1.72 & 0.53 & 0.87 & 1.28 & 0.29 & 3.37 & 0.64 & 0.83 & 0.81 & 0.61 & 0.19 \\ 
   & sd & (1.80) & (0.03) & (0.06) & (0.29) & (0.29) & (2.29) & (0.38) & (0.44) & (0.44) & (0.32) & (0.03) \\ 
  \multirow{2}{*}{$D_2$(0.1)} & mean & 3.78 & 3.55 & 0.87 & 0.90 & 1.96 & 1.27 & 2.09 & 0.22 & 0.20 & 0.18 & 0.18 \\ 
   & sd & (3.48) & (7.33) & (0.17) & (0.19) & (2.82) & (1.28) & (0.72) & (0.12) & (0.09) & (0.03) & (0.06) \\ 
  \multirow{2}{*}{$D_2$(0.3)} & mean & 3.91 & 2.13 & 1.29 & 0.83 & 2.13 & 2.94 & 2.38 & 0.37 & 0.29 & 0.61 & 0.20 \\ 
   & sd & (3.48) & (0.86) & (0.25) & (0.10) & (4.24) & (3.01) & (0.38) & (0.29) & (0.27) & (0.49) & (0.02) \\ 
  \multirow{2}{*}{$D_3$(0.1)} & mean & 3.93 & 5.63 & 0.96 & 0.89 & 2.83 & 1.90 & 2.20 & 0.20 & 0.19 & 0.18 & 0.18 \\ 
   & sd & (3.00) & (8.24) & (0.23) & (0.17) & (3.61) & (3.84) & (0.72) & (0.08) & (0.07) & (0.03) & (0.07) \\ 
  \multirow{2}{*}{$D_3$(0.3)} & mean & 3.70 & 2.20 & 1.55 & 0.90 & 2.66 & 2.08 & 2.33 & 0.27 & 0.22 & 0.36 & 0.19 \\ 
   & sd & (3.31) & (0.88) & (0.75) & (0.26) & (3.38) & (2.33) & (0.46) & (0.11) & (0.08) & (0.32) & (0.03) \\ 
  \multirow{2}{*}{$D_4$(0.1)} & mean & 10.60 & 22.00 & 1.35 & 0.85 & 0.20 & 1.56 & 2.60 & 0.27 & 0.24 & 0.17 & 0.16 \\ 
   & sd & (5.34) & (66.38) & (0.12) & (0.13) & (0.06) & (1.81) & (0.42) & (0.23) & (0.20) & (0.03) & (0.02) \\ 
  \multirow{2}{*}{$D_4$(0.3)} & mean & 13.76 & 3.78 & 1.71 & 0.81 & 0.44 & 2.65 & 2.59 & 0.32 & 0.24 & 1.72 & 0.17 \\ 
   & sd & (7.61) & (1.64) & (0.37) & (0.07) & (0.57) & (4.42) & (0.22) & (0.25) & (0.24) & (1.28) & (0.02) \\ 
  \multirow{2}{*}{$D_5$(0.1)} & mean & 3.78 & 1.89 & 0.94 & 0.82 & 2.34 & 0.47 & 2.33 & 0.18 & 0.17 & 0.16 & 0.17 \\ 
   & sd & (3.00) & (0.51) & (0.21) & (0.11) & (3.12) & (0.71) & (0.99) & (0.02) & (0.02) & (0.02) & (0.05) \\ 
  \multirow{2}{*}{$D_5$(0.3)} & mean & 8.19 & 3.54 & 1.38 & 0.77 & 3.20 & 0.88 & 3.12 & 0.22 & 0.19 & 3.51 & 0.17 \\ 
   & sd & (6.42) & (2.17) & (0.23) & (0.05) & (3.73) & (1.94) & (1.99) & (0.03) & (0.03) & (2.23) & (0.02) \\ 
  \multirow{2}{*}{$D_6$(0.1)} & mean & 12.56 & 10.63 & 1.49 & 0.82 & 13.69 & 0.47 & 7.25 & 0.16 & 0.15 & 0.16 & 0.17 \\ 
   & sd & (3.44) & (0.67) & (0.14) & (0.11) & (5.19) & (0.54) & (2.61) & (0.02) & (0.02) & (0.02) & (0.03) \\ 
  \multirow{2}{*}{$D_6$(0.3)} & mean & 87.11 & 83.25 & 24.15 & 0.77 & 87.15 & 1.08 & 64.61 & 0.52 & 0.28 & 45.94 & 0.17 \\ 
   & sd & (7.59) & (1.92) & (2.90) & (0.05) & (7.89) & (1.90) & (8.87) & (1.30) & (0.56) & (8.74) & (0.02) \\ 
   \hline
\end{tabular}
\caption{Summary statistics (mean and standard deviation) of test MSPEs for data generated from ($M_2$, $F_3$), based on 100 simulation runs for  $D_0$ to $D_6$ and $\delta \in \{0.1, 0.3\}$.} 
\label{tt:x2:g3}
\end{table}

\newpage

\begin{table}[H]
\centering\footnotesize
\begin{tabular}{llccccccccccc}
  \hline
&  & \multirow{2}{*}{FPPR} & \multirow{2}{*}{FGAM} &  \multirow{2}{*}{MFLM}  & \multirow{2}{*}{RFPLM}& \multirow{2}{*}{RFSIR} & \multirow{2}{*}{FSIQ} & TFBoost & TFBoost & RTFBoost & RTFBoost & RTFBoost \\ 
&  &  & & &  &  &  & (L2) & (LAD) & (LAD) & (0.2) & (0.5) \\ 
 \hline
  \multirow{2}{*}{$D_0$} & mean & 0.60 & 0.59 & 0.86 & 0.86 & 0.65 & 0.92 & 0.57 & 0.59 & 0.59 & 0.62 & 0.63 \\ 
   & sd & (0.07) & (0.04) & (0.05) & (0.05) & (0.06) & (0.12) & (0.04) & (0.04) & (0.04) & (0.05) & (0.06) \\ 
  \multirow{2}{*}{$D_1$(0.1)} & mean & 1.21 & 0.59 & 0.86 & 0.86 & 0.74 & 3.59 & 0.86 & 1.09 & 0.97 & 0.59 & 0.64 \\ 
   & sd & (0.88) & (0.04) & (0.04) & (0.04) & (0.31) & (1.92) & (0.22) & (0.29) & (0.25) & (0.04) & (0.06) \\ 
  \multirow{2}{*}{$D_1$(0.3)} & mean & 1.58 & 0.60 & 0.90 & 0.87 & 0.83 & 5.40 & 1.09 & 1.59 & 1.40 & 1.12 & 0.64 \\ 
   & sd & (1.23) & (0.04) & (0.05) & (0.04) & (0.43) & (3.46) & (0.39) & (0.66) & (0.58) & (0.38) & (0.05) \\ 
  \multirow{2}{*}{$D_2$(0.1)} & mean & 4.23 & 3.72 & 0.88 & 0.86 & 2.74 & 0.97 & 2.08 & 0.66 & 0.63 & 0.59 & 0.63 \\ 
   & sd & (3.49) & (8.42) & (0.05) & (0.05) & (3.84) & (0.61) & (0.38) & (0.12) & (0.12) & (0.04) & (0.06) \\ 
  \multirow{2}{*}{$D_2$(0.3)} & mean & 4.17 & 2.16 & 1.21 & 0.86 & 1.63 & 1.44 & 2.24 & 0.80 & 0.69 & 1.17 & 0.65 \\ 
   & sd & (3.80) & (0.78) & (0.63) & (0.04) & (1.52) & (1.87) & (0.24) & (0.29) & (0.18) & (0.61) & (0.05) \\ 
  \multirow{2}{*}{$D_3$(0.1)} & mean & 3.63 & 6.40 & 1.00 & 0.87 & 2.96 & 0.97 & 2.07 & 0.68 & 0.64 & 0.61 & 0.66 \\ 
   & sd & (2.93) & (10.66) & (0.15) & (0.05) & (3.16) & (0.16) & (0.44) & (0.08) & (0.07) & (0.04) & (0.07) \\ 
  \multirow{2}{*}{$D_3$(0.3)} & mean & 2.53 & 2.09 & 1.68 & 0.95 & 2.16 & 1.78 & 2.25 & 0.81 & 0.73 & 0.90 & 0.71 \\ 
   & sd & (1.37) & (0.88) & (1.00) & (0.06) & (1.50) & (1.95) & (0.25) & (0.21) & (0.20) & (0.23) & (0.08) \\ 
  \multirow{2}{*}{$D_4$(0.1)} & mean & 11.04 & 25.68 & 1.84 & 0.88 & 0.69 & 1.00 & 2.28 & 0.67 & 0.65 & 0.59 & 0.63 \\ 
   & sd & (5.24) & (81.27) & (0.59) & (0.04) & (0.46) & (0.38) & (0.22) & (0.13) & (0.15) & (0.03) & (0.06) \\ 
  \multirow{2}{*}{$D_4$(0.3)} & mean & 12.95 & 3.34 & 3.82 & 0.88 & 0.96 & 1.20 & 2.22 & 0.75 & 0.66 & 1.73 & 0.64 \\ 
   & sd & (7.10) & (1.42) & (0.48) & (0.04) & (0.58) & (1.70) & (0.11) & (0.19) & (0.21) & (0.77) & (0.06) \\ 
  \multirow{2}{*}{$D_5$(0.1)} & mean & 3.55 & 1.89 & 0.91 & 0.86 & 2.23 & 0.97 & 2.12 & 0.63 & 0.61 & 0.59 & 0.65 \\ 
   & sd & (2.50) & (0.53) & (0.07) & (0.05) & (1.57) & (0.53) & (0.57) & (0.05) & (0.14) & (0.04) & (0.06) \\ 
  \multirow{2}{*}{$D_5$(0.3)} & mean & 7.92 & 3.46 & 1.45 & 0.86 & 3.17 & 0.98 & 2.82 & 0.74 & 0.65 & 3.11 & 0.66 \\ 
   & sd & (6.07) & (2.05) & (1.00) & (0.05) & (2.55) & (0.32) & (1.61) & (0.07) & (0.05) & (2.00) & (0.07) \\ 
  \multirow{2}{*}{$D_6$(0.1)} & mean & 11.91 & 10.62 & 1.97 & 0.86 & 14.03 & 0.92 & 6.66 & 0.63 & 0.60 & 0.59 & 0.64 \\ 
   & sd & (2.16) & (0.73) & (1.09) & (0.05) & (4.94) & (0.13) & (2.62) & (0.05) & (0.04) & (0.04) & (0.07) \\ 
  \multirow{2}{*}{$D_6$(0.3)} & mean & 86.97 & 83.30 & 26.08 & 0.86 & 86.33 & 1.23 & 64.01 & 1.43 & 0.99 & 45.98 & 0.65 \\ 
   & sd & (6.70) & (1.95) & (2.88) & (0.05) & (6.85) & (0.45) & (8.33) & (1.90) & (1.36) & (8.60) & (0.06) \\ 
   \hline
\end{tabular}
\caption{Summary statistics (mean and standard deviation) of test MSPEs for data generated from ($M_2$, $F_4$), based on 100 simulation runs for  $D_0$ to $D_6$ and $\delta \in \{0.1, 0.3\}$.} 
\label{tt:x2:g4}
\end{table}

\setlength{\tabcolsep}{7pt} 
\renewcommand{\arraystretch}{1.1}
\begin{table}[H]
\centering
\normalsize{
\begin{tabular}{llcccccccc}
  \hline
 &   & \multicolumn{2}{c}{$F_1$}  &  \multicolumn{2}{c}{$F_2$} & \multicolumn{2}{c}{$F_3$} & \multicolumn{2}{c}{$F_4$}   \\
  \hline
 &  & $\delta = 0.1$ & $\delta = 0.3$ & $\delta = 0.1$ & $\delta = 0.3$ & $\delta = 0.1$ & $\delta = 0.3$ & $\delta = 0.1$ & $\delta = 0.3$ \\ 
\hline
\multirow{2}{*}{$D_1$} & mean & 26.73 & 41.47 & 29.31 & 41.44 & 25.38 & 44.85 & 34.29 & 51.00 \\ 
   & sd & (12.66) & (14.27) & (14.01) & (14.71) & (12.82) & (13.98) & (10.68) & (9.40) \\ 
  \multirow{2}{*}{$D_2$} & mean & 31.17 & 11.83 & 9.03 & 2.72 & 24.71 & 6.01 & 2.00 & 32.13 \\ 
   & sd & (21.58) & (5.02) & (22.15) & (7.74) & (20.64) & (5.79) & (15.88) & (6.74) \\ 
  \multirow{2}{*}{$D_3$} & mean & 1.77 & 3.76 & 1.97 & 10.24 & 3.00 & 5.60 & 1.00 & 13.07 \\ 
   & sd & (5.51) & (9.92) & (8.13) & (11.01) & (4.49) & (9.56) & (9.78) & (8.76) \\ 
  \multirow{2}{*}{$D_4$} & mean & 5.00 & 4.08 & 8.78 & 11.78 & 5.47 & 8.04 & 7.77 & 15.76 \\ 
   & sd & (12.75) & (7.82) & (13.07) & (8.71) & (11.36) & (7.37) & (12.19) & (9.92) \\ 
  \multirow{2}{*}{$D_5$} & mean & 0.66 & 3.28 & 1.40 & 10.20 & 0.57 & 9.76 & -2.08 & 17.28 \\ 
   & sd & (5.13) & (4.64) & (6.40) & (7.96) & (6.00) & (7.49) & (13.20) & (8.12) \\ 
  \multirow{2}{*}{$D_6$} & mean & 2.94 & 37.54 & 0.34 & 37.40 & 3.98 & 44.45 & 2.02 & 48.30 \\ 
   & sd & (4.76) & (8.86) & (5.99) & (11.23) & (6.01) & (11.99) & (12.32) & (10.12) \\ 
   \hline
   \end{tabular}
   }
\caption{Summary statistics (mean and standard deviation) of the percentage improvement in test MSPEs of \texttt{RTFBoost} compared to \texttt{TFBoost(LAD)} in $M_1$ settings based on 100 simulation runs.}
\label{tt:compare:1}
\end{table}

\setlength{\tabcolsep}{6pt} 
\begin{table}[H]
\centering
\begin{tabular}{llcccccccc}
  \hline
 &   & \multicolumn{2}{c}{$F_1$}  &  \multicolumn{2}{c}{$F_2$} & \multicolumn{2}{c}{$F_3$} & \multicolumn{2}{c}{$F_4$}   \\
  \hline
 &  & $\delta = 0.1$ & $\delta = 0.3$ & $\delta = 0.1$ & $\delta = 0.3$ & $\delta = 0.1$ & $\delta = 0.3$ & $\delta = 0.1$ & $\delta = 0.3$ \\ 
\hline
\multirow{2}{*}{$D_1$} & mean & 36.03 & 61.83 & 42.33 & 63.43 & 65.50 & 72.88 & 40.36 & 56.48 \\ 
   & sd & (17.10) & (15.08) & (19.38) & (16.50) & (15.84) & (14.55) & (16.19) & (15.17) \\ 
  \multirow{2}{*}{$D_2$} & mean & 3.55 & 7.13 & 4.43 & 11.36 & 12.21 & 27.85 & 0.66 & 8.65 \\ 
   & sd & (17.84) & (21.06) & (17.69) & (21.47) & (39.58) & (23.07) & (13.62) & (17.56) \\ 
  \multirow{2}{*}{$D_3$} & mean & 3.20 & 8.13 & 2.54 & 8.28 & 8.16 & 23.97 & 1.79 & 9.90 \\ 
   & sd & (14.11) & (16.10) & (12.67) & (16.49) & (37.02) & (19.73) & (10.57) & (15.16) \\ 
  \multirow{2}{*}{$D_4$} & mean & 4.28 & 4.19 & 6.03 & 10.39 & 24.03 & 41.32 & 2.14 & 10.94 \\ 
   & sd & (14.37) & (13.35) & (18.25) & (15.88) & (20.45) & (17.52) & (13.40) & (13.21) \\ 
  \multirow{2}{*}{$D_5$} & mean & 0.09 & 4.03 & 0.69 & 6.08 & 5.20 & 17.44 & -2.01 & 11.17 \\ 
   & sd & (5.49) & (5.96) & (5.09) & (8.34) & (23.20) & (11.73) & (8.96) & (9.09) \\ 
  \multirow{2}{*}{$D_6$} & mean & 2.37 & 36.91 & 2.36 & 41.45 & -5.50 & 36.12 & -0.64 & 43.33 \\ 
   & sd & (4.98) & (15.15) & (7.06) & (15.96) & (18.69) & (16.94) & (9.85) & (12.87) \\ 
   \hline
   \end{tabular}
\caption{Summary statistics (mean and standard deviation) of the percentage improvement in test MSPEs of \texttt{RTFBoost} compared to \texttt{TFBoost (LAD)} in $M_2$ settings based on 100 simulation runs.}
\label{tt:compare:2}
\end{table}

\newpage
\section{Supplementary Application Results}

\begin{figure}[H]
\centering
    \includegraphics[height=0.2\textheight]{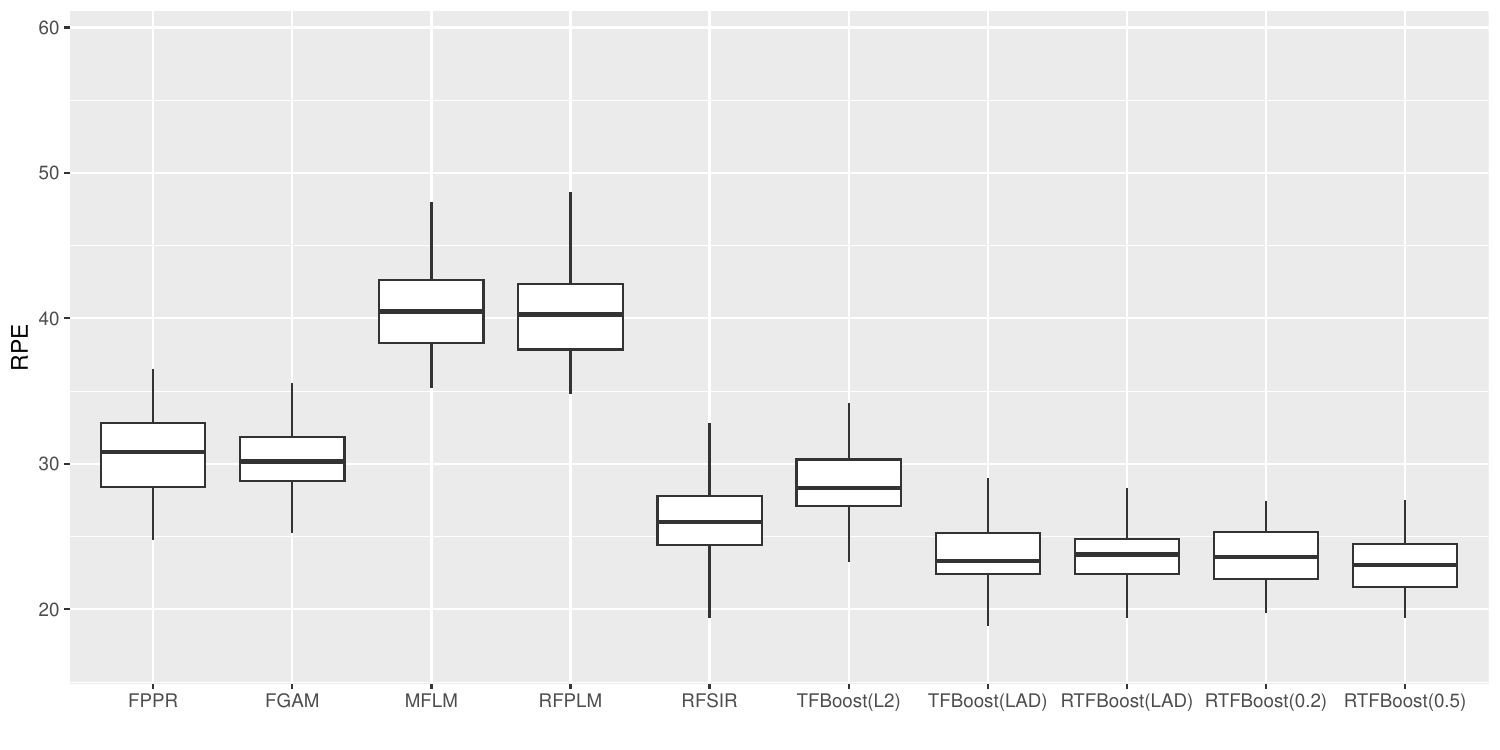}
    \caption{RPE evaluated on test sets from 50 runs of the experiment.}
    \label{fig:real:clean}
\end{figure}

\begin{figure}[H]
\centering
    \includegraphics[height=0.2\textheight]{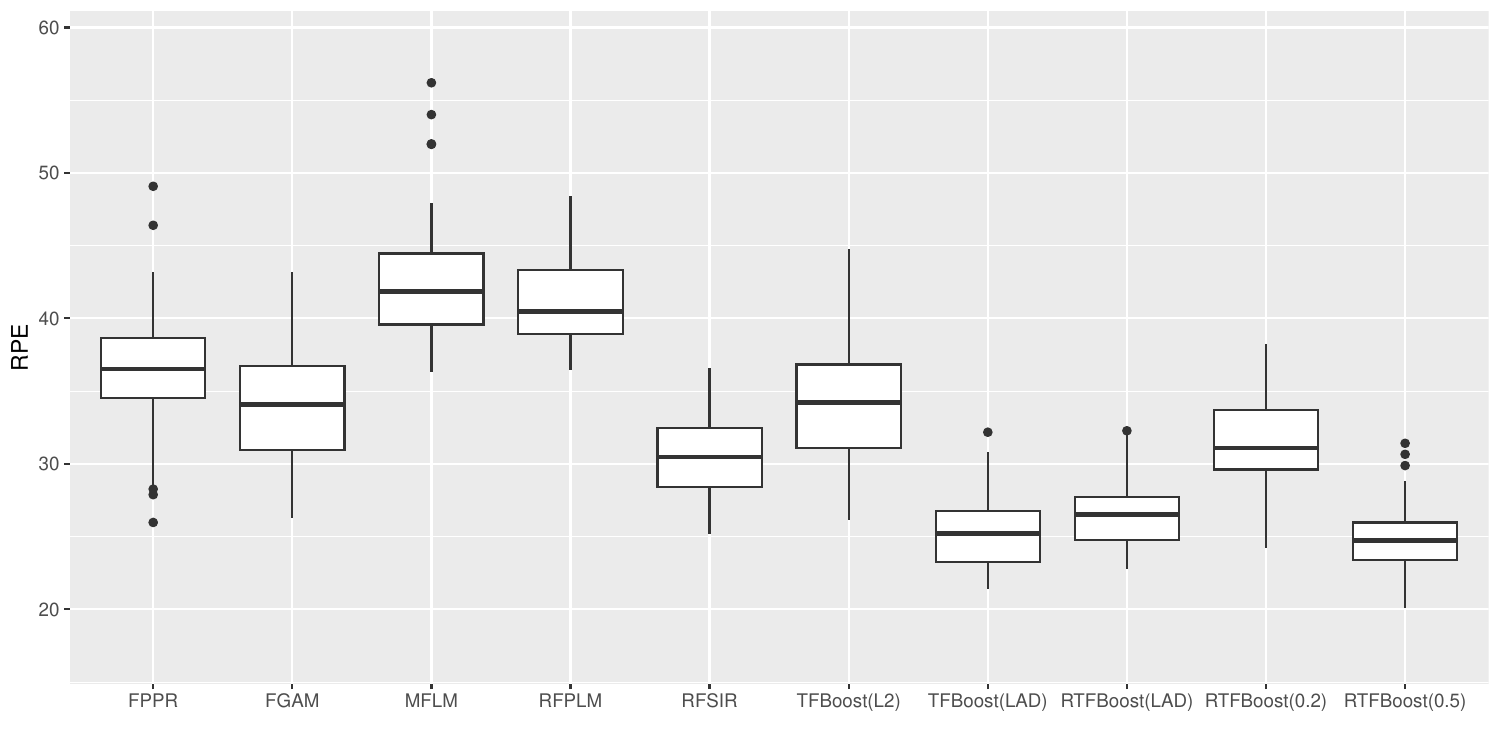}
    \caption{RPE evaluated on test sets from 50 runs  of the experiment  with added symmetric contamination to training and validation sets.}
\label{fig:real:sym}
\end{figure}

\begin{figure}[H]
\centering
    \includegraphics[height=0.2\textheight]{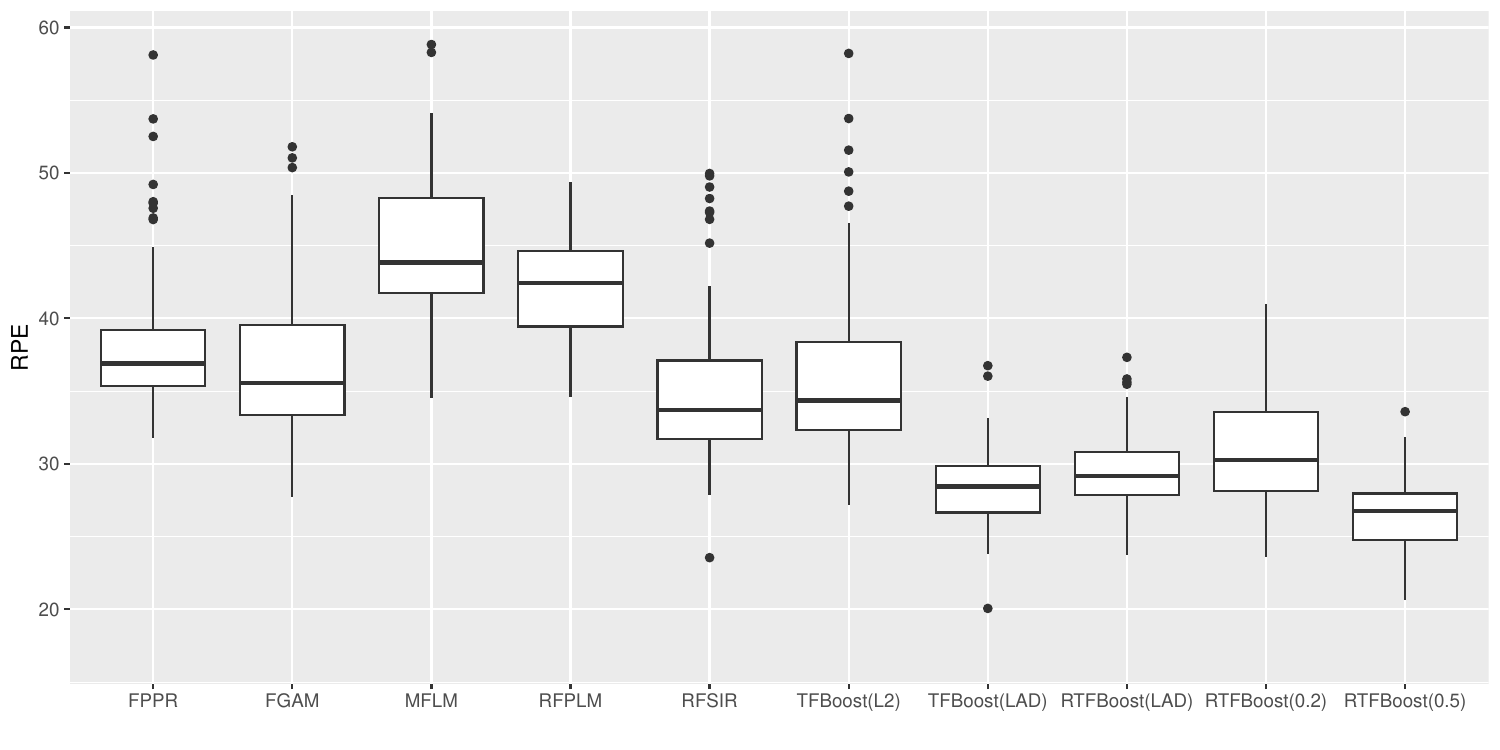}
    \caption{RPE evaluated on test sets from 50 runs  of the experiment  with added asymmetric contamination to training and validation sets.}
    \label{fig:real:asym}
\end{figure}

We present the complete set of robust prediction errors (RPE) for all methods under three scenarios: the original data (\Cref{fig:real:clean}), data with added symmetric outliers (\Cref{fig:real:sym}), and data with added asymmetric outliers (\Cref{fig:real:asym}). Results are shown for all methods discussed in Section 4 of the main manuscript, including the two variants \texttt{RTFBoost(LAD)} and \texttt{RTFBoost(0.2)}.

